\documentclass[a4paper,11pt]{article}

\usepackage{lineno}
\usepackage[compat=1.1.0]{tikz-feynman}
\usepackage{titlesec}
\usepackage{appendix}
\usepackage{subfig}
\usepackage[dvipsnames]{xcolor}
\usepackage{multirow}
\usepackage{soul}
\usepackage{slashed}
\usepackage{jheppub} 
\usepackage[export]{adjustbox}
\usepackage{enumitem}
\usepackage[breakable]{tcolorbox}
\usepackage{array}
\newcommand{\PreserveBackslash}[1]{\let\temp=\\#1\let\\=\temp}
\newcolumntype{C}[1]{>{\PreserveBackslash\centering}p{#1}}
\makeatletter
\renewcommand\paragraph{\@startsection{paragraph}{4}%
  {\z@}%
  {1.5ex \@plus 1ex \@minus .2ex}%
  {1ex \@plus .2ex}%
  {\normalfont\normalsize\bfseries}%
}
\makeatother
\DeclareMathOperator*{\SumInt}{%
\mathchoice%
  {\ooalign{$\displaystyle\sum$\cr\hidewidth$\displaystyle\int$\hidewidth\cr}}
  {\ooalign{\raisebox{.14\height}{\scalebox{.7}{$\textstyle\sum$}}\cr\hidewidth$\textstyle\int$\hidewidth\cr}}
  {\ooalign{\raisebox{.2\height}{\scalebox{.6}{$\scriptstyle\sum$}}\cr$\scriptstyle\int$\cr}}
  {\ooalign{\raisebox{.2\height}{\scalebox{.6}{$\scriptstyle\sum$}}\cr$\scriptstyle\int$\cr}}
}

\title{
General Effective Potentials at All Temperatures\\Part~I: 
Hybrid Partial Dressing for 
Fermions, Scalar Mixing and the Abelian Higgs 
}

\author[a]{Raphaël Berthiaume,}
\author[a]{David Curtin,}
\author[a]{Andrija Rasovic}
\author[b]{and Jyotirmoy Roy}
\affiliation[a]{Department of Physics, University of Toronto,\\60 St. George Street, Toronto, ON M5S 1A7, Canada}
\affiliation[b]{Department of Physics, Southern Methodist University, \\ Dallas, TX 75275, USA}

\emailAdd{raphael.berthiaume@mail.utoronto.ca, d.curtin@utoronto.ca, a.rasovic@mail.utoronto.ca, jyotirmoyr@smu.edu}

\abstract{Hybrid Partial Dressing (HPD) is a recently introduced resummation scheme for finite-temperature effective potentials, which corrects the many shortcomings of standard Daisy resummation and fixes the overlapping momentum problem of regular partial dressing.
HPD reproduces the analytical results of two-loop Dimensional Reduction (DR) in the high-temperature limit, but unlike DR, HPD does not rely on the high-temperature expansion and generates the two-loop exact effective potential with resummed hard thermal loops at all temperatures.
This is the first of two papers in which we extend HPD beyond its original implementation in simple scalar toy models to include ingredients needed for realistic BSM scenarios of cosmological phase transitions. 
We consider four cases: scalars coupled to fermions, scalars with explicit cubic couplings, scalar sectors where multiple fields acquire vacuum expectation values and mix, and the Abelian Higgs model. 
We demonstrate that HPD can be generalized to describe each of these four scenarios and maintain the same $\beta^2$ accuracy in the zero-mode loop-counting parameter $\beta\sim\lambda T/m$.
This is validated via explicit diagrammatic comparison to the full effective potential and comparison to the NLO DR calculation. 
The application to non-Abelian gauge theories and to the electroweak phase transition in realistic BSM extensions will be presented in the Part II companion paper.
}

\begin{document}
\maketitle
\flushbottom

\clearpage \section{Introduction}
\label{s:intro}
First-order phase transitions in the early universe potentially provide a window into physics beyond the Standard Model (SM). A strongly first-order electroweak phase transition is a necessary ingredient of electroweak baryogenesis~\cite{Trodden:1998qg, Cline:2006ts, Morrissey:2012db}, can be correlated with the measurements of the deviations in Higgs couplings that can be probed at current and future colliders~\cite{Ramsey-Musolf:2019lsf}, and would source a stochastic gravitational-wave background within reach of upcoming space-based interferometers~\cite{Caprini:2019egz, Athron:2023xlk}. Moreover, gravitational waves can provide the only window into complex dark sectors that can undergo their own phase transitions~\cite{Schwaller:2015tja, Breitbach:2018ddu, Croon:2018erz, Dent:2022bcd}.

Using gravitational waves as a probe for new physics requires reliable predictions of the phase transition parameters from microscopic Lagrangians. The central object of such predictions is the effective potential at finite temperature. The difficulty comes from the well-known fact that perturbative expansion of the effective potential behave badly at non-zero temperature~\cite{Linde:1980ts, Dine:1992wr}. In the imaginary time formalism of FTQFT, the time dimension becomes compactified with a radius $\sim 1/T$, leading to 4D fields being represented as an infinite tower of 3D Matsubara modes.
Due to this compactification, loops of light zero modes get Bose enhanced, and the expansion parameter of the perturbation theory naively becomes $\alpha \sim\textrm{coupling} \times  T^2/m^2$ instead of just the coupling (see Refs.~\cite{Schicho:2022wty,Berthiaume:2026dkt} for recent pedagogical discussions). Near a phase transition, this expansion parameter becomes large, since the thermally generated scalar mass $\sim$ coupling $\times T^2$ must be of similar size to the tachyonic scalar mass $m^2$ at the origin. The perturbative expansion therefore breaks down in precisely the range of temperatures and field values that determines the transition and the resulting gravitational-wave signal. This is the well-known infrared problem of finite-temperature field theory~\cite{Quiros:1999jp, Laine:2016hma}.

Traditional methods for rescuing perturbation theory include so called daisy resummation in the Parwani~\cite{Parwani:1991gq} or Arnold-Espinosa~\cite{Arnold:1992rz} form, which resum only the leading $\mathcal{O}(T^2)$ thermal masses and rely on the high-temperature expansion, and high-temperature dimensional reduction (DR)~\cite{Kajantie:1995dw, Ekstedt:2022bff}, which is systematic EFT that requires all masses in the theory to be much smaller (or much larger)  than the temperature.  
In both cases, the effective expansion parameter can be expressed in the form $\beta \sim $~coupling~$\times~T/m$, which is small for perturbative phase transitions. 
Since the delicate cancellations at the critical temperature make the actual theoretical uncertainties of phase transition observables much larger than naively expected by the size of $\beta$~(see e.g.~\cite{Berthiaume:2026dkt}), reliable calculations for first order phase transitions with energy  barriers generated by thermal loops typically require at least $\beta^2$ accuracy in the effective potential.

Daisy resummation, either in Parwani or Arnold-Espinosa form, is very simple to implement but is only accurate at order $\beta$, yielding up to several orders of magnitude uncertainties in gravitational wave observables~\cite{Croon:2020cgk, Gould:2021oba}. 
On the other hand, since DR is a careful EFT construction with well-defined power counting, it can in principle be systematically carried out to arbitrary precision, with two-loop NLO DR drastically reducing the theoretical
uncertainties of gravitational wave observables~\cite{Croon:2020cgk, Gould:2021oba}. However, DR is limited to scenarios where the high-T expansion is valid, and can fail otherwise~\cite{Biekotter:2025npc,Navarrete:2025yxy,Berthiaume:2026dkt}. 
This is an important limitation, as many scenarios of interest, including strong transitions driven by sizeable couplings, heavy fields that partially decouple across the transition, or supercooled transitions, lie outside the regime in which the high-temperature expansion can be trusted~\cite{Curtin:2016urg, Laine:2017hdk, Navarrete:2025yxy}.

Gap-equation methods offer a complementary route.
In Partial Dressing (PD)~\cite{Boyd:1992xn, Boyd:1993tz} the scalar thermal mass is determined self-consistently from a gap equation, resumming all orders in $\alpha$, and inserted into the tadpole $V'$ of the potential. This has been shown to count daisy and super-daisy diagrams correctly~\cite{Boyd:1992xn} and does not require a high-temperature expansion~\cite{Curtin:2016urg,Curtin:2022ovx}.
PD has been generalized to multi-field potentials with mixing in ref.~\cite{Bahl:2024ykv} and applied to extended Higgs sectors, see e.g.~\cite{Bittar:2025lcr}.
Its main shortcoming is the overlapping-momentum problem: sunset-type diagrams, which first appear at two loops and contribute at $\mathcal{O}(\beta^2)$, are only approximately generated by a momentum-independent gap equation.
It is possible to address this with complicated and bespoke correction factors in the gap equation.
However, most PD implementations ignore this issue or re-use correction factors from simple scalar theories for more complicated scenarios, reducing the accuracy of PD back to order $\beta$. It was also not clear how thermal resummation in general, and the partial dressing procedure in particular, could be RG-improved. 

In Ref.~\cite{Berthiaume:2026dkt} we introduced \emph{Hybrid Partial Dressing} (HPD). The HPD procedure solves these problems by removing the field-dependent (cubic-vertex) terms from the gap equation, which then 
exclusively generates daisy and super-daisy topologies upon substitution of the resummed mass into the one-loop tadpole.
The two-loop sunset is added separately and dressed with the same resummed mass. 
This was initially suggested in the paper which originally introduced partial dressing for single-scalar toy models~\cite{Boyd:1992xn} to address the overlaping momentum problem. 
We generalized the procedure to multi-scalar single-vev theories without mixing; showed that the  resulting effective potential is two-loop-exact at any temperature while also consistently resumming hard thermal loops to all orders; 
demonstrated equivalence to NLO DR in the high-temperature limit at order $\beta^2$ but robustness of precise gravitational wave predictions outside the high-temperature limit when $m \sim T$; and showed that HPD (unlike other thermal rsummation schemes) operates completely orthogonally from the resummations inherent in RG-improvement. This allows the HPD effective potential to be RG-improved in exactly the same way as any zero-temperature effective potential. Furthermore, the HPD procedure is technically much simpler than NLO DR, suggesting strong utility for general phenomenology studies.

In order to make HPD applicable to realistic models for strong phase transitions of any BSM extension, the framework must be extended to fermions, explicit scalar cubic couplings, several scalar field with mixing, as well as abelian and non-abelian gauge theories. Each of these extensions requires separate diagramatic analysis and pose different questions. Fermions have no Matsubara zero mode and hence no infrared problem of their own, but they feed into the scalar gap equation and generate new two-loop topologies. Explicit cubic couplings contribute to the tadpole and to the sunsets even at vanishing background field. 
With several VEVs the gap equation becomes a matrix equation, the mass eigenbasis is different at finite- vs zero-temperature, and also evolves with each iterative step of solving the gap equation. 
Furthermore, since HPD deals with the tadpole of the potential, there is a question of whether there is a path-dependence in field space when integrating the \emph{resummed} tadpole to obtain the effective potential.\footnote{During preparation of this manuscript, an analysis~\cite{Li:2026fuy} appeared on arXiv. The authors demonstrate equivalence of HPD and the two-loop CJT functional with the Hartree propagator inserted for multi-scalar theories, and propose an extension of the CJT formalism. 
They also demonstrate path independence of the resummed tadpole. Our derivations independently arrive at the same conclusion, and our studies are highly complementary: while we do not analyze HPD in a CJT context, our work generalizes HPD to the other scenarios discussed above.} Gauge bosons, finally, have different transverse and longitudinal thermal masses in the plasma, their one-loop self-energies contain bubble diagrams with two cubic vertices already at leading order, $\mathcal{O}(g^2T^2)$, so these cannot simply be dropped from the gap equations as in the scalar case, and their sunset diagrams involve momentum-dependent vertices.

We address these points in a series of two papers.
In this first paper, Part I, we generalize the HPD procedure to fermions, general scalar sectors (including cubic couplings and multiple VEVs with mixing), and the Abelian Higgs scenario. 
We closely follow the playbook defined by~\cite{Berthiaume:2026dkt} to define the  HPD procedure in each case and ensure it reproduces the correct  contributions to the resummed two-loop effective potential at order $\beta^2$ and to all orders in $\alpha$.
We use two methods to explicitly prove validity of our HPD procedure. 
(1)~Construct the diagrammatic solution to the gap equation and the resulting effective HPD potential tadpole, then compare it diagram-by-diagram in the high-T limit with the full effective thermal potential.

(2)~Compare the HPD effective potential to the NLO DR result at order $\beta^2$ in the high-T limit. 
The various loop integrals used throughout this paper are collected in the Appendices.
After establishing the equivalence of both proofs in earlier cases, we only use (1) or (2) for the later cases as convenient. 

Generalization to all temperatures is trivial once all the required integrals are calculated either numerically or using the Bessel function expansion as in~\cite{Berthiaume:2026dkt}.

The main results of this paper can be summarized as follows:
\begin{itemize}
\item \textbf{Fermions} (Section~\ref{s:1vev+fermion}). The one-loop fermion self-energy in the scalar gap equation captures all fermionic corrections to the scalar daisies and sunsets at $\mathcal{O}(\beta^2)$. No fermion gap equation is needed; the only additional ingredient is the two-loop fermion sunset, with a subtraction tadpole that removes its overlap with the scalar gap equation (Appendix~\ref{App:Fermion}).
\item \textbf{Scalar cubic couplings} (Section~\ref{s:1scalarCUBIC}). The scalar HPD prescription applies unchanged once all cubic couplings, $c_3 = \lambda\phi + \kappa$, are included in the tadpole and the sunset.
\item \textbf{Several VEVs with mixing} (Section~\ref{s:2vev}). We formulate HPD for a general two-scalar potential in which both fields acquire VEVs. We build on the multi-field construction of Ref.~\cite{Bahl:2024ykv}, replacing the correction factors in the gap equation by the explicit sunset diagrams of HPD. This makes the construction accurate to $\mathcal{O}(\beta^2)$, as we prove diagrammatically in Section~\ref{s:2vevs:HPDvsFeynman}. The procedure involves three coupled gap equations that determine two thermal masses and a thermal mixing angle, tadpoles that are evaluated in the thermal eigenbasis, and a line integral of the tadpole vector, to which the sunsets are added.
\item \textbf{Abelian Gauge bosons} (Section~\ref{s:AH}). For the Abelian Higgs model in Landau gauge we give separate gap equations for the transverse and longitudinal vector modes which retain the scalar bubble at zero external momentum, and show that the ensuing double counting with the scalar--scalar--vector sunset is removed by another subtraction tadpole. We further prove that the unwieldy polarization-dependent sunset can be replaced by a compact expression, with an error that starts at $\mathcal{O}(\beta^3)$.
\end{itemize}
The companion paper, Part II, will present HPD for non-abelian gauge bosons, allowing application to the electroweak sector, and combine the systematic HPD procedures derived in Parts I \& II to derive the HPD effective potential for several realistic BSM benchmark theories. Numerical recipes and lookup-tables for various necessary loop integrals in full generality at any temperature will also be provided. 
We hope this will lay the groundwork for HPD to be widely useful for phenomenology studies.

\providecommand{\slashed}[1]{\mathord{\ooalign{\hfil/\hfil\crcr$#1$}}}

\providecommand{\SFpath}{6_Diagrams_SingleScalar+Fermion/}
\providecommand{\SFdiag}[2][valign=c,scale=1]{\includegraphics[#1]{\SFpath #2.pdf}}

\providecommand{\GAPpath}{Gap_equation_diagrams/}
\providecommand{\TADpath}{Tadpole_diagrams/}
\providecommand{\GAPdiag}[2][valign=c,scale=1]{\includegraphics[#1]{\GAPpath #2.pdf}}
\providecommand{\sumint}{\mathop{\textstyle\sum\!\!\!\!\!\!\!\int}} 
\providecommand{\TADdiag}[2][valign=c,scale=1]{\includegraphics[#1]{\TADpath #2.pdf}}

\providecommand{\AHpath}{Sec5_Diagrams_AH/}
\providecommand{\AHdiag}[2][valign=c,scale=1]{\includegraphics[#1]{\AHpath #2.pdf}}
\providecommand{\FAPPpath}{Fermion_appendix_diagrams/}
\providecommand{\FAPPdiag}[2][valign=c,scale=1]{\includegraphics[#1]{\FAPPpath #2.pdf}}

\section{Single scalar and fermion field theory} \label{s:1vev+fermion}

First step towards realistic BSM scenarios is including matter fields. In this section, we couple a single scalar field to a Dirac fermion through a Yukawa interaction, and demonstrate how to construct the HPD effective potential, correct to $\mathcal{O}(\beta^2)$. The fermion only has non-zero Matsubara modes. We show how to construct the scalar gap equation in this case and that instead of adding a fermion gap equation it is sufficient to add the two-loop fermion sunset, with a subtraction tadpole for the part already generated by the scalar gap equation. Its derivative on the fermion line is a tadpole that we call the \emph{reverse fermion sunset} (RFS) tadpole.

\subsection{Definitions} \label{ss:1vev+fermion:Def}

\subsubsection{Lagrangian and Feynman rules} \label{sss:1vev+fermion:Def:Lagrangian}
The theory is a real scalar $\phi$ with a quartic potential and one Dirac fermion $\psi$. In Euclidean signature,
\begin{equation}
    \mathcal{L}_E = \tfrac12 (\partial_\mu\phi)^2 + V_{\rm tree}(\phi)
    + \bar\psi\big(\slashed{\partial} + y\,\phi\big)\psi ,
    \qquad
    V_{\rm tree}(\phi) = \tfrac12 \nu^2 \phi^2 + \tfrac{\lambda}{4!}\phi^4 ,
    \label{eq:1vev+fermion:L}
\end{equation}
with $\{\gamma_\mu,\gamma_\nu\}=2\delta_{\mu\nu}$ and Yukawa coupling $y$. The propagators carry the background field dependent masses
\begin{equation}
    m^2(\phi) = V_{\rm tree}''(\phi) = \nu^2 + \tfrac{\lambda}{2}\phi^2 , \qquad m_f(\phi) = y\,\phi ,
    \label{eq:1vev+fermion:masses}
\end{equation}
the interactions are the cubic and quartic scalar vertices and the Yukawa vertex. For brevity we write $m^2\equiv m^2(\phi)$ and $m_f\equiv m_f(\phi)$.

The Feynman rules in Euclidean signature are
\begin{equation}
\begin{gathered}
    \text{Scalar propagator:  } \frac{1}{k^2+m^2}, \qquad \text{Fermion propagator:  } \frac{1}{i\slashed{k}+m_f}, \\
    \text{cubic scalar vertex}:\ -\lambda\phi, \qquad \text{quartic scalar vertex}:\ -\lambda, \qquad \text{Yukawa vertex}:\ -y .
\end{gathered}
    \label{eq:1vev+fermion:Feynman}
\end{equation}
The scalar loop integral is $I_1(m)=\sumint_K \frac{1}{K^2+m^2}$, with $\sumint_K = T\sum_n\int \frac{d^{3-2\epsilon}k}{(2\pi)^{3-2\epsilon}}$ in the $\overline{\rm MS}$ scheme with scale $\bar\mu$. In the high temperature limit,
\begin{equation}
    I_1(M) = \frac{T^2}{12} - \frac{TM}{4\pi} - \frac{L_R M^2}{16\pi^2}, \qquad L_R=\log(\bar\mu^2/T^2)-3.9076 ,
\end{equation}
where the second term is the zero mode contribution and the other two are the non-zero mode contributions. The fermion loop integrals $F_n(m_f)$ are given in Table~\ref{tab:1vev+fermion:fermion_loop_int}, and all the new integrals of this section are computed in Appendix~\ref{App:Fermion}.

\subsubsection{Diagrams and Power Counting} \label{sss:1vev+fermion:Def:Diagrams}
Fermions are antiperiodic in the Euclidean time direction, so they have no zero mode and every fermion loop is a non-zero mode loop. Such a loop is not enhanced by the Bose factor of the scalar zero mode, and it needs its own expansion parameter. We use
\begin{equation}
    \alpha_\lambda = \frac{\lambda T^2}{m^2}, \qquad \alpha_y = \frac{y^2 T^2}{m^2}, \qquad \beta = \frac{\lambda T}{\pi m}, \qquad \gamma = \frac{\phi}{T}, \label{eq:1vev+fermion:parameters}
\end{equation}
where $\beta$ counts the number of zero modes, $\alpha_y$ counts the number of non-zero mode fermion loops, and $\alpha_\lambda$ and $\gamma$ keep track of the powers of $\lambda T^2$ and of the background field. The order of a diagram is counted relative to the leading scalar tadpole, $(\lambda\phi)T^2$, and the target accuracy is $\mathcal{O}(\beta^2)$. 

In~\cite{Berthiaume:2026dkt}, we included the precise numerical prefactors in our definition of these expansion parameters by deriving them explicitly from ratios of diagrams to the leading scalar tadpole(s). We omit these prefactors here for clarity, except we purposefully keep the $1/\pi$ in the definition of $\beta$, to facilitate comparison with NLO DR, which is naturally done in terms of the $\pi$-expansion. 

\subsection{Hybrid Partial Dressing Construction of $V_\mathrm{eff}$} \label{sss:1vev+fermion:Def:HPD}
\paragraph{Gap equation.}
The Yukawa coupling adds one fermion loop to the scalar self-energy,
\begin{align} \begin{array}{ccccccc}
    \GAPdiag[valign=c,width=1cm]{DressProg_scalar1}
    & = &
    \GAPdiag[valign=c,width=1cm]{Prog_scalar1}
    & + &
    \GAPdiag[width=2cm]{Quartic_Progscalar1_ResumLoopscalar1}
    & + &
    \GAPdiag[valign=c,width=2cm]{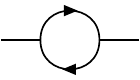}
    ,\\
    M^2 &=& m^2 &+&\tfrac{\lambda}{2}\, I_1(M) &+& y^2\, F_2(m_f) .
    \label{eq:1vev+fermion:GAP}
\end{array} \end{align}
In the high temperature limit,
\begin{equation}
M^2 = m^2 +\lambda \left( \frac{T^2}{24} - \frac{TM}{8\pi} -\frac{L_R M^2}{32 \pi^2} \right) + y^2  \left( \frac{T^2}{6} + \frac{3 L_f m_f^2}{4 \pi^2} \right),
\label{eq:1vev+fermion:GAPhighT}
\end{equation}
with $L_R=\log(\bar\mu^2/T^2)-3.9076$ and $L_f=\log(\bar\mu^2/T^2)-1.1351$. The fermion loop is evaluated with the undressed fermion propagator, and $M$ is the self-consistent scalar mass.

\paragraph{Fermion loop integrals.}
The fermion loop integrals $F_n(m_f)$ are defined in Appendix~\ref{App:Fermion_loop_int} and their high temperature expansions are given in Table~\ref{tab:1vev+fermion:fermion_loop_int}.
\begin{table}[ht]
\centering
\renewcommand{\arraystretch}{1.4}
\begin{tabular}{|c|c|c|c|c|c|}
\hline
Integral: & $F_0$ & $F_1$ & $F_2$ & $F_3$ & $F_4$\\
\hline
Non-zero modes: & $\frac{7 \pi ^2 T^4}{90} -\frac{m_f^2 T^2}{6} $ & $\frac{m_f T^2}{6}$ & $\frac{T^2}{6}$ & 0 & 0 \\
Log term: & $-\frac{L_f m_f^4}{8 \pi ^2}$ & $\frac{L_f m_f^3}{4 \pi ^2}$ & $\frac{3 L_f m_f^2}{4 \pi ^2}$ & $\frac{3 L_f m_f}{4 \pi ^2}$ & $\frac{L_f}{4 \pi^2}$ \\
\hline
\end{tabular}
\caption{Fermion loop integrals in the high temperature limit.}
\label{tab:1vev+fermion:fermion_loop_int}
\end{table}

\paragraph{Tadpole.}

The HPD tadpole is the scalar tadpole with the resummed scalar mass $M$, plus the fermion tadpole $y\,F_1(m_f)$, and the tadpole of the two-loop fermion sunset with its subtractions,
\begin{equation}
\begin{gathered}
V'_{\rm HPD}=V'_{\rm tree}+V'_{\rm daisy}+\Big[\tfrac{d}{d\phi}V_{\rm sunset}\Big]_{m\to M}+V'_{F}+\Big[\tfrac{d}{d\phi}V_{\rm FS}\Big]_{m\to M}-V'_{\rm sub}, \\
V'_{\rm daisy}=\tfrac{\lambda\phi}{2}I_1(M),\qquad V'_{F}=y\,F_1(m_f),
\end{gathered}
\label{eq:1vev+fermion:VprimeHPD}
\end{equation}
where the scalar sunset potential is
\begin{align}
V_{\rm sunset}&=-\tfrac{1}{12}(\lambda\phi)^2\,\mathcal{H}_3(m,m,m), \\
\mathcal{H}_3(m_1,m_2,m_3)&=T^2\sumint_{K,Q}\frac{1}{(K^2+m_1^2)(Q^2+m_2^2)((K+Q)^2+m_3^2)} ,
\end{align}
and the fermion sunset potential and its subtraction tadpole are
\begin{equation}
V_{\rm FS}=\tfrac12\,y^2\,\mathcal{H}^{(2{\rm f}S)}(m_f,m),\qquad
V'_{\rm sub}=\tfrac{\lambda\phi}{2}\;y^2F_2(m_f)\;\frac{\partial I_1(M)}{\partial M^2} \ ,
\label{eq:1vev+fermion:VFS}
\end{equation}
with $\mathcal{H}^{(2{\rm f}S)}$ given in Appendix~\ref{App:FermionSunsetTAD}. As for the scalar sunset, the derivative acts on the tree-level masses $m$ and $m_f$, after which $m\to M$; the fermion mass is not resummed.

Diagrammatically,
\begin{align}
    V'_{\text{HPD}} - V'_{\rm tree} &= \frac{-1}{2} \TADdiag[valign=c,height=1cm]{TAD_RESUM_LoopScalar1}
    + \frac{d}{d\phi} \left[ \frac{-1}{12} \TADdiag[valign=c,width=1.5cm]{VACUUMsunset_RESUM_Scalar111}  \right]  + \TADdiag[valign=c,height=1cm]{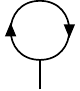} \nonumber\\
    &\quad + \frac{d}{d\phi} \left[ \frac{1}{2}\, \FAPPdiag[valign=c,width=1.5cm]{AppFerm_Fermion_vacuum_sunset} \right] - V'_{\rm sub} \ .
\end{align}
The last two terms are needed because of the fermion loop in the scalar gap equation. This loop is a bubble with two Yukawa vertices. Unlike the scalar bubbles, which are removed from the gap equation, it cannot be dropped: it does not vanish at $\phi=0$ and gives the leading thermal mass $y^2T^2/6$. The gap equation contains it at zero external momentum, and therefore generates part of the fermion sunset tadpole, namely the scalar daisy tadpole with one zero-momentum fermion loop inserted. This is $V'_{\rm sub}$. We add the full sunset tadpole and subtract $V'_{\rm sub}$ to avoid double counting. The same structure appears for gauge bosons in Section~\ref{s:AH}.

\subsection{Practical Summary of the Complete Procedure} \label{ss:1vev+fermion:Recipe}
We summarize the HPD procedure for a Dirac fermion coupled to the scalar via Yukawa interaction:
\begin{enumerate}
\item \textbf{Tree-level masses.} Write out tree level masses, $m^2=\nu^2+\tfrac12\lambda\phi^2$ and $m_f=y\phi$, Eq.~\eqref{eq:1vev+fermion:masses}.
\item \textbf{Gap equation.} Construct and solve Eq.~\eqref{eq:1vev+fermion:GAP},
$M^2=m^2+\tfrac{\lambda}{2}I_1(M)+y^2F_2(m_f)$, for the scalar mass $M$. The scalar bubble with two cubic vertices is not included. The fermion loop is included, at zero external momentum and with the tree-level $m_f$. There is no gap equation for the fermion.
\item \textbf{One-loop tadpoles.} Evaluate the scalar tadpole with the resummed mass $M$ and the fermion tadpole with the tree-level mass $m_f$,
$V'_{\rm daisy}=\tfrac{\lambda\phi}{2}I_1(M)$ and $V'_F=y\,F_1(m_f)$.
\item \textbf{Scalar sunset.} Add a full scalar sunset to the potential $V_{\rm sunset}=-\tfrac{1}{12}(\lambda\phi)^2\mathcal{H}_3(m,m,m)$ with resummed mass $m\to M$.
\item \textbf{Fermion sunset.} Take the $\phi$-derivative of $V_{\rm FS}=\tfrac12y^2\mathcal{H}^{(2{\rm f}S)}(m_f,m)$, Eq.~\eqref{eq:1vev+fermion:VFS}, acting on both $m$ and $m_f$, and then replace $m\to M$. 
\item \textbf{Subtraction.} Subtract $V'_{\rm sub}=\tfrac{\lambda\phi}{2}\,y^2F_2(m_f)\,\partial I_1(M)/\partial M^2$, the part of the fermion sunset tadpole generated by the scalar gap equation.
\item \textbf{Potential.} Add the terms as in Eq.~\eqref{eq:1vev+fermion:VprimeHPD} and integrate,
$V_{\rm HPD}(\phi)=V_{\rm tree}(\phi)+\int_0^\phi d\phi'\,\big[V'_{\rm HPD}-V'_{\rm tree}\big](\phi')$,
solving the gap equation at each $\phi'$.
\end{enumerate}
In the high-temperature limit steps 2--6 give Eqs.~\eqref{eq:1vev+fermion:GAPhighT} and~\eqref{eq:1vev+fermion:HPDresult}.

\subsection{Proof by Diagrammatic Expansion} \label{s:1vev+fermion:HPDvsFeynman}
The HPD tadpole agrees with the Feynman diagrams to $\mathcal{O}(\beta^2)$,
\begin{equation}
\begin{aligned}
    V'_{\text{HPD}} - V'_{\rm tree} =  &(\lambda \phi) \left[\frac{T^2}{24} - \frac{M^2 L_R}{32\pi^2} -\frac{TM}{8\pi} \right]
    + y \left[\frac{m_f T^2}{6} + \frac{m_f^3}{4 \pi^2} L_f \right] \\
    &+ y^3\, \frac{T^2 m_f}{96 \pi^2} \big(L_f+2L_R\big) + (\lambda\phi)\, \frac{y^2T^2}{384\pi^2}\big(L_f-L_R\big)\\
    &+ \frac{d}{d \phi} \left[ (\lambda \phi)^2 \frac{T^2}{384 \pi^2}  \left\{ \log\left(\frac{M^2}{\bar{\mu}T}\right) + 1.65 \right\} \right] ,
\end{aligned}
\label{eq:1vev+fermion:HPDresult}
\end{equation}
with $M$ the solution of Eq.~\eqref{eq:1vev+fermion:GAPhighT}. The first line contains the daisy tadpole and the fermion tadpole. The second line is $\big[\tfrac{d}{d\phi}V_{\rm FS}\big]-V'_{\rm sub}$ in the high-temperature limit: the RFS tadpole (Eq.~\eqref{eq:RevFerSunTADres}) and the remainder of the scalar-line tadpole (Eq.~\eqref{eq:AppF:VFSremainder}), which is independent of the renormalization scale since $L_f-L_R=4\log2$. The third line is the scalar sunset. Below we check the new terms against the Feynman diagrams order by order in the $y$ and $\lambda$ expansion.

\subsubsection{Zero mode tadpole: Daisy/Super-Daisy contributions to 4-loops} \label{sss:1vev+fermion:Comp:Zero}
The zero mode part of the daisy tadpole is
\begin{equation}
    V'^\bullet_{\text{DAISY}}  = - \frac{T}{8 \pi} (\lambda \phi) M .
\end{equation}
We solve the gap equation to second order in $\lambda$ and in $y$, which generates the daisy and super-daisy diagrams up to 4 loops. The HPD tadpole is
\begin{equation}
\begin{aligned}
    V'^\bullet_{\text{DAISY}} &= (\lambda\phi) \frac{-TM}{8\pi} \\
&\supset (\lambda\phi)\, y^2 \left[ -\frac{T^3}{96 \pi  m} + \frac{\lambda  T^5}{4608 \pi  m^3} + \frac{\lambda ^2 T^5}{49152 \pi^3 m^3}-\frac{\lambda ^2 T^7}{147456 \pi  m^5} \right] .
\end{aligned}
\label{eq:1vev+fermion:TadpoleZero}
\end{equation}
The explicit result for the Feynman diagrams to 4 loops is (the first diagram is computed in Appendix~\ref{App:FermionSunsetTAD})
{\setlength{\belowdisplayskip}{0pt}%
\begin{align}
+\frac{1}{2}
\SFdiag{SF_ZeroMode_D1}
&= -(\lambda \phi)\frac{T^3 y^2}{96 \pi  m}, \quad &&\mathcal{O}(\alpha^{-1}_\lambda \alpha^1_y \beta^1) \\
+\frac{1}{2}
\SFdiag{SF_ZeroMode_D2}
& = (\lambda \phi)\frac{\lambda  T^5 y^2}{4608 \pi  m^3},\quad && \mathcal{O}(\alpha^1_y \beta^1) \\
+\frac{1}{4}
\SFdiag{SF_ZeroMode_D3a}
+\frac{1}{2}
\SFdiag{SF_ZeroMode_D3b}
&=0, \quad  && \mathcal{O}(\alpha^{-1}_\lambda \alpha^1_y \beta^2) \\
\frac{3}{8}
\SFdiag{SF_ZeroMode_D4}
&= -(\lambda \phi)\frac{\lambda^2 T^7 y^2}{147456 \pi  m^5}, \quad  && \mathcal{O}(\alpha^{1}_\lambda \alpha^1_y \beta^1)
\end{align}}
{\setlength{\abovedisplayskip}{0pt}%
\begin{align}
+\frac{3}{8}
\SFdiag{SF_ZeroMode_D5a}
+\frac{1}{4}
\SFdiag{SF_ZeroMode_D5b}
+\frac{1}{8}
\SFdiag{SF_ZeroMode_D5c}
+\frac{1}{4}
\SFdiag{SF_ZeroMode_D5d}
+\frac{1}{4}
\SFdiag{SF_ZeroMode_D5e}
&=(\lambda \phi)\frac{\lambda^2 T^5 y^2}{49152 \pi^3  m^3}, \quad  && \mathcal{O}(\alpha^{-1}_\lambda \alpha^1_y \beta^3) \\
+\frac{3}{4}
\SFdiag{SF_ZeroMode_D6a}
+\frac{1}{4}
\SFdiag{SF_ZeroMode_D6b}
+\frac{1}{4}
\SFdiag{SF_ZeroMode_D6c}
+\frac{1}{4}
\SFdiag{SF_ZeroMode_D6d}
&=0, \quad  && \mathcal{O}(\alpha^1_y \beta^2)
\end{align}}
Each diagram is matched by one term of Eq.~\eqref{eq:1vev+fermion:TadpoleZero}, and the diagrams that vanish correspond to terms absent from the HPD solution, so HPD reproduces the correct result.

\paragraph{Double fermion loop, $\mathcal{O}(\lambda^0,y^4)$.}
\label{sec:1vev+fermion:y4}
Solving the gap equation to fourth order in $y$, the HPD tadpole contains
\begin{equation}
    V'^\bullet_{\text{DAISY}}  \supset (\lambda\phi) \left[
    \frac{y^4 T^5}{2304 \pi  m^3}
    \right] .
\end{equation}
The explicit result for the Feynman diagram to 3 loops is
\begin{equation}
-\frac{1}{2}
\SFdiag{SF_ZeroModeY4_D1} = (\lambda \phi) \frac{y^4 T^5}{2304 \pi m^3}, \qquad \mathcal{O}(\alpha^{-1}_\lambda \alpha^2_y \beta^1) .
\end{equation}
In Appendix~\ref{App:doubleFermionSUN} we perform this thermal integral explicitly and show that it is a $\beta^1$ term with no $\beta^2$ term. To $\mathcal{O}(\beta^2)$ the fermion loops can therefore be treated without any overlapping momenta consideration, i.e.\ they behave like a daisy chain. 

\subsubsection{Non-zero mode tadpole: Daisy/Super-Daisy contributions to 3-loops} \label{sss:1vev+fermion:Comp:NonZero}
The non-zero mode part of the daisy tadpole is
\begin{equation}
    V'^\times_{\text{DAISY}}  = \frac{T^2}{24} (\lambda \phi) - \frac{L_R}{32 \pi^2} (\lambda \phi)  M^2 .
\end{equation}
The first term is the leading contribution and is trivially captured by HPD. The second term is resummed through its dependence on $M$. We solve the gap equation to first order in $\lambda$ and second order in $y$, which generates the daisy diagrams to 3 loops, and obtain
\begin{equation}
V'^{\times, \,\text{log}}_{\text{DAISY}} = (\lambda \phi) \,y^2 \left[ -\frac{L T^2 }{192 \pi ^2} + \frac{\lambda  L T^3 }{3072 \pi ^3 m} \right].
\label{eq:1vev+fermion:TadpoleNonZero}
\end{equation}
The explicit result for the Feynman diagrams to 3 loops is (the first diagram is computed in Appendix~\ref{App:FermionSunsetTAD})
\begin{align}
+\frac{1}{2}
\SFdiag{SF_NonZeroMode_D1}
&= (\lambda \phi)\frac{T^2 y^2}{384 \pi^2}\big(L_f-3L_R\big), \quad  && \mathcal{O}(\alpha^{-2}_\lambda \alpha^1_y \beta^2) \\+\frac{1}{4}
\SFdiag{SF_NonZeroMode_D2}
&= (\lambda \phi)\frac{ \lambda T^3 y^2 L_R}{3072 \pi^3 m}, \quad  && \mathcal{O}(\alpha^{-2}_\lambda \alpha^1_y \beta^3) .
\end{align}
The terms with a logarithm are counted in the same way as the others, with each fermion loop contributing a factor $\alpha_y$. For the first diagram both loops are hard, so the fermion loop cannot be evaluated at zero external momentum, and the daisy tadpole~\eqref{eq:1vev+fermion:TadpoleNonZero} alone does not reproduce it. The difference,
\begin{equation}
(\lambda\phi)\frac{y^2T^2}{384\pi^2}\big(L_f-3L_R\big)+(\lambda\phi)\frac{y^2T^2L_R}{192\pi^2}=(\lambda\phi)\frac{y^2T^2}{384\pi^2}\big(L_f-L_R\big) \ ,
\end{equation}
is exactly the scalar-line part of $\big[\tfrac{d}{d\phi}V_{\rm FS}\big]-V'_{\rm sub}$ in Eq.~\eqref{eq:1vev+fermion:HPDresult}. With the fermion sunset and its subtraction included, HPD reproduces the correct result. The second diagram is already $\mathcal{O}(\beta^3)$ and is quoted only as a check of the resummation.

\subsubsection{Sunset potential: Contributions to 3-loops} 

\label{sss:1vev+fermion:Comp:Sunset}
The Yukawa correction to the scalar mass enters the sunset potential, 
\begin{gather}
V_{\rm sunset}=-\tfrac{1}{12}(\lambda\phi)^2\mathcal{H}_3(M,M,M)
\end{gather}
through $M$. The tadpole $\frac{d}{d\phi}V_{\rm sunset}$ has two pieces: the derivative of the mass, $\partial_\phi m^2=\lambda\phi$, which gives the sunset tadpole with a mass insertion, and the derivative of the explicit $(\lambda\phi)^2$, which gives the lollipop.
Solving the gap equation to second order in $y$ and inserting it, the HPD solution is
\begin{align}
    V'_{\text{SUN}} &\supset - (\lambda \phi)^3 y^2 \frac{T^4 }{2304 \pi^2 m^4}, \label{eq:1vev+fermion:SUN}\\
    V'_{\text{LOL}} &\supset (\lambda \phi)\, \lambda y^2 \frac{T^4 }{1152 \pi^2 m^2}. \label{eq:1vev+fermion:LOL}
\end{align}
The explicit result for the Feynman diagrams to 3 loops, computed from the mixed fermion and scalar vacuum sunset in Appendix~\ref{App:MixedSunset}, is
\begin{align}
+\frac{1}{2}\left(
\SFdiag{SF_Sunset_D1a}
+
\SFdiag{SF_Sunset_D1b}
\right) &= -(\lambda \phi)^3 y^2 \frac{T^4 }{2304 \pi^2 m^4}, \quad \mathcal{O}(\alpha^1_y \beta^2 \gamma^2) \\
+\frac{1}{2}\left(
\SFdiag{SF_Sunset_D2}
\right) &= (\lambda \phi) \lambda y^2 \frac{T^4 }{1152 \pi^2 m^2}, \quad \mathcal{O}(\alpha^{-1}_\lambda \alpha_y \beta^2) .
\end{align}

Comparing each diagram to Eqs.~\eqref{eq:1vev+fermion:SUN}--\eqref{eq:1vev+fermion:LOL}, HPD reproduces the correct result: resumming the scalar mass captures the $\beta^2$ contribution of the 3-loop sunset diagrams with two fermion propagators.

\subsubsection{Fermion tadpole: do we need to dress the fermion propagator?} \label{sss:1vev+fermion:Comp:FermionTadpole}

The Yukawa coupling also gives a new tadpole, whose leading term is
\begin{equation}
    +1 \TADdiag[valign=c,scale=1]{FermionTAD_Scalar1} = y \frac{m_f T^2}{6} , \qquad \mathcal{O}(\alpha_\lambda^{-1}\alpha_y^1).
\end{equation}
We explicitly check whether $\mathcal{O}(\beta^2)$ accuracy requires dressing the fermion propagator, i.e.\ solving a fermion gap equation and inserting $M_f$ in the fermion tadpole. 
The fermion gap equation is
\begin{equation}
    \GAPdiag[valign=c,scale=1]{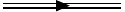} =
    \GAPdiag[valign=c,scale=1]{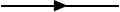} +
    \GAPdiag[scale=1]{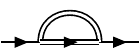}, \qquad
    +1 \TADdiag[valign=c,scale=1]{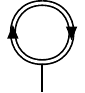} = y \frac{M_f T^2}{6} \ .
\end{equation}
We list the first diagrams that the resummed fermion tadpole would include,
\begin{align}
+1 \TADdiag[valign=c,scale=1]{FermionTAD_Scalar1} &= y \frac{m_f T^2}{6}, \quad \mathcal{O}(\alpha_\lambda^{-1}\alpha_y^{1}\beta^0\gamma^0) \\
+\TADdiag[valign=c,scale=1]{FermionTAD_Scalar1} \text{[$L_f$  term]} &= y \frac{m_f^3}{4 \pi^2} L_f,\quad \mathcal{O}(\alpha_\lambda^{-3}\alpha_y^{2}\beta^2 \gamma^2) \\
+ \SFdiag{SF_FermionTad_D1}
\text{[log term]} &= y^3 \frac{T^2 m_f}{96 \pi^2} \big(L_f+2L_R\big) , \quad \mathcal{O}(\alpha_\lambda^{-3}\alpha_y^{2}\beta^2\gamma^0) .
\end{align}
The next diagrams are $\mathcal{O}(\beta^3)$, here with the naive results,
\begin{align}
+ \SFdiag{SF_FermionTad_D2}
\text{[$L_f$  term]} &=  y^3 \frac{-3 T m m_f}{16 \pi^3} L_f , \quad \mathcal{O}(\alpha_\lambda^{-4}\alpha_y^{2}\beta^3\gamma^0)\\
+ \SFdiag{SF_FermionTad_D1} \text{[$L_R\,L_f$ term]} &= y^3 \frac{-3 m^2 m_f}{64 \pi^4} L_R L_f, \quad \mathcal{O}(\alpha_\lambda^{-5}\alpha_y^{2}\beta^4\gamma^0) .
\end{align}
To be accurate to $\mathcal{O}(\beta^2)$ only three terms are needed. The first two come from the fermion thermal potential, $y F_1(m_f)$, and need no dressing. The non-trivial one is the third diagram, the reverse fermion sunset tadpole (RFS). It is the derivative of the fermion sunset $V_{\rm FS}$ with respect to the fermion mass, and is therefore already contained in $\big[\tfrac{d}{d\phi}V_{\rm FS}\big]$ of Eq.~\eqref{eq:1vev+fermion:VprimeHPD}. Its true value differs from the naive one, $+y^3I_1F_3$ (with $I_1$ and $F_3$ as given in Sec.~\ref{sss:1vev+fermion:Def:Lagrangian} and Table~\ref{tab:1vev+fermion:fermion_loop_int}), and is derived in Appendix~\ref{Subapp:RevFerSunTAD}. Solving a fermion gap equation is therefore not needed: the one-loop fermion tadpole and the fermion sunset are enough.

The reason why the fermion gap equation is not needed can be understood more generally. Fermions are anti-periodic under translation around the Euclidean time circle, $\tau \rightarrow \tau + 1/T$, such that $\psi (\tau + 1/T, \vec x) = - \psi (\tau, \vec x)$. Expanding in Fourier modes, the boundary condition requires $e^{i \omega_n/T} = -1$, implying $\omega_n = (2n+1) \pi T$ and making the lowest frequency to be $\pi T$. Thus, the momentum flowing through any fermion line is hard, $P\sim\pi T$, and the fermion self-energy is only ever needed at hard external momentum.

This means that the scalar zero mode does not produce infrared enhanced correction to the self-energy of the fermions. The correction to the fermion self-energy coming from scalar zero mode is supressed by a factor of $m/T$, rather than being enhanced, as is the case for scalars. 
This traces back, of course, to chiral symmetry and technical naturalness. 

The fermion mass term is odd under the discrete chiral transformation $\psi\to\gamma_5\psi$, $\phi\to-\phi$, which is a symmetry of the Lagrangian. This implies that any thermal contribution to the fermion mass must vanish as $m_f \rightarrow 0$. Thus, we can show that $\delta m_f \sim y^2 m_f L_f/16\pi^2$, with no factors of $T^2$. The thermal corrections of order $y^2T^2$ instead preserve chirality and they modify the fermion dispersion relation, but do not contribute to the mass term $\bar\psi\psi$. These corrections are what is often referred to as thermal mass of the fermions. However, we emphasize that these corrections do not shift $m_f$ and as such do not need to be resummed.

In terms of the power counting, each fermion self-energy insertion on a fermion line costs a factor of $y^2
$, which in our power counting is equivalent to $ \alpha_y \alpha_\lambda^{-2} \beta^2 \sim\mathcal O(\beta^2)$. The first such insertion gives the RFS tadpole, which is indeed of $\mathcal{O}(\beta^2)$ and is included through the fermion sunset.

\subsubsection{Fermion logarithm in the scalar gap equation} \label{sss:1vev+fermion:Comp:FermionLog}
The scalar gap equation also receives the log correction $F_2\supset \frac{3 L_f m_f^2}{4\pi^2}$ (Table~\ref{tab:1vev+fermion:fermion_loop_int}). Its leading contribution to the tadpole is the first diagram of Sec.~\ref{sss:1vev+fermion:Comp:Zero} with the log term of the fermion loop,
\begin{equation}
    +\frac12 \SFdiag[valign=c,width=1cm]{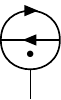} [L_f \text{ term}] \sim (\lambda \phi) y^2 \left( \frac{T}{m}\right) \left( L_f m_f^2 \right) = (\lambda \phi T^2) \frac{y^4 \phi^2}{m T} , \qquad \mathcal{O}(\alpha_\lambda^{-3}\alpha_y^{2}\beta^3\gamma^2) .
\end{equation}
The correction starts at $\mathcal{O}(\beta^3)$, so the fermion log term is not needed in the scalar gap equation for $\mathcal{O}(\beta^2)$ accuracy. We still write it in Eq.~\eqref{eq:1vev+fermion:GAPhighT}, since it is part of $F_2$, but its effect is beyond the accuracy of Eq.~\eqref{eq:1vev+fermion:HPDresult}.

\subsubsection{Summary of the new contributions from fermions} \label{ss:1vev+fermion:Summary}

At $\mathcal{O}(\beta^2)$ , the fermion contributes to the tadpole in three ways: (1) a correction to the scalar tadpole, (2) the fermion tadpole itself and its corrections, and (3) the sunset potential with fermion loops.

\begin{enumerate}
\item In the correction to the scalar tadpole, the overlapping momenta can be neglected to $\mathcal{O}(\beta^2)$, so the scalar mass resummed with the one-loop fermion self-energy captures the whole fermion daisy chain (Secs.~\ref{sss:1vev+fermion:Comp:Zero} and \ref{sss:1vev+fermion:Comp:NonZero}).
\item One might expect the same pattern for the fermion tadpole, but the first terms of the series show that it can be truncated to the first term at $\mathcal{O}(\beta^2)$. This avoids a fermion gap equation and the external non-zero Matsubara modes (Sec.~\ref{sss:1vev+fermion:Comp:FermionTadpole}). However, note that a hypothetical generalization of HPD to $\beta^3$ accuracy would necessitate including the fermion gap equation.
\item For the first correction to the sunset potential (3-loop diagrams with two fermion propagators), resumming the scalar mass captures the $\mathcal{O}(\beta^2)$ contribution (Sec.~\ref{sss:1vev+fermion:Comp:Sunset}).
\end{enumerate}
In summary, including the fermion self-energy in the scalar gap equation deals with the $\beta^2$ contributions of (1) and (3), and adding the two-loop fermion sunset with its subtraction tadpole captures the remaining $\beta^2$ contributions: the reverse fermion sunset tadpole of topology (2), and the part of the non-zero mode tadpole of (1) for which the fermion loop cannot be taken at zero external momentum.

To estimate the $\beta$-order of subleading diagrams we neglect the overlapping momenta between scalar and fermion loops. This gives wrong quantitative values, but it parametrically correctly estimates, or under-estimates, the $\beta$-order of the diagram.

\subsection{Proof by Comparison to Dimensional Reduction}
In this section, we compare the HPD tadpole of Eq.~\eqref{eq:1vev+fermion:HPDresult} analytically with dimensional reduction (DR). In DR the non-zero Matsubara modes are integrated out and the theory is matched onto a 3D EFT theory. Since the fermion has no zero Matsubara mode, so it is integrated out completely, together with the non-zero modes of the scalar. The three-dimensional effective theory contains only the scalar zero mode $\phi_3$,
\begin{equation}
\mathcal{L}_3 = \frac12(\partial_i\phi_3)^2 + \frac12 m_3^2\phi_3^2 + \frac{\lambda_3}{4!}\phi_3^4 \ ,
\label{eq:1vev+fermion:DR:L3}
\end{equation}
and every effect of the fermion is contained in the matching of $m_3^2$, $\lambda_3$ and $\phi_3$. The DR potential is $V_{\rm DR}=T\big(V_3^{\rm LO}+V_3^{\rm NLO}+V_3^{\rm NNLO}\big)$, computed to two loops in 3D with DRalgo~\cite{Ekstedt:2022bff}. With the 3D mass $M_3^2=m_3^2+\frac12\lambda_3\phi_3^2$ and $\ell(x)\equiv\ln(\mu_3/x)$, the individual terms in the potential is given by
\begin{align}
V_3^{\rm LO} &= \frac12 m_3^2\phi_3^2+\frac{\lambda_3}{24}\phi_3^4 \ , \qquad
V_3^{\rm NLO} = -\frac{M_3^3}{12\pi} \ , \label{eq:1vev+fermion:DR:V01}\\
V_3^{\rm NNLO} &= \frac{\lambda_3M_3^2}{128\pi^2} - \frac{\lambda_3^2\phi_3^2}{192\pi^2}\Big[\frac12+\ell(3M_3)\Big] \ . \label{eq:1vev+fermion:DR:V2}
\end{align}
These are the expressions of the single scalar theory~\cite{Berthiaume:2026dkt}: the fermion enters only through the parameters.

\paragraph{Matching}
At leading order, matching to the 4D theory gives the 3D parameters as
\begin{equation}
m_3^2=\nu^2+T^2\Big(\frac{\lambda}{24}+\frac{y^2}{6}\Big),\qquad \lambda_3=T\lambda,\qquad \phi_3^2=\frac{\phi^2}{T} \ ,
\label{eq:1vev+fermion:DR:matchLO}
\end{equation}
where $y^2T^2/6$ is the $T^2$ (non-zero mode) term of the fermion loop $y^2F_2(m_f)=y^2\big(T^2/6+3L_fm_f^2/4\pi^2\big)$ in the gap equation~\eqref{eq:1vev+fermion:GAPhighT} (Table~\ref{tab:1vev+fermion:fermion_loop_int}). Its log term, $3y^2L_fm_f^2/4\pi^2=\tfrac12\,(3y^4L_f/2\pi^2)\,\phi^2$, is the fermion part of $\lambda_3$ at next-to-leading order, Eq.~\eqref{eq:1vev+fermion:DR:matchNLO}. At next-to-leading order, with $L_f=L_R+4\log2$ and 
\begin{equation}
\begin{aligned}
\rho_y &\equiv \frac{\lambda}{24}+\frac{y^2}{6}
+\frac{\lambda^2}{\pi^2}\Big(\frac{L_R}{768}-\frac{\gamma_E}{192}+\frac{\ln A_G}{16}+\frac{1}{96}\ln(\mu_3/\bar\mu)\Big)\\
&\quad-\frac{\lambda y^2}{384\pi^2}\big(3L_R+L_f\big)+\frac{y^4}{96\pi^2}\big(2L_R-L_f\big) \ ,
\end{aligned}
\label{eq:1vev+fermion:DR:rho}
\end{equation}
the 3D parameters are
\begin{align}
m_3^2 &= \nu^2\Big(1-\frac{\lambda L_R}{32\pi^2}-\frac{y^2L_f}{8\pi^2}\Big)+T^2\rho_y \ , \nonumber\\
\lambda_3 &= T\Big[\lambda\Big(1-\frac{3\lambda L_R}{32\pi^2}-\frac{y^2L_f}{4\pi^2}\Big)+\frac{3y^4L_f}{2\pi^2}\Big] \ , \nonumber\\
\phi_3^2 &= \Big(1+\frac{y^2L_f}{8\pi^2}\Big)\frac{\phi^2}{T} \ .
\label{eq:1vev+fermion:DR:matchNLO}
\end{align}
The last line is the normalisation of the zero mode by the hard fermion loop.

We compare HPD with the DR potential in which only the tree-level 3D potential is matched at NLO,
\begin{equation}
V_{\rm DR}^{\rm mix}\equiv T\Big(V_3^{\rm LO}\big|_{\rm NLO\ matching} + V_3^{\rm NLO}\big|_{\rm LO\ matching} + V_3^{\rm NNLO}\big|_{\rm LO\ matching}\Big) \ ,
\label{eq:1vev+fermion:DR:Vmix}
\end{equation}
i.e.\ $V_3^{\rm LO}$ is evaluated with $m_3^2$, $\lambda_3$, $\phi_3$ of Eq.~\eqref{eq:1vev+fermion:DR:matchNLO}, while $V_3^{\rm NLO}$ and $V_3^{\rm NNLO}$ use those of Eq.~\eqref{eq:1vev+fermion:DR:matchLO}. Its difference from the potential with NLO matching in all three parts, $V_{\rm DR}^{\rm NLO}$, starts at $1/\pi^3$, so the two are equivalent at the order we work.

\paragraph{Comparison}
We expand the HPD tadpole~\eqref{eq:1vev+fermion:HPDresult} and $V'^{\,\rm mix}_{\rm DR}=dV_{\rm DR}^{\rm mix}/d\phi$ to fourth order in the couplings, i.e.\ all terms $\lambda^ay^{b}$ with $a+b/2\le4$ ($\nu^2$, $\phi$ and $T$ not expanded), and then compare them order by order in $1/\pi$.
\begin{itemize}
\item $\mathcal{O}(\pi^0)$: $V'_{\rm HPD}$ and $V'^{\,\rm mix}_{\rm DR}$ are identical. The $T^2$ part of the fermion tadpole in $V'_{\rm HPD}$, $yF_1(m_f)\supset y^2T^2\phi/6$, matches in $V'^{\,\rm mix}_{\rm DR}$ the derivative of the fermion thermal mass term $\frac12\frac{y^2T^2}{6}\phi^2$ of $V_3^{\rm LO}$.
\item $\mathcal{O}(1/\pi)$: $V'_{\rm HPD}$ and $V'^{\,\rm mix}_{\rm DR}$ are identical. The scalar zero-mode tadpole in $V'_{\rm HPD}$, $-\frac{T}{8\pi}(\lambda\phi)M$ with the fermion thermal mass inside $M$, matches in $V'^{\,\rm mix}_{\rm DR}$ the derivative of $T\,V_3^{\rm NLO}=-TM_3^3/12\pi$.
\item $\mathcal{O}(1/\pi^2)$: $V'_{\rm HPD}$ and $V'^{\,\rm mix}_{\rm DR}$ are identical. The log part of the fermion tadpole in $V'_{\rm HPD}$, $yF_1(m_f)\supset y^4L_f\phi^3/4\pi^2$, matches in $V'^{\,\rm mix}_{\rm DR}$ the $3y^4L_f/2\pi^2$ term of $\lambda_3$. In $V'^{\,\rm mix}_{\rm DR}$ the $\lambda y^2L_f$ terms of $\lambda_3$ and $\phi_3$ cancel, so, as in $V'_{\rm HPD}$, no $\lambda y^2\phi^3$ term appears. The $y^4T^2\phi$ and $\lambda y^2T^2\phi$ terms of $V'^{\,\rm mix}_{\rm DR}$ come from $T^2\rho_y$ in $m_3^2$ together with the normalisation of $\phi_3$,
\begin{equation}
V^{\rm mix}_{\rm DR}\supset\frac12\phi^2\,T^2\left[\frac{y^4}{96\pi^2}\big(L_f+2L_R\big)+\frac{\lambda y^2}{384\pi^2}\big(L_f-3L_R\big)\right] .
\end{equation}
The derivative of the first term is the RFS tadpole $y^3\frac{T^2m_f}{96\pi^2}(L_f+2L_R)$ in the second line of Eq.~\eqref{eq:1vev+fermion:HPDresult}. The derivative of the second term, $(\lambda\phi)\frac{y^2T^2}{384\pi^2}(L_f-3L_R)$, is the sum of the scalar-line remainder $(\lambda\phi)\frac{y^2T^2}{384\pi^2}(L_f-L_R)$ in the second line of Eq.~\eqref{eq:1vev+fermion:HPDresult} and of the fermion thermal mass $y^2T^2/6$ inside the daisy term $-(\lambda\phi)\frac{M^2L_R}{32\pi^2}$, which gives $-(\lambda\phi)\frac{y^2T^2L_R}{192\pi^2}$. The remaining terms are those of the single scalar theory~\cite{Berthiaume:2026dkt}.
\end{itemize}
Therefore, through fourth order in the couplings,
\begin{equation}
V'^{\,\rm mix}_{\rm DR}-V'_{\rm HPD} = \mathcal{O}\big(1/\pi^3\big) \ ,
\label{eq:1vev+fermion:DR:diff}
\end{equation}
and the same holds for $V'^{\,\rm NLO}_{\rm DR}$, where all three parts are matched at NLO, since the two DR potentials first differ at $1/\pi^3$. We checked both explicitly. HPD and DR therefore agree for every term up to and including $1/\pi^2$, i.e.\ to $\mathcal{O}(\beta^2)$, and first differ at $1/\pi^3$, beyond the accuracy of either.

\section{Single scalar field theory with explicit cubic coupling } \label{s:1scalarCUBIC}

In this section we consider a scalar potential without $\mathbb{Z}_2$ symmetry. Such extensions will contain $\phi^3$ terms, which are of particular interest for phase transitions, as they can generate a barrier at tree level~\cite{Chung:2012vg}.
For HPD, this explicit cubic terms adds to the field-dependent one ($\sim \lambda \phi$), so that the full cubic coupling is $c_3=\lambda\phi+\kappa$ and tadpoles and sunsets no longer vanish at $\phi=0$.

However, this extensions yields a gap equation that is unaffected. It will still contain only the quartic vertex, and bubble diagrams with two cubic vertices are excluded from it whether the vertices are field-dependent or not. This implies that the HPD procedure developed in~\cite{Berthiaume:2026dkt} therefore applies without modification once $c_3$ is used in the tadpole and in the sunset, and that it remains accurate to $\mathcal{O}(\beta^2)$

This theory will contain subset of diagrams that are exactly the same as of the $\kappa = 0$ theory, with substitution $\lambda \phi \rightarrow \kappa$ in some of them. Therefore, in this section we will only show contributions to the potentials that are new. The thermal integrals used in this section are defined in Appendix~\ref{a.thermalint}.

\subsection{Definitions}
\subsubsection{Lagrangian and Feynman Rules} \label{ss:1scalarCUBIC:Def}

The Lagrangian and tree level potential are defined:
\begin{align}
    \mathcal{L} &= \frac{1}{2} \partial _\mu \phi \partial^\mu \phi -  V_\textrm{tree}\\
     V_\textrm{tree}&=  \frac{1}{2} \nu^2 \phi^2  + \frac{\lambda}{4!} \phi^4 + \frac{\kappa}{3!} \phi^3  \ ,
\end{align}
where we define the field-dependent masses, the cubic couplings and the scalar propagator
\begin{align}
m^2 = \frac{\partial^2 V_0}{\partial \phi^2} = \nu^2 + \frac12 \lambda \phi^2 + \kappa \phi, \quad \quad
&c_{3} = \frac{\partial^3 V_0}{\partial \phi^3} = \lambda \phi + \kappa\\
\textrm{Scalar propagator: }& \frac{1}{k^2+m^2}\ .
\end{align}
The Feynman rules are identical to the single-scalar theory analyzed in \cite{Berthiaume:2026dkt}, with the cubic vertex $\lambda \phi$ replaced by $c_3$ above.

\subsubsection{Diagrams and Power Counting} \label{sss:1scalarCUBIC:Def:Diagrams}

We illustrate $\phi$ propagators with solid lines and the non-zero (zero) mode loops with $\times$ ($\bullet$). The leading potential and tadpole are respectively: 
\begin{align}
 -\frac{1}{2}
        \includegraphics[valign=c, scale=1]{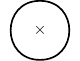} &=
        m^2 \frac{T^2}{24} \ , \\ 
 -\frac{1}{2}
        \includegraphics[valign=c, scale=1]{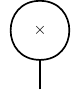} &=
        (\lambda \phi ) \frac{T^2}{24} \ .
\end{align}

The subleading diagrams are categorized by factoring out $(\lambda \phi) T^2$ for tadpole diagrams, and $m^2 T^2$  for potential diagrams, and then use these parameters:
\begin{equation}
    \alpha = \frac{\lambda T^2}{m^2 }, \quad \quad 
    \beta = \frac{\lambda T}{\pi m} , \quad \quad
    \gamma = \frac{\phi}{T} , \quad \quad
    \delta = \frac{\kappa}{\lambda \phi}\ . 
    \label{eq:1scalarCUBIC:parameters}
\end{equation} 
where $\delta$ represents the ratio between the 3-point VEV and explicit couplings. We once again retain the $1/\pi$ factor in the definition of $\beta$ to connect to the $\pi$-expansion in DR. The new leading tadpole is $\mathcal{O}(\delta)$ in this convention as we factor out $(\lambda \phi)
T^2$ as before
\begin{align}
 -\frac{1}{2}
        \includegraphics[valign=c, scale=1]{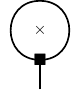} &=
        \kappa \frac{T^2}{24}, \quad \quad \mathcal{O}(\delta) \ .
        \label{eq:1scalarCUBIC:LeadingKAPPAtad}
\end{align}

To classify diagrams according to their importance for the finite-temperature calculation, we label each diagram by its order $\mathcal{O}(\alpha^r \beta^s \gamma^t \delta^u)$.

\subsection{Hybrid Partial Dressing Construction of $V_\mathrm{eff}$} \label{sss:1scalarCUBIC:Def:HPD}

The procedure for HPD starts by solving the gap equation
\begin{align} \begin{array}{ccccccc}
    \includegraphics[valign=c,width=1cm]{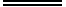}
    & = & 
    \includegraphics[valign=c,width=1cm]{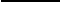}
    & + &
    \raisebox{1.5pt}{\includegraphics[width=1.8cm]{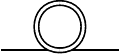}}
     \\
    M^{2} &=&  m^2 &+& \frac{\lambda}{2} \left(\frac{T^2}{12} - \frac{T M}{4 \pi} -\frac{M^2}{16\pi^2}L_R  \right)   \ .
\end{array} \end{align}
Then, we insert the solutions of the gap equation into the HPD potential
\begin{equation}\begin{aligned}
    V_{\text{HPD}} &= \frac{-1}{2} \int \left( \includegraphics[valign=c,width=1.5cm]{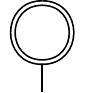} + \includegraphics[valign=c,width=1.5cm]{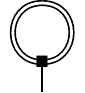} \right) d \phi \\
     &- \frac{1}{12} \left(\includegraphics[valign=c,width=1.5cm]{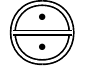}  + 2 \includegraphics[valign=c,width=1.5cm]{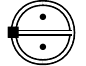}  +  \includegraphics[valign=c,width=1.5cm]{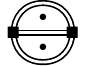} 
     \right)  \ .
\end{aligned}\end{equation} 
The first term gives the familiar daisy and superdaisy tadpoles, separating contributions coming from the zero mode  and non-zero mode:
\begin{align}
    V'^\bullet_{\text{DAISY}} &= \frac{-1}{2} \left( \includegraphics[valign=c,width=1.5cm]{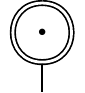} + \includegraphics[valign=c,width=1.5cm]{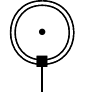}  \right) \label{eq:1scalarCUBIC:DaisyZeroTAD} \ ,\\
    V'^\times_{\text{DAISY}} &= \frac{-1}{2} \left( \includegraphics[valign=c,width=1.5cm]{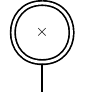} + \includegraphics[valign=c,width=1.5cm]{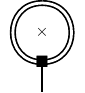}  \right) \label{eq:1scalarCUBIC:DaisyNONTAD}  \ ,
\end{align}
and the second term is the 2-loop sunset potential:
\begin{equation}
    V_{\text{SUN}} = 
    - \frac{1}{12} \left(\includegraphics[valign=c,width=1.5cm]{Tadpole_diagrams/VACUUMsunset_RESUM_Scalar111.pdf}  + 2 \includegraphics[valign=c,width=1.5cm]{Tadpole_diagrams/VACUUMsunset_RESUM_Scalar111_Cubic1.pdf}  +  \includegraphics[valign=c,width=1.5cm]{Tadpole_diagrams/VACUUMsunset_RESUM_Scalar111_Cubic2.pdf} 
     \right) \ . \label{eq:1scalarCUBIC:SunsetPOT}
\end{equation}
\subsection{Practical Summary of the Complete Procedure} \label{ss:1scalarCUBIC:Recipe}
For a scalar with an explicit cubic coupling the procedure is that of ref.~\cite{Berthiaume:2026dkt} with $\lambda\phi\to c_3$ in the tadpole and in the sunset.
\begin{enumerate}
\item \textbf{Tree-level mass and cubic coupling.} Write out $m^2=\nu^2+\kappa\phi+\tfrac12\lambda\phi^2$ and $c_3=\lambda\phi+\kappa$.
\item \textbf{Gap equation.} Solve $M^2=m^2+\tfrac{\lambda}{2}I_1(M)$. Only the quartic vertex enters; bubbles with two cubic vertices are not included, whether the vertices are field dependent or explicit.
\item \textbf{Daisy tadpole.} Evaluate $V'_{\rm daisy}=\tfrac12c_3\,I_1(M)$.
\item \textbf{Integration.} Integrate the daisy tadpole from the origin, solving the gap equation at each point,
$\int_0^\phi d\phi'\,\tfrac12c_3(\phi')\,I_1\big(M(\phi')\big)$.
\item \textbf{Sunset.} Add the sunset potential with the full cubic coupling and the resummed mass,
$V_{\rm SUN}=-\tfrac{1}{12}c_3^2\,\mathcal{H}_3(M,M,M)$, Eq.~\eqref{eq:1scalarCUBIC:SunsetPOT}.
\end{enumerate}
The HPD potential is $V_{\rm HPD}=V_{\rm tree}$ plus the results of steps 4 and 5. No subtraction is needed, since the gap equation contains no bubble.
\subsection{Proof by Diagrammatic Expansion} \label{s:1scalarCUBIC:HPDvsFeynman}

We now show that the two tadpoles and the potential in Eqns.~(\ref{eq:1scalarCUBIC:DaisyZeroTAD} - \ref{eq:1scalarCUBIC:SunsetPOT}) 
recover the complete thermal potential to all  orders in $\alpha, \gamma$, up to and including order $\beta^2$. We obviously can not go explicitly to all orders in $\alpha$. However, by going to order $\beta^2$ for each tadpole type and adding an extra non-zero mode loop, we capture the first term of the non-zero mode daisy chain of that diagram. We can then reasonably infer that HPD also covers the rest of the daisy chain.

Accordingly, the daisy and super-daisy contributions are evaluated at 3 loops in the zero‑mode tadpole and at 2 loops in the non‑zero mode tadpole. Additionally, the sunset potentials are evaluated to 3 loops, as they are of order $\beta^2$ at 2 loops. Note that we present only contributions up to order $\beta^2$, as any $\beta^3$ terms arising even at the loop orders considered are beyond the accuracy we aim for.

This will show that the final HPD tadpole result, correct to order $\beta^2$, is
 \begin{equation}\begin{aligned}
     V_{\text{HPD}} &=  \int  \frac{1}{2} (\lambda \phi + \kappa )\left[\frac{T^2}{12} -\frac{TM}{4\pi} - \frac{M^2 L_R}{16\pi^2}  \right]  d\phi \\ &+ (\lambda \phi + \kappa )^2 \frac{T^2}{384 \pi^2}  \left\{ \log\left(\frac{M^2}{\Bar{\mu}T}\right) + 1.65 \right\} 
       \ ,
\end{aligned}\end{equation}
 \begin{equation}
    M^{2} =  m^2+ \frac{\lambda}{2} \left(\frac{T^2}{12} - \frac{T M}{4 \pi} -\frac{M^2}{16\pi^2}L_R  \right)  \ .
\end{equation}

\subsubsection{Zero mode tadpole: Daisy/Super-Daisy contributions to 4-loops}

The new daisy and super-daisy contributions from the zero mode tadpole (Eq.~\ref{eq:1scalarCUBIC:DaisyZeroTAD}) is given by:
\begin{equation}
    V'^\bullet_{\text{DAISY}} \supset -\frac{T}{8 \pi} \left( \kappa M \right) \ .
\end{equation}
We solve the gap equations to second-order in quartic couplings to generate daisy and super-daisy diagrams to 3 loops. The HPD tadpole 
solution to $\mathcal{O}(\beta^2 \delta)$ is
\begin{equation}
V'^\bullet_{\text{DAISY}} = \kappa 
      \left[ -\frac{m T}{8 \pi } 
      -\frac{\lambda  T^3}{384 \pi  m}  
       +\frac{\lambda ^2 T^5}{36864 \pi  m^3}  
       -\frac{\lambda ^3 T^7}{1769472 \pi  m^5}  
       +\frac{\lambda  T^2}{128 \pi ^2} \right] 
         \ ,
\label{eq:1scalarCUBIC:HPD_Zerodaisy}
\end{equation}
which is the same as Eqns.~(C.17-C.22) of \cite{Berthiaume:2026dkt}\footnote{After, $\lambda_{12},\lambda_2 \to 0$ \label{footnote:limit}} up to $\lambda \phi \to \kappa$. The HPD tadpole solution to $\mathcal{O}(\beta^2 \delta)$ is also the same as in Eqn.~(C.16) of \cite{Berthiaume:2026dkt}$^\text{\ref{footnote:limit}}$ up to $\lambda \phi \to \kappa$ making the diagrams $\mathcal{O}(\delta)$. Therefore, HPD reproduces the correct result to $\mathcal{O}(\beta^2)$.

\subsubsection{Non-zero mode tadpole: Daisy/Super-Daisy contributions to 2-loops}

The new daisy and super-daisy contributions from the non-zero mode tadpole (Eq.~\ref{eq:1scalarCUBIC:DaisyNONTAD}) is given by:
\begin{equation}
    V'^\times_{\text{DAISY}}  \supset \kappa \frac{T^2}{24}  - \kappa \frac{ M^2 L_R}{32 \pi^2}    \ .
\end{equation}

The first term is the $\mathcal{O}(\delta)$ contribution from Eqn.~\eqref{eq:1scalarCUBIC:LeadingKAPPAtad}, which is clearly captured by HPD. We focus on the second term, which can be resummed because of the mass-dependence. We solve the gap equations to first-order in quartic couplings to generate daisy diagrams to 2 loops. The HPD tadpole solution to $\mathcal{O}(\beta^2 \delta)$ is 
\begin{equation}
V'^{\times, \,\text{log}}_{\text{DAISY}} \supset  \kappa \left( - \frac{ m^2 L_R}{32 \pi^2}      -\frac{\lambda T^2 L_R}{768 \pi^2}    \right)  \ ,
\label{eq:1scalarCUBIC:HPD_Nonzerodaisy}
\end{equation}
which is the same as Eqns.~(C.32, C.33) of \cite{Berthiaume:2026dkt}$^\text{\ref{footnote:limit}}$ up to $\lambda \phi \to \kappa$. The HPD tadpole solution to $\mathcal{O}(\beta^2 \delta)$ is also the same as Eqn.~(C.31) of \cite{Berthiaume:2026dkt}$^\text{\ref{footnote:limit}}$ up to $\lambda \phi \to \kappa$ making the diagrams $\mathcal{O}(\delta)$. Therefore, HPD reproduces the correct result to $\mathcal{O}(\beta^2)$.
\subsubsection{Sunset potential: Contributions to 3-loops}

The sunset contributions (Eq. \ref{eq:1scalarCUBIC:SunsetPOT}) is given by:
\begin{equation}
    V_{\text{SUN}} = 
     (\lambda \phi + \kappa)^2  \frac{T^2}{384 \pi^2}  \left\{ \log\left(\frac{M^2}{\Bar{\mu}T}\right) + 1.65 \right\}  \ .
\end{equation}
We solve the gap equations to first-order in quartic couplings to generate the sunset potential contributions to 3 loops. The HPD potential solution to $\mathcal{O}(\beta^2)$ is 
\begin{equation}
    V_{\text{SUN}} =
      (\lambda \phi + \kappa)^2 \frac{T^2}{384 \pi ^2} \left\{ \log \left(\frac{m^2}{\mu  T}\right) + 1.65 \right\} 
    + (\lambda \phi + \kappa)^2 \frac{\lambda T^4}{9216 \pi ^2 m^2} \ .
    \label{eq:1scalarCUBIC:HPD_sunset}
\end{equation}

The explicit $\beta^2$-result for the Feynman diagrams to 3 loops is
{\allowdisplaybreaks
\setlength{\abovedisplayskip}{0.1pt}%
\setlength{\belowdisplayskip}{0.1pt}%
\begin{align}
\intertext{$\mathcal{O}(\beta^2 \gamma^2 \, [ 1,  \delta,  \delta^2 ]):$}
   -\frac{1}{12} \left( \includegraphics[valign=c,scale=1]{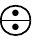} + 2 \, \includegraphics[valign=c,scale=1]{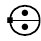} + \includegraphics[valign=c,scale=1]{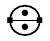} \right)  &=  (\lambda \phi + \kappa)^2 \frac{T^2}{384 \pi ^2} \left\{ \log \left(\frac{m^2}{\mu T}\right) + 1.65 \right\} \ ,  \label{eq:1scalarCUBIC:sunset_Diag1} \\ 
\intertext{$\mathcal{O}(\alpha \beta^2 \gamma^2 \,  \, [ 1,  \delta,  \delta^2 ] ):$}
    -\frac{1}{8} \left( \includegraphics[valign=c,scale=1]{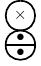} +2 \,\includegraphics[valign=c,scale=1]{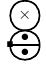} + \includegraphics[valign=c,scale=1]{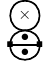} \right)&= \frac{\lambda T^4}{9216 \pi ^2 m^2} \left[(\lambda \phi)^2 + 2 (\lambda \phi) \kappa + \kappa^2 \right] \ .  \label{eq:1scalarCUBIC:sunset_Diaglast}
\end{align} \vspace{1pt} }

By comparing each diagrams (\ref{eq:1scalarCUBIC:sunset_Diag1} - \ref{eq:1scalarCUBIC:sunset_Diaglast}) to Eqn.~\eqref{eq:1scalarCUBIC:HPD_sunset}, we find that HPD reproduces the correct result to $\mathcal{O}(\beta^2)$.

\subsection{Proof by Comparison with Dimensional Reduction}
In this section, we compare the HPD tadpole of Sec.~\ref{s:1scalarCUBIC:HPDvsFeynman} with dimensional reduction (DR), as in Sec.~\ref{s:1vev+fermion}. The explicit cubic coupling breaks the $\phi\to-\phi$ symmetry, so the non-zero modes also generate a linear term for the zero mode. The three-dimensional effective theory is
\begin{equation}
\mathcal{L}_3 = \frac12(\partial_i\phi_3)^2 + t_3\,\phi_3 + \frac12 m_3^2\phi_3^2 + \frac{\kappa_3}{3!}\phi_3^3 + \frac{\lambda_3}{4!}\phi_3^4 \ .
\label{eq:1scalarCUBIC:DR:L3}
\end{equation}
The DR potential is $V_{\rm DR}=T\big(V_3^{\rm LO}+V_3^{\rm NLO}+V_3^{\rm NNLO}\big)$, computed to two loops in 3D with DRalgo~\cite{Ekstedt:2022bff}. With the 3D mass and cubic coupling
\begin{equation}
M_3^2=m_3^2+\kappa_3\phi_3+\frac12\lambda_3\phi_3^2 \ , \qquad c_{3,3}=\kappa_3+\lambda_3\phi_3 \ ,
\end{equation}
and $\ell(x)\equiv\ln(\mu_3/x)$, the individual terms in the potential are
\begin{align}
V_3^{\rm LO} &= t_3\phi_3+\frac12 m_3^2\phi_3^2+\frac{\kappa_3}{6}\phi_3^3+\frac{\lambda_3}{24}\phi_3^4 \ , \qquad
V_3^{\rm NLO} = -\frac{M_3^3}{12\pi} \ , \label{eq:1scalarCUBIC:DR:V01}\\
V_3^{\rm NNLO} &= \frac{\lambda_3M_3^2}{128\pi^2} - \frac{c_{3,3}^2}{192\pi^2}\Big[\frac12+\ell(3M_3)\Big] \ . \label{eq:1scalarCUBIC:DR:V2}
\end{align}
These are the expressions of Eqs.~\eqref{eq:1vev+fermion:DR:V01} and~\eqref{eq:1vev+fermion:DR:V2} with $\lambda_3\phi_3\to c_{3,3}$ in the cubic vertex and $M_3^2\supset\kappa_3\phi_3$, which is the 3D version of the substitution $\lambda\phi\to c_3$ in HPD. The linear term $t_3$ does not enter the loops.

\paragraph{Matching}
At leading order, matching to the 4D theory gives the 3D parameters as
\begin{equation}
t_3=\frac{\kappa T^{3/2}}{24},\qquad m_3^2=\nu^2+\frac{\lambda T^2}{24},\qquad \kappa_3=\kappa T^{1/2},\qquad \lambda_3=\lambda T,\qquad \phi_3^2=\frac{\phi^2}{T} \ .
\label{eq:1scalarCUBIC:DR:matchLO}
\end{equation}
The 3D tadpole $T^{1/2}t_3=\kappa T^2/24$ is the leading tadpole~\eqref{eq:1scalarCUBIC:LeadingKAPPAtad}. At next-to-leading order, with
\begin{equation}
\rho \equiv \frac{\lambda}{24}+\frac{\lambda^2}{\pi^2}\Big(\frac{L_R}{768}-\frac{\gamma_E}{192}+\frac{\ln A_G}{16}+\frac{1}{96}\ln(\mu_3/\bar\mu)\Big) \ ,
\label{eq:1scalarCUBIC:DR:rho}
\end{equation}
which is $\rho_y$ of Eq.~\eqref{eq:1vev+fermion:DR:rho} at $y=0$, the 3D parameters are
\begin{align}
m_3^2 &= \nu^2\Big(1-\frac{\lambda L_R}{32\pi^2}\Big)-\frac{\kappa^2L_R}{32\pi^2}+T^2\rho \ , \qquad
T^{1/2}\,t_3 = \kappa\Big(\frac{T^2\rho}{\lambda}-\frac{\nu^2L_R}{32\pi^2}\Big) \ , \nonumber\\
\kappa_3 &= T^{1/2}\kappa\Big(1-\frac{3\lambda L_R}{32\pi^2}\Big) \ , \qquad
\lambda_3 = T\lambda\Big(1-\frac{3\lambda L_R}{32\pi^2}\Big) \ , \qquad
\phi_3^2=\frac{\phi^2}{T} \ .
\label{eq:1scalarCUBIC:DR:matchNLO}
\end{align}
The cubic coupling does not renormalise the field. The $\kappa^2L_R$ term in $m_3^2$ is the hard bubble with two cubic vertices. The two-loop part of $T^{1/2}t_3$ is $\kappa/\lambda$ times that of $m_3^2$: the same hard diagrams with one vertex $\lambda\phi$ replaced by $\kappa$.

We compare HPD with $V_{\rm DR}^{\rm mix}$ defined as in Eq.~\eqref{eq:1vev+fermion:DR:Vmix}: $V_3^{\rm LO}$ is evaluated with $t_3$, $m_3^2$, $\kappa_3$, $\lambda_3$, $\phi_3$ of Eq.~\eqref{eq:1scalarCUBIC:DR:matchNLO}, while $V_3^{\rm NLO}$ and $V_3^{\rm NNLO}$ use those of Eq.~\eqref{eq:1scalarCUBIC:DR:matchLO}.

\paragraph{Comparison}
The HPD tadpole of Sec.~\ref{s:1scalarCUBIC:HPDvsFeynman} is
\begin{equation}
V'_{\rm HPD}=V'_{\rm tree}+\frac12c_3\left[\frac{T^2}{12}-\frac{TM}{4\pi}-\frac{M^2L_R}{16\pi^2}\right]+\frac{d}{d\phi}\left[c_3^2\frac{T^2}{384\pi^2}\left\{\log\left(\frac{M^2}{\bar\mu T}\right)+1.65\right\}\right] ,
\end{equation}
with $c_3=\lambda\phi+\kappa$ and $M$ the solution of the gap equation. We expand $V'_{\rm HPD}$ and $V'^{\,\rm mix}_{\rm DR}=dV_{\rm DR}^{\rm mix}/d\phi$ to fourth order in the couplings, counting $\kappa$ as $\lambda\phi$, i.e.\ all terms $\lambda^a\kappa^b$ with $a+b\le4$ ($\nu^2$, $\phi$ and $T$ not expanded), and then compare them order by order in $1/\pi$.
\begin{itemize}
\item $\mathcal{O}(\pi^0)$: $V'_{\rm HPD}$ and $V'^{\,\rm mix}_{\rm DR}$ are identical. The new term in $V'_{\rm HPD}$, $\kappa T^2/24$, matches in $V'^{\,\rm mix}_{\rm DR}$ the derivative of the linear term $T\,t_3\phi_3=T^{1/2}t_3\,\phi$.
\item $\mathcal{O}(1/\pi)$: $V'_{\rm HPD}$ and $V'^{\,\rm mix}_{\rm DR}$ are identical. The zero-mode tadpole in $V'_{\rm HPD}$, $-\frac{T}{8\pi}c_3M$, matches in $V'^{\,\rm mix}_{\rm DR}$ the derivative of $T\,V_3^{\rm NLO}=-TM_3^3/12\pi$, since $dM_3^2/d\phi=c_3$ at leading-order matching.
\item $\mathcal{O}(1/\pi^2)$: $V'_{\rm HPD}$ and $V'^{\,\rm mix}_{\rm DR}$ are identical. The $\nu^2$, $\kappa\phi$ and $\phi^2$ parts of the non-zero mode term $-\frac{1}{32\pi^2}c_3M^2L_R$ in $V'_{\rm HPD}$ match in $V'^{\,\rm mix}_{\rm DR}$ the $L_R$ terms of $m_3^2$ (including $\kappa^2L_R$), $T^{1/2}t_3$, $\kappa_3$ and $\lambda_3$ in Eq.~\eqref{eq:1scalarCUBIC:DR:matchNLO}. The term $\frac{\lambda T^2}{128\pi^2}c_3$, which comes from the zero-mode tadpole through the gap equation, matches the derivative of $T\lambda_3M_3^2/128\pi^2$. The remaining $T^2$ part of that term, $-\frac{\lambda T^2L_R}{768\pi^2}c_3$, together with the derivative of the sunset in $V'_{\rm HPD}$, matches the derivative of the second term of $T\,V_3^{\rm NNLO}$ together with the $\lambda^2T^2$ terms of $\rho$ in $m_3^2$ and $T^{1/2}t_3$; in particular the $\mu_3$ dependence, $-\frac{\lambda T^2}{96\pi^2}c_3\ln\mu_3$ from $V_3^{\rm NNLO}$, cancels against that of $\rho$.
\end{itemize}
Therefore, through fourth order in the couplings,
\begin{equation}
V'^{\,\rm mix}_{\rm DR}-V'_{\rm HPD} = \mathcal{O}\big(1/\pi^3\big) \ ,
\label{eq:1scalarCUBIC:DR:diff}
\end{equation}
and the same holds for $V'^{\,\rm NLO}_{\rm DR}$, where all three parts are matched at NLO. We checked both explicitly. With LO matching in all three parts, instead, the difference from HPD is already $\mathcal{O}(1/\pi^2)$, so the NLO matching of $V_3^{\rm LO}$, including $t_3$, is required. HPD and DR therefore agree for every term up to and including $1/\pi^2$, i.e.\ to $\mathcal{O}(\beta^2)$, and first differ at $1/\pi^3$, beyond the accuracy of either. This confirms that, with an explicit cubic coupling, the HPD procedure of~\cite{Berthiaume:2026dkt} with $\lambda\phi\to c_3$ in the tadpoles and the sunset is accurate to $\mathcal{O}(\beta^2)$.


 \section{Two scalar field theory with mixing } \label{s:2vev}

This section expands HPD for the two-scalar $\phi^4$ theory from~\cite{Berthiaume:2026dkt} to allow both scalars to simultaneously acquire VEVs.
We adapt the multi-field procedure from~\cite{Bahl:2024ykv} to HPD, thereby making it accurate to order $\beta^2$. 
When multiple fields in a scalar sector acquire vacuum expectation values, the mass matrix is no longer diagonal in the field basis, and both the mass eigenvalues and the mixing angle depend on the background fields and on temperature. The gap equations thus become matrix equations, and the effective potential is recovered from a line integral of the tadpole in the field space. 

In Secs.~\ref{s:1vev+fermion} and~\ref{s:1scalarCUBIC}, we demonstrated the accuracy of HPD in two separate ways: by a diagram-by-diagram comparison with the full effective potential, and by comparison with an NLO DR calculation. The two criteria are identical in the high-T regime, since both amount to showing correctness of the effective potential to all orders in $\alpha$ and $\gamma$, and up to order $\beta^2$, with the latter ensuring two-loop exactness outside of the high-T regime (see~\cite{Berthiaume:2026dkt}). 
With the equivalence of these proof methods demonstrated, we can now use just one for convenience going forward. In this section, we only use proof by diagrammatic expansion, since the DR calculation is considerably more algebraically cumbersome.

\subsection{Definitions} \label{ss:2vevs:Def}
\subsubsection{Lagrangian and Feynman rules} \label{sss:2vevs:Def:Lagrangian}

For a two scalars theory, the general Lagrangian and tree-level potential is given by:
\begin{align}
     \mathcal{L} &= \frac12 \partial_\mu \phi_1 \partial^\mu \phi_1 +\frac12 \partial_\mu \phi_2 \partial^\mu \phi_2 + V_\mathrm{tree}\\
     V_\textrm{tree} &=  \frac{1}{2} \nu_1^2 \phi_1^2 + \frac{1}{2} \nu_2^2 \phi_2^2 + \frac{\lambda_{1}}{4!} \phi_1^4 + \frac{\lambda_{2} }{4!} \phi_2^4 + \frac{\lambda_{12}}{4}\phi_1^2\phi_2^2 \ ,
\end{align}
where both $\phi_1$ and $\phi_2$ acquire a vev introducing mixing. We therefore define the field-dependent mass matrix:
\begin{equation} 
  \mathcal{M}^2 = 
  \begin{pmatrix}
 m^2_{11} & m^2_{12} \\
 m^2_{12} & m^2_{22} \\
\end{pmatrix}
=
\begin{pmatrix}
 \nu _1^2 +\frac{1}{2} \left( \lambda _1 \phi _1^2  +  \lambda _{12}  \phi _2^2 \right) & \lambda _{12} \phi _1 \phi _2  \\
 \lambda _{12} \phi _1 \phi _2 & \nu _2^2 +\frac{1}{2} \left( \lambda_{12} \phi _1^2  +  \lambda _{2}  \phi _2^2 \right) \\
\end{pmatrix} \ ,
\end{equation} 
where the mixing arises from $m_{12} \ne 0$ when $\phi_1$ and $\phi_2$ acquire a vev. 
We can diagonalize this matrix and obtain the eigenvalues
\begin{equation}
    m_\pm ^2 = \frac12 (m_{11} ^2 + m_{22} ^2 \pm D), \quad D = \sqrt{(m_{11} ^2 - m_{22} ^2)^2 + (2 m_{12}^2)^2} \ ,
\end{equation}
and the eigenstates $\phi_\pm$ from $\phi_{1,2}$ using the rotation matrix $\mathcal{M}^2_{\text{diag}} = R_\theta^{-1} \mathcal{M}^2 R_\theta$:
\begin{equation}
    R_\theta = 
    \begin{pmatrix}
         \cos{\theta} & -\sin{\theta} \\
         \sin{\theta} & \cos{\theta} \\
    \end{pmatrix}, 
    \quad \quad
    \begin{pmatrix}
         \phi_1  \\
         \phi_2  \\
    \end{pmatrix}
    =
    R_\theta
    \begin{pmatrix}
         \phi_+  \\
         \phi_-  \\
    \end{pmatrix}, \label{eq:2vevs:Rot_2field_massEigen} \ .
\end{equation}
The $\theta$ angle is defined in terms of the field-dependent matrix
\begin{equation}
    \sin{(2\theta)} = \frac{2m_{12}^2}{D}, \quad \quad
    \cos{(2\theta)} = \frac{m_{11} ^2 - m_{22} ^2}{D},
\end{equation}
where we have two different limits with no mixing ($m_{12}^2 =0$). If $\theta=0$, $\phi_+ \to \phi_1$ and $\phi_- \to \phi_2$. If $\theta=\pi/2$, $\phi_+ \to \phi_2$ and $\phi_- \to \phi_1$. In both non-mixing limits, $\phi_+$ ($\phi_-$) goes to the heavier (lighter) field.

We now have the 2 fields $\phi_\pm$ without mixing. Therefore, the finite temperature 1-loop potential is the sum of the thermal function with the respective mass eigenstates $m_\pm$:

\begin{equation}
   V_{\text{eff}} = V_\text{tree} + V_1 = V_\text{tree}  - \frac12 I_0(m_+) - \frac12 I_0(m_-) \ . 
\end{equation}

For the diagrammatic proof of Sec.~\ref{s:2vevs:HPDvsFeynman} we will also need the potential in the tree-level mass eigenbasis.
The tree-level potential in the mass eigenstates is obtained by shifting the origin of the original fields $\phi_{1,2}$ to their background fields and then doing the rotation to the mass eigenstates using \eqref{eq:2vevs:Rot_2field_massEigen}. We get
\begin{equation}\begin{aligned}
    V_\text{tree}(\phi_+,\phi_-) = \frac12 &\left[ m_+^2 \phi_+^2 + m_-^2 \phi_-^2 \right] \\
    &+ \frac{1}{3!} \left[ c_{30} \phi_+^3 + c_{03} \phi_-^3 \right]  + \frac{1}{2} \left[ c_{21} \phi_+^2 \phi_- + c_{12} \phi_+ \phi_-^2 \right] \\ 
    &+ \frac{1}{4!} \left[ \lambda_{40} \phi_+^4 + \lambda_{04} \phi_-^4 \right]+ \frac{1}{4} \lambda_{22} \phi_+^2 \phi_-^2 + \frac{1}{3!} \left[ \lambda_{31} \phi_+^3 \phi_- + \lambda_{13} \phi_+ \phi_-^3 \right] \ , 
\end{aligned} \end{equation}
where the quartic couplings are in terms of $\lambda_{1,2,12}$ and $\theta$ 
and the trilinear couplings are in terms of the quartic couplings and the VEVs of $\phi_\pm$ that respect the same rotation than the dynamical fields:
\begin{equation}
\begin{aligned}
    \lambda_{40} &=  \lambda_1 \cos^4\theta + 6 \lambda_{12} \cos^2\theta \sin^2\theta + \lambda_2 \sin^4\theta \ , \quad
    &&c_{30} = \lambda_{40} v_+ + \lambda_{31} v_- \ ,  \\
    \lambda_{04} &= \lambda_2 \cos^4\theta + 6 \lambda_{12} \cos^2\theta \sin^2\theta + \lambda_1 \sin^4\theta \ , \quad &&c_{21} = \lambda_{31} v_+ + \lambda_{22} v_- \ , \\
    \lambda_{31} &= \frac{1}{4} \big( \lambda_2 - \lambda_1 - (\lambda_1 + \lambda_2 - 6 \lambda_{12} ) \cos(2\theta) \big) \sin(2\theta) \ , \quad  &&c_{12} = \lambda_{22} v_+ + \lambda_{13} v_-  \ , \\
    \lambda_{13} &= \frac{1}{4} \big( \lambda_2 - \lambda_1 + (\lambda_1 + \lambda_2 - 6 \lambda_{12} ) \cos(2\theta) \big) \sin(2\theta) \ , \quad  &&c_{03} = \lambda_{13} v_+ + \lambda_{04} v_- \ , \\
    \lambda_{22} &= \frac{1}{8} \big( \lambda_1 + \lambda_2+ 2 \lambda_{12} - (\lambda_1 + \lambda_2 - 6 \lambda_{12} ) \cos(4\theta) \big) \ . && 
\end{aligned}
\end{equation}
 Note that the mixing term vanishes due to the mass eigenstate basis.

\subsubsection{Diagrams and Power Counting} \label{sss:2vevs:Def:Diagrams}

We illustrate $\phi_+$ and $\phi_-$ propagators with solid and dashed lines respectively. Non-zero (zero) mode loops are again marked with $\times$ ($\bullet$). The leading potentials and $\phi_+$-tadpoles are respectively: 
\begin{align}
-\frac{1}{2}\left(
        \includegraphics[valign=c, scale=1]{Tadpole_diagrams/VAC_NonzeroScalar1.pdf} + \includegraphics[valign=c, scale=1]{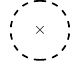} \right)
        &=
        \left[ m_+^2  + m_-^2 \right] \frac{T^2}{24} \ , \\
-\frac{1}{2}\left(
        \includegraphics[valign=c, scale=1]{Tadpole_diagrams/TAD_NonzeroScalar1.pdf} + \includegraphics[valign=c, scale=1]{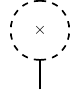} \right)
        &=
        \left[ c_{30}  + c_{12} \right] \frac{T^2}{24} \ . 
\end{align}  

The subleading diagrams are categorized by factoring out either $c_{30}T^2$ or $c_{12}T^2$ for tadpole diagrams, and $m_+^2 T^2$ or $m_-^2T^2$ for potential diagrams, and then use these parameters:
\begin{gather}
    \alpha^{(k)}_{ij} = \frac{\lambda_{ij}T^2}{m_k^2},
    \quad \quad
    \beta^{(k)}_{ij} = \frac{\lambda_{ij}T}{\pi m_k }, \quad \quad
    \gamma_1 = \frac{\phi_1}{T}, \quad \quad
    \gamma_2 = \frac{\phi_2}{T} \ . 
    \label{eq:2vevs:parameters}
\end{gather}
where the field labels $(ij) \in \{ (40), (31), (22),  (13), (04)\}$ and $k \in \{+,-\}$.
The $1/\pi$ factor in $\beta_{ij}^{(k)}$ is once again kept in reference to the DR $\pi$-expansion.

To categorize some sunset potential diagrams in Section \ref{sss:2vevs:HPDvsfeynman:Sunset}, we need this extra mixed-loop $\beta$-type parameters 
\begin{equation}
    \beta_{ij}^{(*)} = \frac{\lambda_{ij} T}{\pi (m_+ +m_-)}  \ .
\label{eq:2vevs:MIXparameters}
\end{equation}

To classify diagrams according to their importance for the finite-temperature calculation, we label each diagram by its order $\mathcal{O}(\alpha^r \beta^s \gamma^t)$, grouping together different types of the above parameters.

\subsection{Hybrid Partial Dressing Construction of $V_\mathrm{eff}$} \label{ss:2vevs:Construction}

The HPD gap equation is constructed from the second derivatives of the one-loop effective potential,
$\partial_i\partial_j V_1=\tfrac12\sum_a\big[(\partial_i\partial_j m_a^2)\,I_1(m_a)-(\partial_i m_a^2)(\partial_j m_a^2)\,I_2(m_a)\big]$.
HPD keeps only the $I_1$ term and replaces $\partial_i\partial_j m_a^2$ by the quartic coupling projected on the eigenvector $v_a$ of the mass matrix. The second term, proportional to $I_2$, is the cubic-cubic bubble and belongs to the sunset, and the second term of $\partial_i\partial_j m_a^2$ (the sum over $b\neq a$) is also dropped. We get three gap equations, for $(ij)=(11),(22),(12)$,
\begin{equation}
    M_{ij}^{2} \;=\; \mathcal{M}^{2}_{ij} \;+\; \frac12 \sum_{a=\pm} \lambda_{ij,aa}\, I_1(m_a) ,
    \label{eq:2vev:GAP}
\end{equation}
or, in matrix form,
\begin{equation}
    \begin{pmatrix}
    M_{11}^{2} \\ M_{22}^{2} \\ M_{12}^{2}
    \end{pmatrix}
    =
    \begin{pmatrix}
    \mathcal{M}_{11}^{2} \\ \mathcal{M}_{22}^{2} \\ \mathcal{M}_{12}^{2}
    \end{pmatrix}
    + \frac12
    \begin{pmatrix}
        \lambda_{11,++} & \lambda_{11,--} \\
        \lambda_{22,++} & \lambda_{22,--} \\
        \lambda_{12,++} & \lambda_{12,--}
    \end{pmatrix}
    \begin{pmatrix}
    I_1(m_+) \\ I_1(m_-) \label{eq:2vev:thermal_Mij}
    \end{pmatrix} ,
\end{equation}
where $\mathcal{M}^2_{ij}=\partial_i\partial_j V_{\rm tree}$ is the tree-level mass matrix, $m_a^2$ and $v_a$ are its eigenvalues and eigenvectors, $v_+=(\cos\theta,\sin\theta)$ and $v_-=(-\sin\theta,\cos\theta)$, and
\begin{equation}
    \lambda_{ij,aa} \;\equiv\; v_a^{k}\,v_a^{l}\;\frac{\partial^4 V_{\rm tree}}{\partial\phi_i\,\partial\phi_j\,\partial\phi_k\,\partial\phi_l}
\end{equation}
is the quartic coupling between two $\phi_{i,j}$ and two eigenstates $a$. For $\partial_1^4V=\lambda_1$, $\partial_2^4V=\lambda_2$ and $\partial_1^2\partial_2^2V=\lambda_{12}$ (all other fourth derivatives vanish), this gives
\begin{equation}
\begin{pmatrix}
    \lambda_{11,++} & \lambda_{11,--} \\
    \lambda_{22,++} & \lambda_{22,--}
\end{pmatrix}
=
\begin{pmatrix}
    \lambda_{1}  & \lambda_{12} \\
    \lambda_{12} & \lambda_{2}
\end{pmatrix}
\begin{pmatrix}
    \cos^2\theta & \sin^2\theta \\
    \sin^2\theta & \cos^2\theta
\end{pmatrix},
\qquad
\lambda_{12,\pm\pm} = \pm\,\lambda_{12}\sin(2\theta) ,
\end{equation}
that is
\begin{align}
    \lambda_{11,++} &= \lambda_1\cos^2\theta+\lambda_{12}\sin^2\theta, &
    \lambda_{11,--} &= \lambda_{12}\cos^2\theta+\lambda_1\sin^2\theta, \\
    \lambda_{22,++} &= \lambda_{12}\cos^2\theta+\lambda_2\sin^2\theta, &
    \lambda_{22,--} &= \lambda_2\cos^2\theta+\lambda_{12}\sin^2\theta .
\end{align}
These are \emph{not} the second derivatives $\partial_i\partial_j m_a^2$ of the eigenvalues, which contain the extra term $2\sum_{b\neq a}\frac{(v_a^T\partial_i\mathcal{M}^2v_b)(v_b^T\partial_j\mathcal{M}^2v_a)}{m_a^2-m_b^2}$ (the cubic-cubic bubble, which belongs to the sunset).

Using this expression for the thermal mass matrix, we can diagonalize it to obtain two gap equations for $\overline{M}^2_{\pm}$ and the mixing equation. In Eq.~\eqref{eq:2vev:GAP} the eigenvalues $m_a$ and the angle $\theta$ are replaced by the thermal ones, $(m_\pm,\theta)\to(\overline M_\pm,\Theta_T)$, i.e. $M^2_{ij}=\mathcal M^2_{ij}+\frac12\sum_a\lambda_{ij,aa}(\Theta_T)\,I_1(\overline M_a)$, as in the diagonalization below. This is the analogue of $M$ inside $I_1$ in the one-VEV case.
\begin{align}
    \overline{M}^2_{\pm} &= \left[ \frac12 \left( M^2_{11} + M^2_{22} \pm \mathcal{D}_T \right) \right|_{(m_\pm,\theta) \to (\overline{M}_{\pm},\Theta_T)}  \ ,\\
    \sin{2 \Theta_T} &= \left[\frac{2 M^2_{12}}{\mathcal{D}_T}\right|_{(m_\pm,\theta) \to (\overline{M}_{\pm},\Theta_T)} \ , \\
    \cos{2 \Theta_T} &= \left[\frac{M^2_{11}-M^2_{22}}{\mathcal{D}_T}\right|_{(m_\pm,\theta) \to (\overline{M}_{\pm},\Theta_T)} \ , \\
    \mathcal{D}_T &= \sqrt{(M^2_{11} - M^2_{22})^2 + (2 M^2_{12})^2} \ ,
\end{align}
where we can solve for the thermal mass eigenvalues $\overline{M}_{\pm}$ and the thermal mixing angle $\Theta_T$ between $\phi_{1,2}$ and the thermal mass basis $\Phi_\pm$. With the solution, we can construct the $\phi_{1,2}$-tadpoles:
\begin{equation}
    \frac{d V_1}{d\phi_i}=\frac12\sum_{a=\pm}I_1(\overline M_a)\,\Big[\partial_i m_a^2\Big]_{\theta\to\Theta_T},\qquad i=1,2 ,
\end{equation}
where the cubic couplings (1 $\phi_{1,2}$ + 2 $\phi_\pm$ ) are:
\begin{align}
    \partial_1{m_+^2} &= 
    \left( \lambda_{1} \cos{^2\theta} + \lambda_{12} \sin{^2\theta} \right)  \phi_1 + \lambda_{12} \sin{(2\theta)} \phi_2 \ , \\
    \partial_1{m_-^2} &= 
    \left( \lambda_{12} \cos{^2\theta}  + \lambda_{1} \sin{^2\theta} \right) \phi_1 - \lambda_{12} \sin{(2\theta)} \phi_2 \ , \\
    \partial_2{m_+^2} &= 
    \left( \lambda_{12} \cos{^2\theta} + \lambda_{2} \sin{^2\theta} \right) \phi_2 + \lambda_{12} \sin{(2\theta)} \phi_1 \ , \\
    \partial_2{m_-^2} &= 
    \left( \lambda_{2} \cos{^2\theta} + \lambda_{12} \sin{^2\theta} \right) \phi_2 - \lambda_{12} \sin{(2\theta)} \phi_1 \ .
\end{align}
These are $\partial_i m_a^2=v_a^T(\partial_i\mathcal M^2)v_a$. The quartic couplings of Eq.~\eqref{eq:2vev:GAP} are their derivatives at fixed $\theta$, $\lambda_{ij,aa}=\partial_j(\partial_i m_a^2)|_\theta$; e.g. $\partial_2(\partial_1 m_+^2)|_\theta=\lambda_{12}\sin2\theta=\lambda_{12,++}$.

Finally, the generalization of the integral over $\phi$ in the case of 1 VEV
is a line integral of the gradient of the potential, as proposed in
Ref.~\cite{Bahl:2024ykv}, where it was also argued that the result does not
depend on the path:
\begin{equation}
    \int_C d\Vec{s} \,\,\Vec{\nabla} \left. V_{1}\right|_{ \scriptstyle
    \begin{bmatrix}
        m_\pm \to \overline{M}_{\pm}\\ 
        \theta  \to \Theta_T
    \end{bmatrix}} \ ,
\end{equation}

This integral is, in fact, independent of the path $C$ taken in field space to reach the  $(\phi_1, \phi_2)$ VEV.  
This is not a priori obvious, since the resummed tadpoles are evaluated with the thermal masses and mixing angle, which depend on the background fields through the gap equations. 
%
We present a short, self-contained proof of path-independence directly from the gap equation and tadpoles above in Appendix~\ref{ss:2vevs:PathIndep}.\footnote{This was also recently shown in Ref.~\cite{Li:2026fuy} while this work was in preparation, provided the same thermal angle $\Theta_T$ is used in the gap equation and in the tadpoles.}

We are therefore free to take e.g. a linear path to the VEV coordinates $\Vec{s} = (\phi_1^* t, \phi_2^* t)$ and add the sunset contribution:

\begin{equation} 
    V_{\text{HPD}} = V_\text{tree}+ \int_0^1 dt \left( \phi_1^* \frac{dV_{1}}{d\phi_1} + \phi_2^* \frac{dV_{1}}{d\phi_2}  \right|_{ \scriptstyle
    \begin{bmatrix}
        m_\pm \to \overline{M}_{\pm}\\ 
        \theta  \to \Theta_T
    \end{bmatrix}}
     + V_{\text{sun}}(\overline{M}_{+}, \overline{M}_{-}, \Theta_T)
    \label{eq:2vevs:HPD_tadINT_2fields} \ , 
\end{equation}
where $V_{\text{sun}}$ comes from the 4 combinations of sunsets with $\Phi_\pm$ in the loops.
The tadpoles in the integrand are evaluated at $\phi=t\,\phi^*$, with $\overline M_a(t)$ and $\Theta_T(t)$ obtained by solving the gap equations at each $t$. $V_{\rm sun}$ is not integrated: it is added once, at $\phi^*$.
 In terms of the sunset integral and the rotated cubic couplings, the expression is:
\begin{equation} \begin{aligned}
    V_{\text{sun}}&(\overline{M}_{T,\pm}, \Theta_T) \\
    = &-\frac{1}{12} \left[ 
     \Tilde{c}_{30}^2[\Theta_T] \mathcal{H}_3 (\overline{M}_{+}, \overline{M}_{+}, \overline{M}_{+}) + \Tilde{c}_{03}^2[\Theta_T] \mathcal{H}_3(\overline{M}_{-}, \overline{M}_{-}, \overline{M}_{-}) \right] \\ 
     &-\frac{1}{4} \left[ 
     \Tilde{c}_{21}^2[\Theta_T] \mathcal{H}_3(\overline{M}_{+}, \overline{M}_{+}, \overline{M}_{-}) + \Tilde{c}_{12}^2[\Theta_T] \mathcal{H}_3(\overline{M}_{+}, \overline{M}_{-}, \overline{M}_{-}) \right] \ .
\end{aligned}\end{equation}

The rotated cubic couplings are the third derivatives of the tree-level potential contracted with the eigenvectors, $v_+=(\cos\Theta_T,\sin\Theta_T)$ and $v_-=(-\sin\Theta_T,\cos\Theta_T)$,
\begin{equation}
    \tilde c_{abc}[\Theta_T] \equiv v_a^{i}\,v_b^{j}\,v_c^{k}\;\partial_i\partial_j\partial_k V_{\rm tree}\Big|_{(\phi_1^*,\phi_2^*)},
    \qquad a,b,c=\pm ,
\end{equation}
and we write $\tilde c_{30}=\tilde c_{+++}$, $\tilde c_{21}=\tilde c_{++-}$, $\tilde c_{12}=\tilde c_{+--}$ and $\tilde c_{03}=\tilde c_{---}$. They are the derivatives of the masses along the eigenvectors, $\tilde c_{30}=v_+\!\cdot\!\nabla m_+^2$, $\tilde c_{21}=v_-\!\cdot\!\nabla m_+^2$, $\tilde c_{12}=v_+\!\cdot\!\nabla m_-^2$ and $\tilde c_{03}=v_-\!\cdot\!\nabla m_-^2$, with $\partial_i m_a^2$ given above. Here $\nabla=(\partial_1,\partial_2)=(\partial/\partial\phi_1,\partial/\partial\phi_2)$ is the gradient in field space, and $v_a\!\cdot\!\nabla=v_a^i\partial_i$ is the derivative along the eigenvector $v_a$; the derivative acts on the field dependence of $m_b^2(\phi,\theta)=v_b^T\mathcal M^2(\phi)\,v_b$ at fixed $\theta$ (the eigenvectors are held fixed and set to $\Theta_T$ afterwards). Explicitly, with $c=\cos\Theta_T$ and $s=\sin\Theta_T$,
\begin{align}
    \tilde c_{30} &= \phi_1\big(\lambda_1 c^3+3\lambda_{12}\,c\,s^2\big)+\phi_2\big(3\lambda_{12}\,c^2 s+\lambda_2 s^3\big), \\
    \tilde c_{21} &= \phi_1\, s\big[-\lambda_1 c^2+\lambda_{12}(2c^2-s^2)\big]+\phi_2\, c\big[\lambda_{12}(c^2-2s^2)+\lambda_2 s^2\big], \\
    \tilde c_{12} &= \phi_1\, c\big[\lambda_1 s^2+\lambda_{12}(c^2-2s^2)\big]+\phi_2\, s\big[\lambda_2 c^2+\lambda_{12}(s^2-2c^2)\big], \\
    \tilde c_{03} &= \phi_1\big(-\lambda_1 s^3-3\lambda_{12}\,s\,c^2\big)+\phi_2\big(3\lambda_{12}\,s^2 c+\lambda_2 c^3\big),
\end{align}
evaluated at $(\phi_1,\phi_2)=(\phi_1^*,\phi_2^*)$.

Diagrammatically, the HPD potential is:
\begin{equation} \begin{aligned}
    V_\text{HPD} = V_\text{tree} &- \frac12 \int_C\, d\Vec{s} \cdot 
    \begin{bmatrix} 
        \includegraphics[valign=c,scale=1]{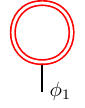} + \includegraphics[valign=c,scale=1]{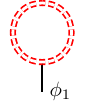},  &
        \includegraphics[valign=c,scale=1]{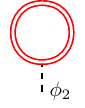} + \includegraphics[valign=c,scale=1]{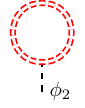}
    \end{bmatrix}  \\ 
    &-\frac{1}{12} \left( 
    \includegraphics[valign=c,width=1.5cm]{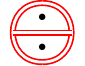} +
    \includegraphics[valign=c,width=1.5cm]{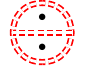} 
    \right)
    - \frac{1}{4} \left(
    \includegraphics[valign=c,width=1.5cm]{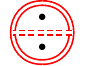} +
    \includegraphics[valign=c,width=1.5cm]{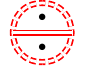}
    \right) \ ,
\end{aligned}\end{equation}
where the red line (dashline) is for $\Phi_+$ ($\Phi_-$) and each vertex is a rotated cubic coupling $\tilde c$.

\subsection{Practical Summary of the Complete Procedure} \label{ss:2vevs:Recipe}
For two scalars with background fields $(\phi_1,\phi_2)$, the HPD potential at the point $(\phi_1^*,\phi_2^*)$ is obtained as follows, in the $\phi_{1,2}$ basis.
\begin{enumerate}
\item \textbf{Tree-level mass matrix.} Compute $\mathcal{M}^2_{ij}=\partial_i\partial_jV_{\rm tree}$ at the field point.

\item \textbf{Gap equations.} Solve the three coupled equations~\eqref{eq:2vev:GAP}, with thermal quantities on the right-hand side, for $(ij)=(11),(22),(12)$:
\begin{equation*}
M^2_{ij}=\mathcal{M}^2_{ij}+\frac12\sum_{a=\pm}\lambda_{ij,aa}\,I_1(\overline M_a)\ ,
\qquad
\lambda_{ij,aa}=v_a^k\,v_a^l\;\partial_i\partial_j\partial_k\partial_lV_{\rm tree}\ .
\end{equation*}
Here $\overline M^2_\pm$ and $\Theta_T$ are the eigenvalues and the mixing angle of the matrix $M^2_{ij}$ itself, and the eigenvectors are
\begin{equation*}
v_+=(\cos\Theta_T,\,\sin\Theta_T)\ ,\qquad v_-=(-\sin\Theta_T,\,\cos\Theta_T)\ .
\end{equation*}
Bubbles with two cubic vertices are not included. The solution is the set $(\overline M_+,\overline M_-,\Theta_T)$.

\item \textbf{Tadpoles.} Evaluate the two components of the tadpole,
\begin{equation*}
\frac{dV_1}{d\phi_i}=\frac12\sum_{a=\pm}I_1(\overline M_a)\;v_a^T\big(\partial_i\mathcal{M}^2\big)\,v_a\ ,\qquad i=1,2\ ,
\end{equation*}
with the same eigenvectors $v_a(\Theta_T)$ as in step 2.

\item \textbf{Line integral.} Integrate the tadpole vector from the origin to $(\phi_1^*,\phi_2^*)$, repeating steps 1--3 at each point of the path. The result does not depend on the path (Appendix~\ref{ss:2vevs:PathIndep}); for a straight line it is the integral in Eq.~\eqref{eq:2vevs:HPD_tadINT_2fields}.

\item \textbf{Sunsets.} Add, at the end point only, the four sunsets in the thermal eigenbasis, $V_{\rm sun}(\overline M_\pm,\Theta_T)$, with the rotated cubic couplings
\begin{equation*}
\tilde c_{abc}[\Theta_T]=v_a^i\,v_b^j\,v_c^k\;\partial_i\partial_j\partial_kV_{\rm tree}\Big|_{(\phi_1^*,\phi_2^*)}\ .
\end{equation*}
\end{enumerate}
The HPD potential is $V_{\rm tree}$ plus the results of steps 4 and 5, Eq.~\eqref{eq:2vevs:HPD_tadINT_2fields}.

\subsection{Proof by Diagrammatic Expansion} \label{s:2vevs:HPDvsFeynman}

The construction presented in Sec.~\ref{ss:2vevs:Construction} tracks mass matrix and both components of the tadpole in the original field basis
$\phi_{1,2}$. For the explicit diagrammatic proof to $\mathcal{O}(\beta^2)$, as previously done, it is convenient to get rid of the tree-level mixing by working in the tree-level mass eigenstate $\phi_\pm$ instead of $\phi_{1,2}$. Therefore, we show below that the tadpoles with external $\phi_\pm$ are accurate to $\beta^2$. From this we can conclude that the tadpoles $\phi_{1,2}$ are also $\beta^2$ accurate as they are related by a simple rotation:
\begin{equation}
\begin{pmatrix} 
    \frac{dV_{1}}{d\phi_1} \\ 
    \frac{dV_{1}}{d\phi_2}
\end{pmatrix} = 
\begin{pmatrix}
    \cos\theta & - \sin\theta \\
    \sin\theta &   \cos\theta
\end{pmatrix}
\begin{pmatrix}
    \frac{dV_{1}}{d\phi_+} \\ 
    \frac{dV_{1}}{d\phi_-}
\end{pmatrix} \ .
\end{equation}

The rest of this section will be focused on showing $\beta^2$ accuracy for the $\phi_+$-tadpole, as by symmetry the $\phi_-$-tadpole will also have the same accuracy.

\subsubsection{HPD in the tree-level mass eigenbasis} \label{sss:2vevs:Def:HPD}

We use the angle $\omega$ for the mixing between the tree level mass eigenstates $\phi_\pm$ and the thermal eigenstates $\Phi_\pm$.

\begin{equation}
    \begin{pmatrix}
         \phi_+  \\
         \phi_-  \\
    \end{pmatrix}
    =
    \begin{pmatrix}
         \cos{\omega} & -\sin{\omega} \\
         \sin{\omega} & \cos{\omega} \\
    \end{pmatrix}
    \begin{pmatrix}
         \Phi_+  \\
         \Phi_-  \\
    \end{pmatrix}  \ , \quad \quad
    \begin{pmatrix}
        \partial \Phi_+ \\
        \partial \Phi_-
    \end{pmatrix} =
    \begin{pmatrix}
        \cos \omega & \sin \omega \\
        -\sin \omega & \cos \omega
    \end{pmatrix}
    \begin{pmatrix}
        \partial \phi_+ \\
        \partial \phi_-
    \end{pmatrix} \ .
\end{equation}

Here are the three HPD gap equations $\left\{M_+, M_-, M_\text{mix} \right\}$ in the $\phi_\pm$ basis:
\begin{equation}
\renewcommand{\arraystretch}{2.6}
\begin{array}{rcccccc}
    \includegraphics[valign=b,scale=1]{Gap_equation_diagrams/DressProg_scalar1.pdf}
    & = &
    \includegraphics[valign=b,scale=1]{Gap_equation_diagrams/Prog_scalar1.pdf}
    & + &
    \includegraphics[valign=b,scale=0.85]{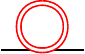}
    & + &
    \includegraphics[valign=b,scale=0.85]{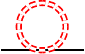} \\
    \includegraphics[valign=b,scale=1]{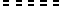}
    & = &
    \includegraphics[valign=b,scale=1]{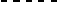}
    & + &
    \includegraphics[valign=b,scale=0.85]{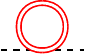}
    & + &
    \includegraphics[valign=b,scale=0.85]{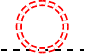} \\
    \includegraphics[valign=b,scale=1]{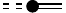}
    & = & & &
    \includegraphics[valign=b,scale=0.85]{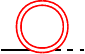}
    & + &
    \includegraphics[valign=b,scale=0.85]{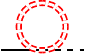}
\end{array}
\label{eq:2vevs:GAPdiagrams}
\end{equation}
or, in equations,
\begin{align}
    M^2_+ &= m_{+}^2 + \tfrac12\,\overline{\lambda}_{40}\,\overline{I}_1^+ + \tfrac12\,\overline{\lambda}_{22}^{(+)}\,\overline{I}_1^- \ , \nonumber\\
    M^2_- &= m_{-}^2 + \tfrac12\,\overline{\lambda}_{22}^{(-)}\,\overline{I}_1^+ + \tfrac12\,\overline{\lambda}_{04}\,\overline{I}_1^-  \ , \\
    M^2_\text{mix} &= \tfrac12\,\overline{\lambda}^{(\pm)}_{31}\,\overline{I}_1^+  + \tfrac12\,\overline{\lambda}^{(\pm)}_{13}\,\overline{I}_1^-  \ , \nonumber
\end{align}
where $\overline{I}_1^\pm = I_1(\overline{M}_{\pm})$. The \textit{overlined} couplings connect two external tree-level mass eigenstates ($\phi_\pm$, black lines) to two internal thermal mass eigenstates ($\Phi_\pm$, red lines); the superscript indicates the external legs where needed:
\begin{equation}
\begin{aligned}
    \overline{\lambda}_{40} &= \frac{\partial^4 V_0}{\partial \phi_+^2 \,\partial \Phi_+^2} \ , &\qquad
    \overline{\lambda}_{22}^{(+)} &= \frac{\partial^4 V_0}{\partial \phi_+^2 \,\partial \Phi_-^2} \ , \\[4pt]
    \overline{\lambda}_{22}^{(-)} &= \frac{\partial^4 V_0}{\partial \phi_-^2 \,\partial \Phi_+^2} \ , &\qquad
    \overline{\lambda}_{04} &= \frac{\partial^4 V_0}{\partial \phi_-^2 \,\partial \Phi_-^2} \ , \\[4pt]
    \overline{\lambda}^{(\pm)}_{31} &= \frac{\partial^4 V_0}{\partial \phi_+ \partial \phi_-\,\partial \Phi_+^2} \ , &\qquad
    \overline{\lambda}_{13}^{(\pm)} &= \frac{\partial^4 V_0}{\partial \phi_+ \partial \phi_- \,\partial \Phi_-^2} \ .
\end{aligned}
\end{equation}
All of them depend on $\omega$ through $\Phi_\pm$. We then diagonalize to obtain the thermal masses and the mixing angle,
\begin{equation}
\label{eq:2vevs:2scalarVEV_GAPdiag_equation}
\begin{gathered}
    \overline{M}^2_{\pm} = \tfrac12 \left( M^2_{+} + M^2_{-} \pm \mathcal{D}_T \right) , \qquad
    \sin{2 \omega} = \frac{2 M^2_{\text{mix}}}{\mathcal{D}_T} \ , \\
    \mathcal{D}_T = \sqrt{(M^2_{+} - M^2_{-})^2 + (2 M^2_{\text{mix}})^2} \ ,
\end{gathered}
\end{equation}
where the right-hand sides are evaluated with the thermal quantities themselves, $(m_\pm,0)\to(\overline{M}_\pm,\omega)$, so that the three equations are solved self-consistently.

Finally, $\overline{M}^2_{\pm}$ and $\omega$ are inserted in the $\phi_\pm$ tadpoles,
\begin{equation}
\begin{aligned}
    \frac{dV_{1}}{d\phi_+} &= -\frac{1}{2}\left(\includegraphics[valign=c,scale=0.7]{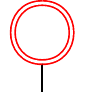} + \includegraphics[valign=c,scale=0.7]{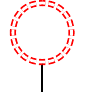} \right) = \tfrac12 \, \overline{c}_{3,0}\,I_1\big(\overline{M}_{+}\big) + \tfrac12 \,\overline{c}_{1,2}^{(+)}\,I_1\big(\overline{M}_{-}\big) \ ,  \\[6pt]
    \frac{dV_{1}}{d\phi_-} &= -\frac{1}{2} \left(\includegraphics[valign=c,scale=0.7]{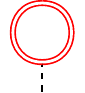} + \includegraphics[valign=c,scale=0.7]{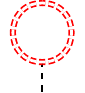} \right)= \tfrac12 \,\overline{c}_{2,1}^{(-)}\,I_1\big(\overline{M}_{+}\big) + \tfrac12 \,\overline{c}_{0,3}\, I_1\big(\overline{M}_{-}\big) \ ,
\end{aligned}
\end{equation}
where the cubic couplings are:
\begin{equation}\begin{aligned}
    \overline{c}_{3,0}[\omega] &= \frac{\partial^3 V_0}{\partial \phi_+ \partial \Phi_+^2} 
    , \qquad \overline{c}_{1,2}^{(+)}[\omega] &= \frac{\partial^3 V_0}{\partial \phi_+ \partial \Phi_-^2} \ , 
    \\
    \overline{c}_{2,1}^{(-)}[\omega] &= \frac{\partial^3 V_0}{\partial \phi_- \partial \Phi_+^2} 
    , \qquad \overline{c}_{0,3}[\omega] &= \frac{\partial^3 V_0}{\partial \phi_- \partial \Phi_-^2} 
    \ .
\end{aligned}\end{equation}

To show $\beta^2$ accuracy, we compute the contributions to the $\phi_+$-tadpole ($V'$) and the sunset potentials in the $\phi_\pm$ basis. Splitting the contributions from the zero mode and non-zero mode of the $\phi_+$-tadpole:
\begin{align}
    V'^\bullet_{\text{DAISY}} &= \frac{-1}{2} \left( \includegraphics[valign=c,width=1.5cm]{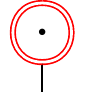} +
    \includegraphics[valign=c,width=1.5cm]{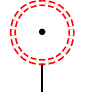} \right) \label{eq:2vevs:DaisyZeroTAD} \ ,\\
    V'^\times_{\text{DAISY}} &= \frac{-1}{2} \left( \includegraphics[valign=c,width=1.5cm]{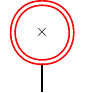} +
        \includegraphics[valign=c,width=1.5cm]{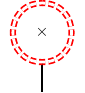} \right) \label{eq:2vevs:DaisyNONTAD}  \ ,
\end{align}
and the 2-loop sunset potential:
\begin{equation}
    V_{\text{SUN}} = 
    -\frac{1}{12} \left( 
    \includegraphics[valign=c,width=1.5cm]{Tadpole_diagrams/VACUUMsunset_RESUM_Scalar111_RED.pdf} +
    \includegraphics[valign=c,width=1.5cm]{Tadpole_diagrams/VACUUMsunset_RESUM_Scalar222_RED.pdf} 
    \right)
    - \frac{1}{4} \left(
    \includegraphics[valign=c,width=1.5cm]{Tadpole_diagrams/VACUUMsunset_RESUM_Scalar112_RED.pdf} +
    \includegraphics[valign=c,width=1.5cm]{Tadpole_diagrams/VACUUMsunset_RESUM_Scalar221_RED.pdf}
    \right) \ .
    \label{eq:2vevs:SunsetPOT}
\end{equation}

We now show that the two tadpoles and the potential in Eqns.~(\ref{eq:2vevs:DaisyZeroTAD} - \ref{eq:2vevs:SunsetPOT}) 
recover the complete thermal potential to all  orders in $\alpha, \gamma$, up to and including order $\beta^2$. 

As in Sec.~\ref{s:1scalarCUBIC:HPDvsFeynman}, we go to order $\beta^2$ for each tadpole type and consider an extra non-zero mode loop to demonstrate higher-order $\alpha$ contributions are correctly captured. 

The daisy and super-daisy contributions are therefore again evaluated at 3-loops in the zero-mode tadpole and 2-loops in the non-zero mode tadpole, with sunset potentials evaluated at 3 loop order. 

This will show that the final HPD tadpole result, correct to order $\beta^2$, is Eq.~\eqref{eq:2vevs:HPD_tadINT_2fields}.

\subsubsection{Zero mode tadpole: Daisy/Super-Daisy contributions to 3-loops} \label{sss:2vevs:HPDvsfeynman:Zero}

The daisy and super-daisy contributions from the zero mode tadpole (Eq.~\ref{eq:2vevs:DaisyZeroTAD}) is given by:
\begin{equation}
    V'^\bullet_{\text{DAISY}} = -\frac{T}{8 \pi} \left( \overline{c}_{30}[\omega] \overline{M}_+ + \overline{c}_{12}[\omega] \overline{M}_- \right) \ .
\end{equation}
We solve the gap equations to second-order in quartic couplings to generate daisy and super-daisy diagrams to 3 loops. The HPD tadpole
solution to $\mathcal{O}(\beta^2)$ is

 {\allowdisplaybreaks
\begin{equation}\begin{aligned}
V'^\bullet_{\text{DAISY}} = 
&-\frac{T}{8 \pi} \left( c_{30} m_+ + c_{12} m_- \right) -\frac{c_{30}\, T}{32\pi\, m_+}\left(\lambda_{40}\, I_1^{+} + \lambda_{22}\, I_1^{-}\right) \\
&-\frac{c_{12}\, T}{32\pi\, m_-}\left(\lambda_{22}\, I_1^{+} + \lambda_{04}\, I_1^{-}\right) -\frac{c_{21}\, T}{8\pi\, m_\Sigma}\left(\lambda_{31}\, I_1^{+} + \lambda_{13}\, I_1^{-}\right) \\
&+\frac{c_{12}\,T^2}{512\pi^2 m_-^2}\Big(\lambda_{04}\lambda_{22}\, I_1^{+} + \lambda_{04}^2\, I_1^{-}\Big) + \frac{c_{12}\,T^2}{128\pi^2\, m_- m_\Sigma}\Big(\lambda_{13}\lambda_{31}\, I_1^{+} + \lambda_{13}^2\, I_1^{-}\Big) \\
&+\frac{c_{12}\,T^2}{512\pi^2\, m_- m_+}\Big(\lambda_{22}\lambda_{40}\, I_1^{+} + \lambda_{22}^2\, I_1^{-}\Big) + \frac{c_{21}\,T^2}{128\pi^2\, m_- m_\Sigma}\,\lambda_{13}\Big(\lambda_{04}\, I_1^{-} + \lambda_{22}\, I_1^{+}\Big) \\
&+\frac{c_{21}\,T^2}{128\pi^2\, m_+ m_\Sigma}\,\lambda_{31}\Big(\lambda_{22}\, I_1^{-} + \lambda_{40}\, I_1^{+}\Big) +\frac{c_{21}\,T^2}{32\pi^2\, m_\Sigma^2}\,\lambda_{22}\Big(\lambda_{13}\, I_1^{-} + \lambda_{31}\, I_1^{+}\Big) \\
&+\frac{c_{30}\,T^2}{512\pi^2 m_+^2}\Big(\lambda_{22}\lambda_{40}\, I_1^{-} + \lambda_{40}^2\, I_1^{+}\Big) +\frac{c_{30}\,T^2}{128\pi^2\, m_+ m_\Sigma}\Big(\lambda_{13}\lambda_{31}\, I_1^{-} + \lambda_{31}^2\, I_1^{+}\Big) \\
&+\frac{c_{30}\,T^2}{512\pi^2\, m_- m_+}\Big(\lambda_{04}\lambda_{22}\, I_1^{-} + \lambda_{22}^2\, I_1^{+}\Big) +\frac{c_{30}\,T}{256\pi\, m_+^3}\Big(\lambda_{40}\, I_1^{+} + \lambda_{22}\, I_1^{-}\Big)^2 \\ 
&+\frac{c_{12}\,T}{256\pi\, m_-^3}\Big(\lambda_{22}\, I_1^{+} + \lambda_{04}\, I_1^{-}\Big)^2 +\frac{c_{30}\,T}{64\pi\, m_+\, m_\Sigma^2}\Big(\lambda_{31}\, I_1^{+} + \lambda_{13}\, I_1^{-}\Big)^2 \\
&+\frac{c_{12}\,T}{64\pi\, m_-\, m_\Sigma^2}\Big(\lambda_{31}\, I_1^{+} + \lambda_{13}\, I_1^{-}\Big)^2 \\
&+\frac{c_{21}\,T}{32\pi\,m_+ m_\Sigma^2}\Big(\lambda_{31}\, I_1^{+} + \lambda_{13}\, I_1^{-}\Big) \Big(\lambda_{40}\, I_1^{+} + \lambda_{22}\, I_1^{-} \Big) \\ 
&+\frac{c_{21}\,T}{32\pi\, m_- m_\Sigma^2}\Big(\lambda_{31}\, I_1^{+} + \lambda_{13}\, I_1^{-}\Big) \Big( \lambda_{22}\, I_1^{+} + \lambda_{04}\, I_1^{-} \Big)
\label{eq:2vevs:HPD_Zerodaisy}
\end{aligned}\end{equation}}
where $I_1^\pm = I_1(m_\pm)$ and $m_\Sigma = m_+ + m_-$. We use $I_1^\pm$ to have a concise way the draw the diagrams with the full thermal loop even if it includes $\beta^3$-contributions. The explicit $\beta^2$-result for the Feynman diagrams to 3 loops is

{\setlength{\belowdisplayskip}{0.1pt}%
\setlength{\abovedisplayskip}{0.1pt}
\begin{align} 
\intertext{$\mathcal{O}(\alpha^{-1} \beta):$}
     -\frac12\left(
    \includegraphics[valign=c,scale=1]{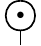} +
    \includegraphics[valign=c,scale=1]{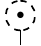}  
    \right) &= -\frac{T}{8 \pi} \left( c_{30} m_+ + c_{12} m_- \right) \label{eq:2vevs:Zero_Diag1} \ ,
\end{align}}
{\setlength{\abovedisplayskip}{0.1pt} \allowdisplaybreaks \setlength{\belowdisplayskip}{0.1pt} 
\begin{align} 
\intertext{$\mathcal{O}(\beta, \, \alpha^{-1} \beta^2):$}
    -\frac14\left(
    \includegraphics[valign=c,scale=1]{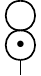} +
    \includegraphics[valign=c,scale=1]{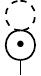}  
    \right) &= 
-\frac{c_{30}\, T}{32\pi\, m_+}\left(\lambda_{40}\, I_1^{+} + \lambda_{22}\, I_1^{-}\right) \ ,
\\
    -\frac14\left(
    \includegraphics[valign=c,scale=1]{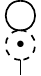} +
    \includegraphics[valign=c,scale=1]{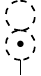} 
    \right) &= -\frac{c_{12}\, T}{32\pi\, m_-}\left(\lambda_{22}\, I_1^{+} + \lambda_{04}\, I_1^{-}\right) \ ,
\\
    -\frac12\left(
    \includegraphics[valign=c,scale=1]{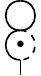} +
    \includegraphics[valign=c,scale=1]{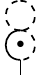}  
    \right) &= 
-\frac{c_{21}\, T}{8\pi\, m_\Sigma}\left(\lambda_{31}\, I_1^{+} + \lambda_{13}\, I_1^{-}\right) \ ,
\end{align} }
{\allowdisplaybreaks
\setlength{\abovedisplayskip}{0.1pt}%
\setlength{\belowdisplayskip}{0.1pt}%
\begin{align} 
\intertext{$\mathcal{O}(\beta^2, \, \alpha^{-1} \beta^3):$}
-\frac18 \left(\includegraphics[valign=c,scale=1]{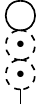} + \includegraphics[valign=c,scale=1]{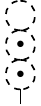} \right)
&= \frac{c_{12}\,T^2}{512\pi^2 m_-^2}\Big(\lambda_{04}\lambda_{22}\, I_1^{+} + \lambda_{04}^2\, I_1^{-}\Big) \ ,
\\
-\frac14 \left(\includegraphics[valign=c,scale=1]{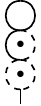} + \includegraphics[valign=c,scale=1]{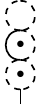} \right)
&= \frac{c_{12}\,T^2}{128\pi^2\, m_- m_\Sigma}\Big(\lambda_{13}\lambda_{31}\, I_1^{+} + \lambda_{13}^2\, I_1^{-}\Big) \ , \\
-\frac18 \left(\includegraphics[valign=c,scale=1]{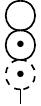} + \includegraphics[valign=c,scale=1]{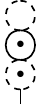} \right)
&= \frac{c_{12}\,T^2}{512\pi^2\, m_- m_+}\Big(\lambda_{22}\lambda_{40}\, I_1^{+} + \lambda_{22}^2\, I_1^{-}\Big) \ ,\\
-\frac14\left(\includegraphics[valign=c,scale=1]{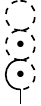} + \includegraphics[valign=c,scale=1]{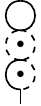} \right)
&= \frac{c_{21}\,T^2}{128\pi^2\, m_- m_\Sigma}\,\lambda_{13}\Big(\lambda_{04}\, I_1^{-} + \lambda_{22}\, I_1^{+}\Big) \ ,\\
-\frac14 \left(\includegraphics[valign=c,scale=1]{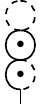} + \includegraphics[valign=c,scale=1]{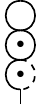} \right)
&= \frac{c_{21}\,T^2}{128\pi^2\, m_+ m_\Sigma}\,\lambda_{31}\Big(\lambda_{22}\, I_1^{-} + \lambda_{40}\, I_1^{+}\Big) \ ,\\
-\frac12 \left(\includegraphics[valign=c,scale=1]{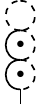} + \includegraphics[valign=c,scale=1]{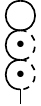} \right)
&= \frac{c_{21}\,T^2}{32\pi^2\, m_\Sigma^2}\,\lambda_{22}\Big(\lambda_{13}\, I_1^{-} + \lambda_{31}\, I_1^{+}\Big) \ ,
\\
-\frac18 \left(\includegraphics[valign=c,scale=1]{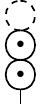} + \includegraphics[valign=c,scale=1]{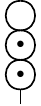} \right)
&= \frac{c_{30}\,T^2}{512\pi^2 m_+^2}\Big(\lambda_{22}\lambda_{40}\, I_1^{-} + \lambda_{40}^2\, I_1^{+}\Big) \ ,\\
-\frac14 \left(\includegraphics[valign=c,scale=1]{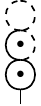} + \includegraphics[valign=c,scale=1]{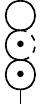} \right)
&= \frac{c_{30}\,T^2}{128\pi^2\, m_+ m_\Sigma}\Big(\lambda_{13}\lambda_{31}\, I_1^{-} + \lambda_{31}^2\, I_1^{+}\Big) \ ,\\
-\frac18 \left(\includegraphics[valign=c,scale=1]{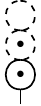} + \includegraphics[valign=c,scale=1]{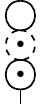} \right)
&= \frac{c_{30}\,T^2}{512\pi^2\, m_- m_+}\Big(\lambda_{04}\lambda_{22}\, I_1^{-} + \lambda_{22}^2\, I_1^{+}\Big) \ ,
\end{align} 
\begin{align} 
\intertext{$\mathcal{O}(\alpha\beta, \, \beta^2, \, \alpha^{-1} \beta^3):$}
   -\frac18 \left( \includegraphics[valign=c,scale=1]{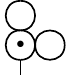} + 2 \includegraphics[valign=c,scale=1]{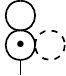} + \includegraphics[valign=c,scale=1]{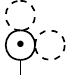} \right)
   &= \frac{c_{30}\,T}{256\pi\, m_+^3}\Big(\lambda_{40}\, I_1^{+} + \lambda_{22}\, I_1^{-}\Big)^2 \ , \\ 
   -\frac18 \left( \includegraphics[valign=c,scale=1]{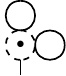} + 2 \includegraphics[valign=c,scale=1]{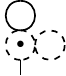} + \includegraphics[valign=c,scale=1]{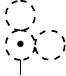} \right)
   &= \frac{c_{12}\,T}{256\pi\, m_-^3}\Big(\lambda_{22}\, I_1^{+} + \lambda_{04}\, I_1^{-}\Big)^2 \ ,
   \\
   -\frac18 \left( \includegraphics[valign=c,scale=1]{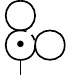} + 2 \includegraphics[valign=c,scale=1]{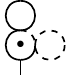} + \includegraphics[valign=c,scale=1]{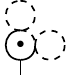} \right)
   &= \frac{c_{30}\,T}{64\pi\, m_+\, m_\Sigma^2}\Big(\lambda_{31}\, I_1^{+} + \lambda_{13}\, I_1^{-}\Big)^2 \ ,
   \\
   -\frac18 \left( \includegraphics[valign=c,scale=1]{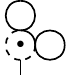} + 2 \includegraphics[valign=c,scale=1]{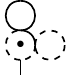} + \includegraphics[valign=c,scale=1]{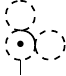} \right)
   &= \frac{c_{12}\,T}{64\pi\, m_-\, m_\Sigma^2}\Big(\lambda_{31}\, I_1^{+} + \lambda_{13}\, I_1^{-}\Big)^2 \ ,
\end{align} 
\begin{multline}
   -\frac14 \left( \includegraphics[valign=c,scale=1]{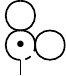} + \includegraphics[valign=c,scale=1]{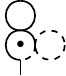} + \includegraphics[valign=c,scale=1]{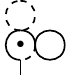} + \includegraphics[valign=c,scale=1]{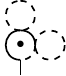} \right)
   \\ = \frac{c_{21}\,T}{32\pi\,m_+ m_\Sigma^2}\Big(\lambda_{31}\, I_1^{+} + \lambda_{13}\, I_1^{-}\Big) \Big(\lambda_{40}\, I_1^{+} + \lambda_{22}\, I_1^{-} \Big) \ ,
\end{multline}}
{\setlength{\abovedisplayskip}{0.1pt}%
\begin{multline}
   -\frac14 \left( \includegraphics[valign=c,scale=1]{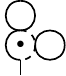} + \includegraphics[valign=c,scale=1]{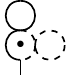} + \includegraphics[valign=c,scale=1]{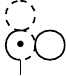} + \includegraphics[valign=c,scale=1]{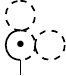} \right)
    \\ = \frac{c_{21}\,T}{32\pi\, m_- m_\Sigma^2}\Big(\lambda_{31}\, I_1^{+} + \lambda_{13}\, I_1^{-}\Big) \Big( \lambda_{22}\, I_1^{+} + \lambda_{04}\, I_1^{-} \Big) \ .\label{eq:2vevs:Zero_Diaglast}
\end{multline}}

By comparing each diagrams (\ref{eq:2vevs:Zero_Diag1} - \ref{eq:2vevs:Zero_Diaglast}) to Eqn. \eqref{eq:2vevs:HPD_Zerodaisy}, we find that HPD reproduces the correct result to $\mathcal{O}(\beta^2)$.

\subsubsection{Non-zero mode tadpole: Daisy/Super-Daisy contributions to 2-loops} \label{sss:2vevs:HPDvsfeynman:Nonzero}

The daisy and super-daisy contributions from the non-zero mode tadpole (Eq.~\ref{eq:2vevs:DaisyNONTAD}) is given by:
\begin{equation}
    V'^\times_{\text{DAISY}}  = \frac{T^2}{24} \left( \overline{c}_{30}[\omega] +  \overline{c}_{12}[\omega] \right)
     - \frac{L_R}{32 \pi^2} \left(  \overline{M}_+^2 \overline{c}_{30}[\omega] +  \overline{M}_-^2 \overline{c}_{12}[\omega] \right) \ .
\end{equation}
The first term is the leading contribution, which is clearly captured by HPD. We focus on the second term, which can be resummed because of the mass-dependence. We solve the gap equations to first-order in quartic couplings to generate daisy diagrams to 2 loops. The HPD tadpole solution to $\mathcal{O}(\beta^2)$ is 
\begin{equation}\begin{aligned}
V'^{\times, \,\text{log}}_{\text{DAISY}} = &- \frac{L_R}{32 \pi^2} \left(  m_+^2 c_{30} +  m_-^2 c_{12} \right) \\
& -\frac{T^2 L_R}{768 \pi^2} \left[ c_{30} (\lambda_{40} + \lambda_{22})  + c_{12} (\lambda_{22}   + \lambda_{04}) + 2 c_{21} (\lambda_{31}   + \lambda_{13})\right] \ .  
\label{eq:2vevs:HPD_Nonzerodaisy}
\end{aligned}\end{equation}
The explicit $\beta^2$-result for the Feynman diagrams to 2 loops is

{\allowdisplaybreaks \setlength{\abovedisplayskip}{0.1pt}%
\setlength{\belowdisplayskip}{0.1pt}%
\begin{align}
\intertext{$\mathcal{O}(\alpha^{-2} \beta^2):$}
    -\frac12\left(
    \includegraphics[valign=c,scale=1]{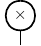} +
    \includegraphics[valign=c,scale=1]{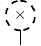} 
    \right) &= - \frac{L_R}{32 \pi^2} \left(  m_+^2 c_{30} +  m_-^2 c_{12} \right),  \label{eq:2vevs:Nonzero_Diag1}\\
\intertext{$\mathcal{O}(\alpha^{-1} \beta^2):$}
    -\frac14\left(\includegraphics[valign=c,scale=1]{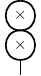} +
    \includegraphics[valign=c,scale=1]{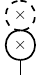}
    \right) &= -\frac{T^2 L_R}{768 \pi^2} \left[ c_{30} ( \lambda_{40} + \lambda_{22}) \right], \\
    -\frac14\left(
    \includegraphics[valign=c,scale=1]{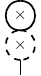} +
    \includegraphics[valign=c,scale=1]{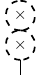} 
    \right) &= -\frac{T^2 L_R}{768 \pi^2} \left[ c_{12} (\lambda_{22}   + \lambda_{04}) \right],  \\
    -\frac12\left(
    \includegraphics[valign=c,scale=1]{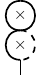} +
    \includegraphics[valign=c,scale=1]{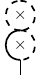} 
    \right) &= -\frac{T^2 L_R}{384 \pi^2} \left[ c_{21} (\lambda_{31}   + \lambda_{13}) \right] \ . 
    \label{eq:2vevs:Nonzero_Diaglast} 
\end{align} 
\vspace{1pt} }

By comparing each diagrams (\ref{eq:2vevs:Nonzero_Diag1} - \ref{eq:2vevs:Nonzero_Diaglast}) to Eqn.~\eqref{eq:2vevs:HPD_Nonzerodaisy}, we find that HPD reproduces the correct result to $\mathcal{O}(\beta^2)$.

\subsubsection{Sunset potential contributions to 3 loops} \label{sss:2vevs:HPDvsfeynman:Sunset}

The sunset contributions (Eq. \ref{eq:2vevs:SunsetPOT}) is given by:
\begin{equation} \begin{aligned}
    V_{\text{sun}}&(\overline{M}_{\pm}, \omega) \\
    = &-\frac{1}{12} \left[ 
     \Tilde{c}_{30}^2[\omega] \mathcal{H}_3 (\overline{M}_{+}, \overline{M}_{+}, \overline{M}_{+}) + \Tilde{c}_{03}^2[\omega] \mathcal{H}_3(\overline{M}_{-}, \overline{M}_{-}, \overline{M}_{-}) \right] \\ 
     &-\frac{1}{4} \left[ 
     \Tilde{c}_{21}^2[\omega] \mathcal{H}_3(\overline{M}_{+}, \overline{M}_{+}, \overline{M}_{-}) + \Tilde{c}^2_{12}[\omega] \mathcal{H}_3(\overline{M}_{+}, \overline{M}_{-}, \overline{M}_{-}) \right] \ .
\end{aligned}\end{equation}
where $\mathcal{H}_3$ is defined in Eq.~\eqref{eq:H3highT}. We solve the gap equations to first-order in quartic couplings to generate the sunset potential contributions to 3 loops. The HPD potential solution to $\mathcal{O}(\beta^2)$ is 
\begin{equation}\begin{aligned}
    V&_{\text{SUN}} =
\frac{T^2}{384 \pi ^2} \left[ c_{30}^2 \left\{ \log \left(\frac{m_+^2}{\mu  T}\right) + 1.65 \right\} + c_{03}^2 \left\{ \log \left(\frac{m_-^2}{\mu  T}\right) + 1.65 \right\} \right]  \\
    &+\frac{T^2}{128 \pi ^2} \left[ c_{21}^2  \left\{\log \frac{(2 m_+ +m_-)^2}{9 \mu  T} + 1.65 \right\} + c_{12}^2 \left\{\log \frac{(m_++2 m_-)^2}{9 \mu  T} + 1.65 \right\}  \right] \\
&+ \frac{c_{30}^2\, T^4}{9216\pi^2\, m_+^2}\big(\lambda_{40} + \lambda_{22}\big)  + \frac{c_{21}^2\, T^4}{1536\pi^2}  \frac{\lambda_{40} + \lambda_{22}}{m_+ (2m_+ + m_-)} +\frac{c_{21}^2\, T^4}{3072\pi^2}  \frac{\lambda_{22} + \lambda_{04}}{m_- ( 2m_+ + m_-)}  \\
&+ \frac{c_{12}^2\, T^4}{1536\pi^2}  \frac{\lambda_{22}+\lambda_{04}}{m_- (m_+ + 2m_-)}  + \frac{c_{12}^2\, T^4}{3072\pi^2} \frac{\lambda_{40}+\lambda_{22}}{m_+ ( m_+ + 2m_-)} +  \frac{c_{03}^2\, T^4}{9216\pi^2\, m_-^2}\big(\lambda_{22} + \lambda_{04}\big) \\
&+\frac{c_{21} c_{30}\, T^4}{768\pi^2}\left( \frac{\lambda_{31}+ \lambda_{13}}{m_+^2-m_-^2} \right)\log\!\left(\frac{3m_+}{2m_+ + m_- }\right) \\
& +\frac{c_{12} c_{21}\, T^4}{384\pi^2}\left( \frac{\lambda_{31}+ \lambda_{13}}{m_+^2-m_-^2} \right)\log\!\left(\frac{2m_+ + m_-}{m_+ + 2m_-}\right) \\
& + \frac{c_{03} c_{12}\, T^4}{768\pi^2}\left( \frac{\lambda_{31}+ \lambda_{13}}{m_+^2-m_-^2} \right)\log\!\left(\frac{m_+ + 2m_-}{3m_-}\right) \ .
\label{eq:2vevs:HPD_sunset}
\end{aligned}\end{equation}
The explicit $\beta^2$-result for the Feynman diagrams to 3 loops is

{\allowdisplaybreaks
\setlength{\abovedisplayskip}{0.1pt}%
\setlength{\belowdisplayskip}{0.1pt}%
\begin{align}
\intertext{$\mathcal{O}(\beta^2 \gamma^2):$}
    -\frac{1}{12} \includegraphics[valign=c,scale=1]{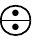}  &=\frac{T^2}{384 \pi ^2} \left[ c_{30}^2 \left\{ \log \left(\frac{m_+^2}{\mu  T}\right) + 1.65 \right\}  \right] \label{eq:2vevs:sunset_Diag1} \ ,\\
    -\frac{1}{12} \includegraphics[valign=c,scale=1]{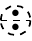}  &=\frac{T^2}{384 \pi ^2} \left[  c_{03}^2 \left\{ \log \left(\frac{m_-^2}{\mu  T}\right) + 1.65 \right\} \right] \ ,\\
    -\frac{1}{4} \includegraphics[valign=c,scale=1]{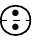}  &= \frac{T^2}{128 \pi ^2} \left[ c_{21}^2  \left\{\log \frac{(2 m_+ +m_-)^2}{9 \mu  T} + 1.65 \right\}   \right] \ ,\\
    -\frac{1}{4}  \includegraphics[valign=c,scale=1]{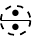} &= \frac{T^2}{128 \pi ^2} \left[  c_{12}^2 \left\{\log \frac{(m_+ +2 m_-)^2}{9 \mu  T} + 1.65 \right\}  \right] \ ,
\end{align}
\begin{align}
\intertext{$\mathcal{O}(\alpha \beta^2 \gamma^2):$}
    -\frac{1}{8} \left(\includegraphics[valign=c,scale=1]{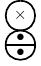} + \includegraphics[valign=c,scale=1]{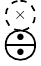} \right)&= \frac{c_{30}^2\, T^4}{9216\pi^2\, m_+^2}\big(\lambda_{40} + \lambda_{22}\big)  \ ,\\
    -\frac{1}{4} \left(\includegraphics[valign=c,scale=1]{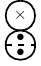} + \includegraphics[valign=c,scale=1]{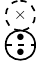} \right) &=  \frac{c_{21}^2\, T^4}{1536\pi^2}  \frac{\lambda_{40} + \lambda_{22}}{m_+ (2m_+ + m_-)} \ ,\\
    -\frac{1}{8} \left(\includegraphics[valign=c,scale=1]{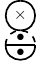} + \includegraphics[valign=c,scale=1]{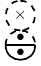} \right)&= \frac{c_{21}^2\, T^4}{3072\pi^2}  \frac{\lambda_{22} + \lambda_{04}}{m_- ( 2m_+ + m_-)}  \ ,\\
    -\frac{1}{4} \left(\includegraphics[valign=c,scale=1]{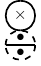} + \includegraphics[valign=c,scale=1]{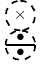} \right)&=  \frac{c_{12}^2\, T^4}{1536\pi^2}  \frac{\lambda_{22}+\lambda_{04}}{m_- (m_+ + 2m_-)} \ , \\
    -\frac{1}{8} \left(\includegraphics[valign=c,scale=1]{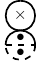} + \includegraphics[valign=c,scale=1]{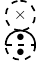} \right)&=  \frac{c_{12}^2\, T^4}{3072\pi^2} \frac{\lambda_{40}+\lambda_{22}}{m_+ ( m_+ + 2m_-)} \ ,\\
    -\frac{1}{8} \left(\includegraphics[valign=c,scale=1]{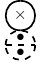} + \includegraphics[valign=c,scale=1]{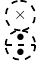} \right)&=  \frac{c_{03}^2\, T^4}{9216\pi^2\, m_-^2}\big(\lambda_{22} + \lambda_{04}\big) \ ,\\
    -\frac{1}{4} \left(\includegraphics[valign=c,scale=1]{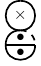} + \includegraphics[valign=c,scale=1]{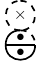} \right)&= \frac{c_{21} c_{30}\, T^4}{768\pi^2}\left( \frac{\lambda_{31}+ \lambda_{13}}{m_+^2-m_-^2} \right)\log\!\left(\frac{3m_+}{2m_+ + m_- }\right) \ ,\\
    -\frac{1}{2} \left(\includegraphics[valign=c,scale=1]{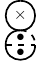} + \includegraphics[valign=c,scale=1]{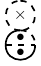} \right)&= \frac{c_{12} c_{21}\, T^4}{384\pi^2}\left( \frac{\lambda_{31}+ \lambda_{13}}{m_+^2-m_-^2} \right)\log\!\left(\frac{2m_+ + m_-}{m_+ + 2m_-}\right) \ ,\\
    -\frac{1}{4} \left(\includegraphics[valign=c,scale=1]{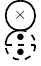} + \includegraphics[valign=c,scale=1]{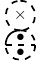} \right)&= \frac{c_{03} c_{12}\, T^4}{768\pi^2}\left( \frac{\lambda_{31}+ \lambda_{13}}{m_+^2-m_-^2} \right)\log\!\left(\frac{m_+ + 2m_-}{3m_-}\right) \ . 
\label{eq:2vevs:sunset_Diaglast}
\end{align} \vspace{1pt}
} 

To determine $\mathcal{O}(\alpha^r \beta^s \gamma^t)$ of each diagram, we use the approximate sunset integral with the overlapping momenta neglected (\ref{eq:H4highT_NOoverlapping}), which allows us to employ the $\beta$-type parameters defined above. By comparing each diagrams (\ref{eq:2vevs:sunset_Diag1} - \ref{eq:2vevs:sunset_Diaglast}) to Eqn.~\eqref{eq:2vevs:HPD_sunset}, we find that HPD reproduces the correct result to $\mathcal{O}(\beta^2)$.


\section{Abelian Higgs in Landau Gauge} \label{s:AH}

Compared to scalar and Yukawa theories, there are three new ingredients that modify the HPD procedure for the Abelian Higgs scenario. First, the heat bath breaks the mass degeneracy between transverse and longitudinal polarizations of vector bosons, and their thermal masses must be resummed seperately. Second, the vector boson's one-loop self-energy has a scalar bubble with two derivative coupling cubic vertices, which contribute to the thermal mass at the leading order $\mathcal O (g^2 T^2)$, and as such cannot be discarded from the gap equation. Third, this means that the gap equation will generate part of the scalar-scalar-vector sunset tadpole, and therefore, this must be subtracted from the full sunset that is added in the HPD procedure.

In analogy to the two-VEV case in Sec~\ref{s:2vev}, we take advantage of the equivalence of the diagrammatic and DR-comparison proofs of HPD validity to pick the simpler one. In this case, this means we use diagrammatic arguments (though not a full diagram-by-diagram proof) to deduce the correct HPD procedure, then verify it by comparison to the NLO DR Abelian Higgs calculation at order $\beta^2$.

\subsection{Definitions} \label{ss:AH:Def}
\subsubsection{Lagrangian and Feynman Rules}
The Abelian Higgs Lagrangian in Minkowski signature is
\begin{equation}
\mathcal{L} = - \frac{1}{4}F_{\mu\nu}F^{\mu\nu} + (D_\mu\Phi)^\dagger(D^\mu\Phi)  - V(\Phi),
\end{equation}
with
\begin{equation}
V(\Phi) = \nu^2 (\Phi^\dagger \Phi) + \frac{\lambda}{3!}(\Phi^\dagger \Phi)^2, \qquad
D_\mu = \partial_\mu - i g_A A_\mu, \qquad
F_{\mu\nu} = \partial_\mu A_\nu - \partial_\nu A_\mu .
\end{equation}
Note 3! for convenience.
We expand the complex scalar into real and imaginary components where $\phi$ is the scalar with a VEV and $\chi$ is the goldstone boson:
\begin{equation}
\Phi(x) = \frac{1}{\sqrt{2}}\Big(\phi + i\chi\Big),
\end{equation}
where $\phi$ is the scalar acquiring a VEV and $\chi$ is the Goldstone boson.
Substituting this into
the potential gives
\begin{equation}
V(\phi,\chi) = \frac12 \nu^2 \left(\phi^2 + \chi^2 \right) 
+ \frac{\lambda}{4!} (\phi^4 + \chi^4) 
+ \frac{1}{4} \left(\frac{\lambda}{3}\right) \phi^2 \chi^2 \ ,
\end{equation}
where $m_\phi^2 = \nu^2 + \frac12 \lambda \phi^2 + \frac16 \lambda \chi^2$ and $m_\chi^2 = \nu^2 + \frac16 \lambda \phi^2 + \frac12 \lambda \chi^2$ .
With $D_\mu\Phi = \partial_\mu\Phi - i g_A A_\mu\Phi$, direct substitution gives
\begin{equation} \begin{aligned}
(D_\mu\Phi)^\dagger(D^\mu\Phi) &=
\frac12(\partial_\mu \phi)^2 + \frac12(\partial_\mu\chi)^2 \\ &+ \frac12 g_A^2 (\phi^2+\chi^2)\, A_\mu A^\mu  + g_A A^\mu \left( \chi \partial_\mu \phi - \phi \partial_\mu \chi \right)
 \ ,
\end{aligned} \end{equation}
where $m_A^2 = (g_A \phi)^2$. For the $\phi$ VEV, $ - g_A \phi A^\mu\partial_\mu\chi$ gives a $\chi-A_\mu$ mixing term that will be removed by the gauge-fixing choice below.

We use the gauge-fixing
\begin{equation}\begin{aligned}
\mathcal{L}_{gf} &= -\frac{1}{2\xi}\Big(\partial^\mu A_\mu + \xi g_A \phi\, \chi\Big)^2 \\
&= -\frac{1}{2\xi}(\partial^\mu A_\mu)^2
- \frac{1}{2} \xi g_A^2 \phi^2 \chi^2 - g_A \phi\,\chi\,\partial^\mu A_\mu  \ .  \label{eq:AHgaugeFIX}
\end{aligned}\end{equation}
The first term generates the timelike mode of the gauge boson propagator. Once the propagator is derived in general $\xi$, we can go in Landau gauge ($\xi \to 0$) where the timelike mode vanishes.
The second term contributes to $\chi$ mass, and to $\phi \chi^2$ and $\phi^2 \chi^2$ couplings in general $\xi$. These contributions all vanish in Landau gauge. The third term stays in Landau gauge and cancels the mixing term above.
Note that this is not the standard gauge-fixing for $-\frac{1}{2\xi}(\partial^\mu A_\mu)^2$ where the ghost decouples for general $\xi$, because $\mathcal{L}_{ghost} = \partial^\mu \bar{c} \,\partial_\mu c$. We use the gauge-fixing of Eq.~\eqref{eq:AHgaugeFIX} to remove the mixing between the goldstone and the longitudinal mode of the gauge boson generated by the kinetic term $|D_\mu \Phi|^2$.

Recall the general ghost lagrangian: 
\begin{equation}
    \mathcal{L}^{gen}_{ghost} = - \bar{c} \frac{\delta G}{\delta \alpha} c \ .
\end{equation}
For our $R_\xi$-gauge (Eq.~\eqref{eq:AHgaugeFIX}), we have $G[A] = \partial^\mu A_\mu + \xi g_A \phi\, \chi$, and the gauge transformations $\Phi \to \Phi e^{i g_A \alpha}$, $A_\mu \to A_\mu + \partial_\mu \alpha$.
The Faddeev--Popov ghost sector associated with this gauge choice is
\begin{equation}
\mathcal{L}_{ghost} = \partial^\mu \bar{c} \,\partial_\mu c - \xi g_A^2 ( \phi^2 - \chi^2 ) \bar{c} c \ , 
\end{equation}
where the ghost gets a mass $\xi m_A^2$, and $\xi$-dependent couplings with $\phi$ and $\chi$. The ghost still decouples in Landau gauge ($\mathcal{L}_{ghost} \overset{\xi\to0}{=} \partial^\mu \bar{c} \,\partial_\mu c $).

Putting everything together and going to Euclidean signature, we get :
\begin{align}
\mathcal{L}_E &= \frac{1}{4}F_{\mu\nu}F_{\mu\nu} + \frac{1}{2\xi}(\partial_\mu A_\mu)^2 + \frac{1}{2}(\partial_\mu\phi)^2 + \frac{1}{2}(\partial_\mu\chi)^2 + \partial_\mu\bar c\,\partial_\mu c \notag \\
&\quad + \frac{1}{2}m_A^2(\phi)A_\mu^2 + \frac{1}{2}\nu^2(\phi^2+\chi^2) + \frac{1}{4!}\lambda(\phi^2+\chi^2)^2 + \frac{1}{2}\xi m_A^2\chi^2 \notag \\
&\quad + \xi m_A^2(\phi)\bar c c + 2 g_A\,\chi A_\mu\partial_\mu\phi + \frac{1}{2}g_A^2\chi^2 A_\mu^2 - \xi g_A^2\chi^2\bar c c 
\end{align}
where $m_A^2(\phi)=(g_A\phi)^2$, $m_\phi^2(\phi,\chi) = \nu^2+\frac{1}{2}\lambda\phi^2$, and $m_\chi^2(\phi,\chi) 
= \nu^2+\frac{1}{6}\lambda\phi^2$. The ghost couplings vanish when $\xi\to0$.
The propagators in general $\xi$ are:
\begin{align}
D_\phi(P) &= \frac{1}{P^2+m_\phi^2}  \\[4pt]
D_\chi(P) &= \frac{1}{P^2+m_\chi^2 + \xi m_A^2}\\[4pt]
D_c(P) &= \frac{1}{P^2+\xi m_A^2}  \\[4pt]
D_A^{\mu\nu}(P) &= \frac{1}{P^2+m_A^2}\left(\delta^{\mu\nu} - (1-\xi)\frac{P^\mu P^\nu}{P^2+\xi m_A^2}\right) \notag \\
&= \frac{1}{P^2+m_A^2} \left( \delta^{\mu\nu} - \frac{P^\mu P^\nu}{P^2} \right) + \frac{\xi}{P^2+\xi m_A^2} \left(\frac{P^\mu P^\nu}{P^2}\right) \label{eq:DA_genXI}
\end{align}
The last term of $D_A$ vanishes in Landau gauge (the timelike polarization of the gauge boson). We are left with the 3 physical polarization of the gauge boson. Due to the rest frame of heat bath at finite-temperature $\mathbf{u} = (1, \mathbf{0})$, the remaining polarization are split in transverse (2 dof) and longitudinal (1 dof) modes. The projectors are 
\begin{align}
    P_T^{0\nu} &= 0, \quad \quad P_T^{ij} = \delta^{ij} - \frac{k^i k^j}{\mathbf{k}^2} \\
    P_L^{00} &= \frac{\mathbf{k^2}}{K^2}, \quad \quad P_L^{0i} = - \frac{k^0 k^i}{K^2}, \quad \quad P_L^{ij} = \frac{k_0^2 k^i k^j}{K^2 \mathbf{k^2}}
\end{align}
Therefore, the propagators in Landau gauge ($\xi=0$) are:
\begin{align}
D_\phi(P) &= \frac{1}{P^2+m_\phi^2}  \\[4pt]
D_\chi(P) &= \frac{1}{P^2+m_\chi^2}\\[4pt]
    D_A^{\mu\nu} (P) &= \frac{P_T^{\mu\nu}}{P^2+m_T^2} + \frac{P_L^{\mu\nu}}{P^2+m_L^2}
\end{align}
where $m_T^2 = m_L^2 = m_A^2$ at tree-level, but we split them because they will get resummed differently.

\subsubsection{Diagrams and Power Counting} \label{sss:AH:Def:Diagrams}

With two scalars (the scalar undergoing phase transition and a Goldstone), two gauge-boson polarizations and a momentum-dependent
vertex (from derivative couplings), the number of diagrams at each order is much larger than in the previous sections. We therefore do not attempt a diagram-by-diagram proof for the Abelian Higgs model. We establish the accuracy of HPD by direct comparison to NLO dimensional reduction in Sec.~\ref{ss:AH:DR}. The power counting is nevertheless the same as before, and we use it heuristically to organize
the construction.

The leading tadpoles are the non-zero-mode loops of $\phi$, $\chi$ and the
three polarizations of $A_\mu$,
\begin{equation}
 V_\text{HPD}' \;\simeq\;
  (\lambda\phi)\frac{T^2}{24}
  + \Big(\frac{\lambda\phi}{3}\Big)\frac{T^2}{24}
  + 3\,(2g_A^2\phi)\frac{T^2}{24} \ ,
  \label{eq:AH:LeadingTad}
\end{equation}
and the order of every other diagram is counted relative to these, as before. Each
additional loop multiplies a diagram by one of the parameters
\begin{equation}
  \alpha^{(i)}_{c} = \frac{c\,T^2}{m_i^2}\ , \qquad
  \beta^{(i)}_{c} = \frac{c\,T}{\pi m_i}\ , \qquad
  \gamma = \frac{\phi}{T}\ , \qquad
  c \in \{\lambda,\, g_A^2\}\ , \quad i \in \{\phi,\chi,T,L\}\ ,
  \label{eq:AH:parameters}
\end{equation}
where $c$ is the coupling (either scalar quartic $\lambda$ or gauge coupling $g_A$) of the loop and $m_i$ is the mass of the line that
carries it. As in the scalar theory, $\alpha$ is the cost of adding non-zero-mode
loop on the line of mass $m_i$, and $\beta$ is the cost of an additional
zero-mode loop. The second loop of a sunset costs $c/\pi^2 = \beta^2/\alpha$.
We write $\alpha$ and $\beta$ without indices when the distinction between the
couplings and masses is not important, as we do not show the proof by diagrammatic expansion. The $1/\pi$ factor in $\beta$ is once again kept to connect with the $\pi$-expansion of DR.

In this counting, the daisy diagrams are $\mathcal{O}(\beta)$ and the
super-daisy and sunset diagrams are $\mathcal{O}(\beta^2)$, each to all orders
in $\alpha$ and $\gamma$. The target accuracy is $\mathcal{O}(\beta^2)$, as in
the previous sections.

\subsection{Hybrid Partial Dressing Construction for $V_\mathrm{eff}$}

\subsubsection{Gap equations}
In this theory, we have 4 gap equations adopting the convention of denoting $\phi$ (which acquires a VEV) with a solid line, $\chi$ with a dashed line and $A^\mu$ with a wave. We label transverse and longitudinal polarizations of the gauge bosons with $T$ and $L$ on the external legs, respectively:
\begin{align}
\begin{array}{ccccccccccc}
    \AHdiag[width=1cm]{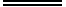}
    & = &
    \AHdiag[width=1cm]{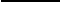}
    & + &
    \AHdiag[width=1.7cm]{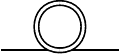}
    & + &
    \AHdiag[width=1.7cm]{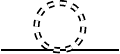}
    & + &
    \AHdiag[width=1.7cm]{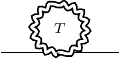}
    & + &
    \AHdiag[width=1.7cm]{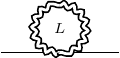}
    ,\\[2pt]
    M_\phi^2 &=& m_\phi^2(\phi) &+& \tfrac{\lambda}{2}\, I_1(M_\phi) &+& \tfrac{\lambda}{6}\, I_1(M_\chi)
    &+& 2g_A^2\, I_1^{T}(M_T) &+& g_A^2\, I_1(M_L)
    \label{eq:AH:GAPphi}
\end{array}
\\[8pt]
\begin{array}{ccccccccccc}
    \AHdiag[width=1cm]{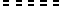}
    & = &
    \AHdiag[width=1cm]{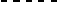}
    & + &
    \AHdiag[width=1.7cm]{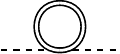}
    & + &
    \AHdiag[width=1.7cm]{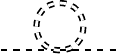}
    & + &
    \AHdiag[width=1.7cm]{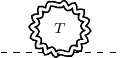}
    & + &
    \AHdiag[width=1.7cm]{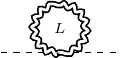}
    ,\\[2pt]
    M_\chi^2 &=& m_\chi^2(\phi) &+& \tfrac{\lambda}{6}\, I_1(M_\phi) &+& \tfrac{\lambda}{2}\, I_1(M_\chi)
    &+& 2g_A^2\, I_1^{T}(M_T) &+& g_A^2\, I_1(M_L)
    \label{eq:AH:GAPchi}
\end{array}
\\[8pt]
\begin{array}{ccccccccc}
    \AHdiag[width=1cm]{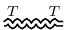}
    & = &
    \AHdiag[width=1cm]{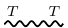}
    & + &
    \AHdiag[width=1.7cm]{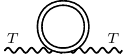}
    & + &
    \AHdiag[width=1.7cm]{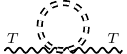}
    & + &
    \AHdiag[valign=c,width=2cm]{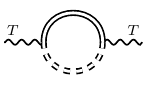}
    ,\\[2pt]
    M_T^2 &=& m_T^2(\phi) &+& g_A^2\, I_1(M_\phi) &+& g_A^2\, I_1(M_\chi)
    &-& (2g_A)^2\, R_{ii}(M_\phi, M_\chi)
    \label{eq:AH:GAPT}
\end{array}
\\[8pt]
\begin{array}{ccccccccc}
    \AHdiag[width=1cm]{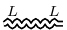}
    & = &
    \AHdiag[width=1cm]{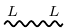}
    & + &
    \AHdiag[width=1.7cm]{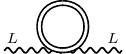}
    & + &
    \AHdiag[width=1.7cm]{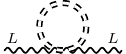}
    & + &
    \AHdiag[valign=c,width=2cm]{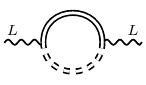}
    .\\[2pt]
    M_L^2 &=& m_L^2(\phi) &+& g_A^2\, I_1(M_\phi) &+& g_A^2\, I_1(M_\chi)
    &-& (2g_A)^2\, R_{00}(M_\phi, M_\chi)
    \label{eq:AH:GAPL}
\end{array}
\end{align}

Note that TT and LL gauge boson gap equations have to keep the diagrams with two cubic couplings to $\phi$ and $\chi$ to ensure that the resummed tadpoles include all $\mathcal{O}(\beta^2)$ contributions, as we explain below.

The new integrals $R_{ii}$ and $R_{00}$ are:
\begin{align}
R_{ii}(a,b)&=\int_K\frac{k_i^2}{(K^2+M_a^2)(K^2+M_b^2)} \qquad(\text{no sum over } i), \label{eq:Rii_integral} \\
R_{00}(a,b)&=\int_K\frac{k_0^2}{(K^2+M_a^2)(K^2+M_b^2)} \label{eq:R00_integral} . 
\end{align}
    In terms of thermal integrals:
\begin{align}
R_{ii}(m_\phi,m_\chi) &=
  \frac{I_0(m_\chi)-I_0(m_\phi)}{2\,\big(m_\phi^2-m_\chi^2\big)} , \label{eq:Rii_I1form} \\ 
R_{00}(m_\phi,m_\chi) &=
  \frac{\tfrac{3}{2}\big[I_0^{A}(m_\chi)-I_0^{A}(m_\phi)\big]
        - m_\phi^2\, I_1(m_\phi) + m_\chi^2\, I_1(m_\chi)}
       {m_\chi^2 - m_\phi^2} .\label{eq:R00_I1form} 
\end{align}
where $I_0^A=I_0-m^4 /48\pi^2$. These two different thermal corrections to the gauge boson polarization reproduce the known result that at leading order $\mathcal{O}(T^2)$ only $m_L$ get a correction:
\begin{equation}
    M_T^2 = m_T^2 + \mathcal{O}(T m), \quad \quad M_L^2 = m_L^2 + \frac13 g_A^2 T^2 + \mathcal{O}(T m)\ ,
\end{equation}
where $m_T^2 = m_L^2 = g_A^2 \phi^2$. 

The equivalent (from $\phi\chi A$ coupling) terms of $R_{ii}$ and $R_{00}$ in the $\phi$ and $\chi$ gap equations are not there because they vanish in $p_{\text{external}}=0$. 

\begin{equation}
    \AHdiag[valign=c, width=2cm]{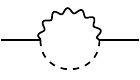}
    \;=\; 0 ,
    \qquad\qquad
    \AHdiag[valign=c,width=2cm]{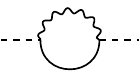}
    \;=\; 0
    \qquad\qquad [\,p_{\rm ext}=0\,] .
    \label{eq:AH:GAPphichi_pext0}
\end{equation}

\subsubsection{Tadpoles from Daisies and Sunsets}

The HPD tadpole is split in two topologies: Daisies and Sunsets. The daisy tadpole is:
\begin{align}
\begin{array}{ccccccccc}
    V'_{\rm daisy}
    & = &
    \AHdiag[valign=c,scale=1]{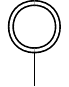}
    & + &
    \AHdiag[valign=c,scale=1]{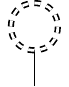}
    & + &
    \AHdiag[valign=c,scale=1]{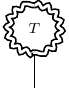}
    & + &
    \AHdiag[valign=c,scale=1]{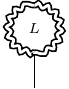}
    \\[2pt]
    & = &
    \tfrac12(\lambda\phi)\, I_1(M_\phi) &+& \tfrac12\big(\tfrac{\lambda}{3}\phi\big)\, I_1(M_\chi)
    &+& \tfrac12(2g_A^2\phi)\, 2I_1^{T}(M_T) &+& \tfrac12(2g_A^2\phi)\, I_1(M_L)
\end{array}
\label{eq:AH:TADdaisy}
\end{align}
In the scalar theories of the previous sections, the construction of the the HPD effective potential only requires adding the sunset potential evaluated with the resummed masses. The Abelian Higgs model has more sunset topologies, and they need more care. Their full expressions, with subscripts labeling the three propagators of
each sunset, are:
\begin{align}
V_{\phi\phi\phi}(m_\phi) &= -\frac{1}{12}\,(\lambda\phi)^2\, \mathcal{H}_3(m_\phi,m_\phi,m_\phi)\,,\\
V_{\phi\chi\chi}(m_\phi,m_\chi) &= -\frac{1}{4}\left(\frac{\lambda\phi}{3}\right)^{2} \mathcal{H}_3(m_\phi,m_\chi,m_\chi)\,,\\
V_{\phi AA}(m_\phi,m_T,m_L) &= -\frac{1}{4}\,(2g_A^2\phi)^2\; \bar{\mathcal{H}}^{(3)}_{\phi AA}(m_\phi,m_T,m_L)\,,\\
V_{\phi\chi A}(m_\phi,m_\chi,m_T,m_L) &= -\frac{1}{2}\,(2g_A)^2\; \bar{\mathcal{H}}^{(3)}_{\phi\chi A}(m_\phi,m_\chi,m_T,m_L)\,, \label{eq:Vsun_PCA_full}
\end{align}
and 
\begin{equation}
V_{\rm sunset}(M_\phi,M_\chi,M_T,M_L) = V_{\phi\phi\phi} + V_{\phi\chi\chi}
+ V_{\phi AA} + V_{\phi\chi A} \,.
\end{equation}

The first two sunset contributions above are familiar from our previous scalar examples, and do not give rise to any complication.  
$V_{\phi A A}$ is new, see Appendix~\ref{s.phiAAsunsetintegrals} for details, but also does not generate new problems.
A novel issue arises with $V_{\phi\chi A}$, because it is partially generated by the gap equations.
One might ask why we included the diagrams with cubic couplings in the gap equations above -- dropping these terms was precisely what solved the overlapping momentum problem in the HPD approach. Unfortunately, the
%
terms $R_{ii}$ and $R_{00}$ in the gap equations are important to correctly capture the hard $T^2$ mass corrections of $m_T$ and $m_L$. The $\phi$ and $\chi$ mass gets a correction at the second iteration of the gap equations, which contributes to their respective tadpoles at $\mathcal{O}(\beta^2)$. For example, the resummed $\phi$-tadpole needs $\delta m_L^2 = \frac{g_A^2 T^2}{3}$ for this contributions:

\begin{equation}
    \AHdiag[valign=c, scale=1]{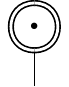}
    \;\supset\;
    \AHdiag[valign=c, scale=1]{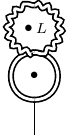}
    \;\supset\;
    \AHdiag[valign=c, scale=1]{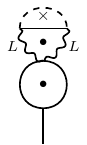}
    \;\sim\; \beta^2 .
    \label{eq:AH:beta2R00}
\end{equation}

Fortunately, fixing this problem is very simple with the information we already have at hand for implementing HPD (two-loop sunset integrals), and does not require first-principles computation of any new correction factors.

The first iteration of the LL gap equation, substituted in the longitudinal gauge boson tadpole, accounts for the corresponding sunset tadpole no momentum exchange between the scalars and the L mode, as shown below:

\begin{equation}
    \AHdiag[valign=c, scale=1]{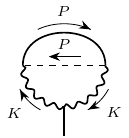}
    \label{eq:AH:sunsetPCA_noPex}
\end{equation}

Therefore, 
when adding the sunset potential contributions $V_{sun}$ as usual in HPD, we simply have to subtract the zero-momentum-exchanging part by adding the following term to the total tadpole:

\begin{equation}
V'_{\rm sub} = -\frac12 (2g_A^2\phi)\Big[\,2\,I_{2,T}(M_T,M_T)\big(-4g_A^2 R_{ii}(M_\phi,M_\chi)\big) + I_2(M_L,M_L)\big(-4g_A^2 R_{00}(M_\phi,M_\chi)\big)\Big]\,. \label{eq:V'sub}
\end{equation}
To see that this is the correct form of the subtraction term, we now compute the $\phi\chi A$ sunset, separate it into transverse and longitudinal, and then into zero- and finite-momentum exchange contributions. 

\paragraph{$\phi\chi A$-sunset and its subtraction tadpole}

The full $\phi\chi A$-sunset integral is:
\begin{equation}
\begin{aligned}
\bar{\mathcal{H}}^{(3)}_{\phi\chi A} &= \mathcal{H}^{(3)}_{\phi\chi A}(m_\phi,m_\chi,m_T) \\
&\quad+ \frac{1}{m_L^2}\Big[R_{(P\cdot Q)^2}(m_\phi,m_L,m_\chi) - R_{(P\cdot Q)^2}(m_\phi,0,m_\chi)\Big] \\
&\quad- \frac{1}{m_T^2}\Big[R_{(P\cdot Q)^2}(m_\phi,m_T,m_\chi) - R_{(P\cdot Q)^2}(m_\phi,0,m_\chi)\Big] \\
&\quad+ N_{00}(m_\phi,m_L,m_\chi) - N_{00}(m_\phi,m_T,m_\chi) \\
&\quad+ W(m_\phi,m_L,m_\chi) - W(m_\phi,m_T,m_\chi)\,, \label{eq:barH3PCA_full}
\end{aligned}
\end{equation}
where the integral collapses to $\mathcal{H}^{(3)}_{\phi\chi A}(m_A)$ at $T=0$, when $m_T=m_L=m_A=g_A\phi$.  The other integrals are defined in Appendix~\ref{ss:AH:PCAsun_integrals}. For $m_T\neq m_L$, $N_{00}$ and $W$ denote the $\overline{\rm MS}$ finite parts defined there. To define the subtraction tadpole we need the above expression $\bar{\mathcal{H}}^{(3)}_{\phi\chi A}$ split into a momentum exchanging term and a no-momentum-exchanging term. Here is the diagram of the integral:
\begin{equation}
    \AHdiag[valign=c, scale=1]{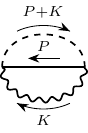}
    \label{eq:AH:PCAsunPOT}
\end{equation}

Splitting the expression in T and L modes, we can write:
\begin{align}
    \bar{\mathcal{H}}^{(3)}_{\phi\chi A} &= \mathcal{H}^{(3)}_{\phi\chi T} + \mathcal{H}^{(3)}_{\phi\chi L},\label{eq:H3PCAsumTL} \\
    \mathcal{H}^{(3)}_{\phi\chi T} &= \int_K \Delta_T(K) B_T(K), \label{eq:H3PCT} \\
    \mathcal{H}^{(3)}_{\phi\chi L} &= \int_K \Delta_L(K) B_L(K), \label{eq:H3PCL} 
\end{align}
where
\begin{align}
B_T(K) &= \int_{P}\,\Delta_\phi(P)\,\Delta_\chi(P+K)\left(\mathbf{p}^2-\frac{(\mathbf{p}\cdot\mathbf{k})^2}{\mathbf{k}^2}\right),\\[6pt]
B_L(K) &= \int_{P}\,\Delta_\phi(P)\,\Delta_\chi(P+K)\,\frac{\big(\mathbf{k}^2\,p_0-k_0\,\mathbf{k}\cdot\mathbf{p}\big)^2}{\mathbf{k}^2\,K^2},
\end{align}
With this setup, the no-exchanging between A and $\phi-\chi$ is obtain by taking $B_{T,L}(K\to0)$:
\begin{align}
    B_T(0) &= (d-2) R_{ii} \ , \\
    B_L(0) &= R_{00} \ .
\end{align}
Rewriting Equations~(\ref{eq:H3PCT}-\eqref{eq:H3PCL}), we get:
\begin{align}
\mathcal{H}_{\phi\chi T}(m_T) &=  2\,R_{ii}\,I_1^T(m_T)+\int_K \Delta_T(K)\,(B_T(K)-B_T(0) ) \ ,\\
\mathcal{H}_{\phi\chi L}(m_L) &= R_{00}\,I_1(m_L)+\int_K \Delta_L(K)\,( B_L(K)-B_L(0) ) \ ,
\end{align}
where the first term is the no-momentum-exchanged term we want to subtract. The subtraction tadpole is obtained by taking the $\phi$-derivative at fix $m_{\phi,\chi}$ to obtain the tadpole attached to the gauge boson propagator. 
The subtraction tadpole is:
\begin{align}
    V'_{\text{sub}} &= \frac{\partial}{\partial \phi}\left[ - \frac{1}{2}\,(2g_A)^2 \left(2\,R_{ii}\,I_1^T(m_T) + R_{00}\,I_1(m_L) \right) \right] \quad \quad \text{at fix $m_{i,j}^2$} \\
    &= - \frac{1}{2}\,(2g_A^2\phi)  \left( 2 I_2^T(m_T,m_T) (-4 g_A^2 \,R_{ii}) + I_2(m_L,m_L) (-4 g_A^2 R_{00}) \right)
\end{align}
As we resum the sunset at the tadpole level, we also need to resum the subtraction tadpole as shown in Eq.~\eqref{eq:V'sub}.

\subsubsection{Analytical $\mathcal{O}(\beta^2)$ Approximation of the Gauge-Boson Sunsets} \label{ss:AH:beta2}

For the purpose of comparing our Abelian Higgs HPD calculation of the effective potential to the NLO DR calculation, it is convenient to obtain simpler analytical expressions of the gauge boson sunsets that are accurate to the needed $\beta^2$ order in the high-T limit. (For practical calculations at arbitrary temperature, the entire HPD procedure outlined above can simply be done numerically using the full thermal integrals.)

The full sunsets $V_{\phi\chi A}$ and $V_{\phi AA}$ contain integrals with both the transverse and the longitudinal gauge propagator, Eqs.~\eqref{eq:barH3PCA_full} and \eqref{eq:barH(3)PAA}. In the HPD tadpole, Eq.~\eqref{eq:HPDtadAH}, we replace them by the following simpler expressions, evaluated at the resummed masses $m_i\to M_i$. The sunsets $V_{\phi\phi\phi}$ and $V_{\phi\chi\chi}$ are unchanged.

With these replacements, the tadpoles of the approximate sunsets, and the approximate subtraction tadpole in the case of $\phi\chi A$, differ from the full ones by $\mathcal{O}(\beta^3)$, which is beyond the accuracy of HPD. The proofs are given in Appendix~\ref{App:AH}.

\paragraph{$\phi\chi A$-sunset and its subtraction tadpole}
The approximate sunset keeps only the transverse mass, $m_L\to m_T$,
\begin{equation}
V^{\beta^2}_{\phi\chi A}(m_\phi,m_\chi,m_T,m_L) = -\frac{1}{2}\,(2g_A)^2\; \bar{\mathcal{H}}^{(3),\beta^2}_{\phi\chi A}(m_\phi,m_\chi,m_T) \ , \label{eq:AH:Vsun_PCA_beta2_sec}
\end{equation}
\begin{equation}
    \bar{\mathcal{H}}^{(3),\beta^2}_{\phi\chi A} = \mathcal{H}^{(3)}_{\phi\chi A}(m_\phi,m_\chi,m_T)\,, \label{eq:AH:barH3PCA_beta2_sec}
\end{equation}
so that the last four lines of Eq.~\eqref{eq:barH3PCA_full}, which are proportional to the difference between the $L$ and $T$ propagators, are dropped. To cancel the no-momentum-exchanged part of $\bar{\mathcal{H}}^{(3),\beta^2}_{\phi\chi A}$, the subtraction tadpole is modified accordingly:
\begin{equation}
V'^{\beta^2}_{\rm sub} = -\frac12 (2g_A^2\phi)\Big[\,2\,I_{2,T}(M_T,M_T)\big(-4g_A^2 R_{ii}(M_\phi,M_\chi)\big)
+ I_2(M_T,M_T)\big(-4g_A^2 R_{00}(M_\phi,M_\chi)\big)\Big]\,. \label{eq:AH:Vsub_beta2_sec}
\end{equation}

\paragraph{$\phi AA$-sunset}
The approximate sunset drops the function $F$ of Eq.~\eqref{eq:F(PTL)},
\begin{equation}
V^{\beta^2}_{\phi AA} = -\frac14 (2g_A^2\phi)^2\Big[\mathcal{H}^{(3)}_{\phi AA}(m_\phi,m_T,m_T)+\Big\{\mathcal{H}_3(m_\phi,m_L,m_L)-\mathcal{H}_3(m_\phi,m_T,m_T)\Big\}\Big]\,, \label{eq:Vsun_PAA_beta2}
\end{equation}
so that $V_{\phi AA}-V^{\beta^2}_{\phi AA}=-\frac14(2g_A^2\phi)^2F$. No subtraction tadpole is needed for this sunset.

\subsubsection{Final HPD tadpole result }

The HPD tadpole is the sum of the tree-level term, the daisy tadpoles with resummed masses, the $\phi$-derivative of the sunset potential evaluated at the resummed masses, and the subtraction tadpole:
\begin{equation}
V'_{\rm HPD}(\phi)
= V_0'(\phi)
+ V'_{\rm daisy}\big(M_\phi,M_\chi,M_T,M_L\big)
+ \Big[\frac{d}{d\phi} V_{\rm sunset}\Big]_{m_i\to M_i}
- V'_{\rm sub}\,, \label{eq:HPDtadAH}
\end{equation}

\subsection{Practical Summary of the Complete Procedure} \label{ss:AH:Recipe}
For the Abelian Higgs model in Landau gauge, the HPD potential at a given $\phi$ and $T$ is obtained as follows.
\begin{enumerate}
\item \textbf{Tree-level masses.} Write out $m_\phi^2=\nu^2+\tfrac12\lambda\phi^2$, $m_\chi^2=\nu^2+\tfrac16\lambda\phi^2$ and $m_T^2=m_L^2=g_A^2\phi^2$.
\item \textbf{Gap equations.} Solve the four coupled equations~\eqref{eq:AH:GAPphi}--\eqref{eq:AH:GAPL} for $M_\phi$, $M_\chi$, $M_T$ and $M_L$. The scalar equations contain only the diagrams with one quartic vertex; the transverse loop enters through $I_1^T$ of Eq.~\eqref{e.IT}. The vector equations also contain the scalar bubble at zero external momentum, $R_{ii}(M_\phi,M_\chi)$ for the transverse mode and $R_{00}(M_\phi,M_\chi)$ for the longitudinal mode.
\item \textbf{Daisy tadpoles.} Evaluate Eq.~\eqref{eq:AH:TADdaisy} with the resummed masses,
$V'_{\rm daisy}=\tfrac12(\lambda\phi)I_1(M_\phi)+\tfrac12\big(\tfrac{\lambda}{3}\phi\big)I_1(M_\chi)+\tfrac12(2g_A^2\phi)\big[2I_1^T(M_T)+I_1(M_L)\big]$.
\item \textbf{Sunsets.} Take the $\phi$-derivative of
$V_{\rm sunset}=V_{\phi\phi\phi}+V_{\phi\chi\chi}+V^{\beta^2}_{\phi AA}+V^{\beta^2}_{\phi\chi A}$,
with the last two given by Eqs.~\eqref{eq:Vsun_PAA_beta2} and~\eqref{eq:AH:Vsun_PCA_beta2_sec}, acting on the explicit couplings and on the tree-level masses, and then replace $m_i\to M_i$.
\item \textbf{Subtraction.} Subtract $V'^{\beta^2}_{\rm sub}$ of Eq.~\eqref{eq:AH:Vsub_beta2_sec}, the part of the $\phi\chi A$ sunset tadpole on the vector line that the bubbles in the gap equations of step 2 have already generated. 
\item \textbf{Potential.} Add the terms as in Eq.~\eqref{eq:HPDtadAH} and integrate,
$V_{\rm HPD}(\phi)=V_0(\phi)+\int_0^\phi d\phi'\,\big[V'_{\rm HPD}-V_0'\big](\phi')$,
solving the gap equations at each $\phi'$.
\end{enumerate}
Steps 4 and 5 may equally be carried out with the full sunsets~\eqref{eq:barH3PCA_full} and~\eqref{eq:barH(3)PAA} and the full subtraction tadpole~\eqref{eq:V'sub}; the two versions differ at $\mathcal{O}(\beta^3)$ (Appendix~\ref{App:AH}).

\subsection{Proof by Comparison with Dimensional Reduction}\label{ss:AH:DR}

In this section, we analytically compare the Abelian Higgs HPD tadpole with Dimensional reduction. To obtain an analytical result for HPD, we use the approximation defined in the previous section \ref{ss:AH:beta2}

\paragraph{Dimensional reduction.}

In DR the non-zero Matsubara modes are integrated out, which leaves a three-dimensional effective theory for the zero modes. The 3D fields are the scalar $\phi_3$ with the VEV, the Goldstone $\chi_3$, the spatial gauge field $A_i$, and the temporal component $A_0$, which becomes a scalar. In Euclidean signature, and with the complex field $\Phi_3=(\phi_3+i\chi_3)/\sqrt2$, the Lagrangian is
\begin{equation}
\begin{aligned}
\mathcal{L}_3 &= \frac14 F_{ij}^2 + |D_i\Phi_3|^2 + m_3^2\,\Phi_3^\dagger\Phi_3 + \frac{\lambda_3}{3!}(\Phi_3^\dagger\Phi_3)^2 \\
&\quad+ \frac12(\partial_iA_0)^2 + \frac12 m_{D3}^2A_0^2 + h_3\,A_0^2\,\Phi_3^\dagger\Phi_3 + \frac{\lambda_{A3}}{4!}A_0^4 \ ,
\end{aligned}
\label{eq:DR:L3}
\end{equation}
with $D_i=\partial_i-ig_3A_i$. The DR potential is the 3D effective potential multiplied by $T$, computed to two loops in 3D. Using DRalgo~\cite{Ekstedt:2022bff}, we can compute the tree-level (LO), one-loop (NLO) and two-loop parts (NNLO),
\begin{equation}
V_{\rm DR} = T\Big(V_3^{\rm LO}+V_3^{\rm NLO}+V_3^{\rm NNLO}\Big) \ ,
\label{eq:DR:Vtot}
\end{equation}
where the 3D masses are
\begin{equation}
\begin{aligned}
M_\phi^2 &= m_3^2+\tfrac12\lambda_3\phi_3^2,\qquad
M_\chi^2 = m_3^2+\tfrac16\lambda_3\phi_3^2,\\
M_A^2 &= g_3^2\phi_3^2,\qquad
M_{A_0}^2 = m_{D3}^2+h_3\phi_3^2 \ .
\end{aligned}
\label{eq:DR:masses}
\end{equation}
The tree-level and one-loop parts are
\begin{align}
V_3^{\rm LO} &= \frac12 m_3^2\phi_3^2+\frac{\lambda_3}{24}\phi_3^4 \ , \label{eq:DR:V0}\\
V_3^{\rm NLO} &= -\frac{1}{12\pi}\Big(M_\phi^3+M_\chi^3+2M_A^3+M_{A_0}^3\Big) \ , \label{eq:DR:V1}
\end{align}
and the two-loop part, with $\ell(x)\equiv\ln(\mu_3/x)$, is
\begin{align}
V_3^{\rm NNLO} &= \frac{h_3M_{A_0}}{32\pi^2}\big(M_\phi+M_\chi\big)+\frac{\lambda_{A3}}{128\pi^2}M_{A_0}^2 \nonumber\\
&\quad+\frac{M_\phi M_\chi}{192\pi^2}\big(6g_3^2+\lambda_3\big) \nonumber\\
&\quad+\frac{M_A}{96\pi^2}\Big[\big(6g_3^2-\lambda_3\big)M_\phi+\big(3g_3^2+\lambda_3\big)M_\chi\Big] \nonumber\\
&\quad+\frac{g_3^2}{512\pi^2M_A^2}\Big\{\big(3M_\chi^2-M_\phi^2\big)^2 \nonumber\\
&\qquad\qquad\times\Big[1+4\,\ell(M_A+M_\phi)-2\,\ell(2M_A+M_\phi)\Big] \nonumber\\
&\qquad\qquad-4M_\phi^4\Big[1+2\,\ell(M_\phi)\Big]\Big\} \nonumber\\
&\quad+\frac{3M_\chi^2-M_\phi^2}{256\pi^2}\Big[10g_3^2+3\lambda_3+\big(4\lambda_3-8g_3^2\big)\ell(M_A+M_\phi) \nonumber\\
&\qquad\quad+\big(8g_3^2-2\lambda_3\big)\ell(2M_A+M_\phi)\nonumber\\
&\qquad\quad+16g_3^2\,\ell(M_A+M_\chi+M_\phi)\Big] \nonumber\\
&\quad+\frac{\phi_3^2}{4608\pi^2}\Big[-288g_3^4-144h_3^2+132g_3^2\lambda_3+17\lambda_3^2 \nonumber\\
&\qquad-24\lambda_3^2\,\ell(3M_\phi)-288h_3^2\,\ell(2M_{A_0}+M_\phi) \nonumber\\
&\qquad+36\big(2g_3^2-\lambda_3\big)^2\ell(M_A+M_\phi) \nonumber\\
&\qquad-\big(576g_3^4-144g_3^2\lambda_3+18\lambda_3^2\big)\ell(2M_A+M_\phi) \nonumber\\
&\qquad+16\lambda_3^2\,\ell(M_\chi+M_\phi)-8\lambda_3^2\,\ell(2M_\chi+M_\phi) \nonumber\\
&\qquad-\big(144g_3^4-192g_3^2\lambda_3+16\lambda_3^2\big)\ell(M_A+M_\chi+M_\phi)\Big] \ . \label{eq:DR:V2}
\end{align}

\paragraph{Matching.}
The 3D parameters are fixed by matching to the 4D theory, which together with the potential was obtained with DRalgo~\cite{Ekstedt:2022bff}. At leading order, with $m_\phi^2=\nu^2+\frac12\lambda\phi^2$, $m_\chi^2=\nu^2+\frac16\lambda\phi^2$ and $m_A^2=g_A^2\phi^2$,
\begin{equation}
\begin{aligned}
&m_3^2=\nu^2+T^2\Big(\frac{g_A^2}{4}+\frac{\lambda}{18}\Big),\quad
\lambda_3=T\lambda,\quad
g_3^2=Tg_A^2,\quad
m_{D3}^2=\frac{g_A^2T^2}{3},\\
&h_3=Tg_A^2,\quad
\lambda_{A3}=\frac{g_A^4T}{\pi^2},\quad
\phi_3^2=\frac{\phi^2}{T} \ .
\end{aligned}
\label{eq:DR:matchLO}
\end{equation}
The corresponding 3D masses at leading order are
\begin{equation}
\begin{aligned}
M_\phi^2 &= m_\phi^2+T^2\Big(\frac{g_A^2}{4}+\frac{\lambda}{18}\Big),\qquad
M_\chi^2 = m_\chi^2+T^2\Big(\frac{g_A^2}{4}+\frac{\lambda}{18}\Big),\\
M_A^2 &= m_A^2,\qquad
M_{A_0}^2 = m_A^2+\frac{g_A^2T^2}{3} \ .
\end{aligned}
\label{eq:DR:massLO}
\end{equation}
At next-to-leading order, with $L_R=\log(\bar\mu^2/T^2)+2\gamma_E-2\log4\pi$,  and the thermal-mass bracket
\begin{equation}
\begin{aligned}
\rho_T &\equiv \frac{g_A^2}{4}+\frac{\lambda}{18}
+\frac{\lambda^2}{\pi^2}\Big(-\frac{\gamma_E}{144}+\frac{L_R}{864}+\frac{\ln A_G}{12}+\frac{1}{72} \ln(\mu_3/\bar\mu) \Big)\\
&\quad+\frac{g_A^4}{\pi^2}\Big(-\frac1{72}-\frac{3\gamma_E}{16}+\frac{23L_R}{192}+\frac{9\ln A_G}{4}+\frac{3}{8} \ln(\mu_3/\bar\mu)\Big)\\
&\quad+\frac{\lambda g_A^2}{\pi^2}\Big(\frac1{144}+\frac{\gamma_E}{24}-\frac{L_R}{48}-\frac{\ln A_G}{2}-\frac{1}{12} \ln(\mu_3/\bar\mu) \Big)\ ,
\end{aligned}
\label{eq:DR:DeltaT}
\end{equation}
so that the 3D parameters are
\begin{align}
m_3^2 &= \nu^2\Big(1+\frac{3g_A^2L_R}{16\pi^2}-\frac{\lambda L_R}{24\pi^2}\Big)+T^2\rho_T \ ,\nonumber\\
\lambda_3 &= T\Big[\lambda\Big(1+\frac{3g_A^2L_R}{8\pi^2}\Big)-\frac{5\lambda^2L_R}{48\pi^2}\nonumber\\
&\qquad+g_A^4\Big(\frac{3}{4\pi^2}-\frac{9L_R}{8\pi^2}\Big)\Big] \ ,\nonumber\\
g_3^2 &= T\Big(g_A^2-\frac{g_A^4L_R}{48\pi^2}\Big) \ ,\qquad
\phi_3^2=\Big(1-\frac{3g_A^2L_R}{16\pi^2}\Big)\frac{\phi^2}{T} \ ,\nonumber\\
m_{D3}^2 &= \frac{g_A^2\nu^2}{4\pi^2}+T^2\Big[\frac{g_A^2}{3}+g_A^4\Big(\frac{7}{144\pi^2}-\frac{L_R}{144\pi^2}\Big)\nonumber\\
&\qquad+\frac{g_A^2\lambda}{72\pi^2}\Big] \ ,\nonumber\\
h_3 &= T\Big[g_A^2+g_A^4\Big(\frac{1}{12\pi^2}-\frac{L_R}{48\pi^2}\Big)+\frac{g_A^2\lambda}{12\pi^2}\Big] \ ,\nonumber\\
\lambda_{A3}&=\frac{g_A^4T}{\pi^2} \ . \label{eq:DR:matchNLO}
\end{align}
The corresponding 3D masses at next-to-leading order are
\begin{align}
M_\phi^2 &= m_\phi^2\Big(1+\frac{3g_A^2L_R}{16\pi^2}-\frac{\lambda L_R}{24\pi^2}\Big)-\frac{\lambda^2\phi^2L_R}{32\pi^2}\nonumber\\
&\quad+g_A^2m_A^2\Big(\frac{3}{8\pi^2}-\frac{9L_R}{16\pi^2}\Big)+T^2\rho_T \ ,\nonumber\\
M_\chi^2 &= m_\chi^2\Big(1+\frac{3g_A^2L_R}{16\pi^2}-\frac{\lambda L_R}{24\pi^2}\Big)-\frac{\lambda^2\phi^2L_R}{96\pi^2}\nonumber\\
&\quad+g_A^2m_A^2\Big(\frac{1}{8\pi^2}-\frac{3L_R}{16\pi^2}\Big)+T^2\rho_T \ ,\nonumber\\
M_A^2 &= \Big(1-\frac{5g_A^2L_R}{24\pi^2}\Big)m_A^2 \ ,\nonumber\\
M_{A_0}^2 &= m_A^2\Big[1+\frac{\lambda}{12\pi^2}+g_A^2\Big(\frac{1}{12\pi^2}-\frac{5L_R}{24\pi^2}\Big)\Big]+\frac{g_A^2\nu^2}{4\pi^2}\nonumber\\
&\quad+T^2\Big[\frac{g_A^2}{3}+g_A^4\Big(\frac{7}{144\pi^2}-\frac{L_R}{144\pi^2}\Big)+\frac{g_A^2\lambda}{72\pi^2}\Big] \ . \label{eq:DR:massNLO}
\end{align}
which agree with Eq.~\eqref{eq:DR:masses} evaluated with the parameters \eqref{eq:DR:matchNLO} up to two-loop terms.

We compare HPD with two versions of the DR potential,
\begin{itemize}
\item $V_{\rm DR}^{\rm mix}$: the parameters of $V_3^{\rm LO}$ are matched at next-to-leading order, Eq.~\eqref{eq:DR:matchNLO}, while $V_3^{\rm NLO}$ and $V_3^{\rm NNLO}$ use the leading-order matching and masses of Eqs.~(\ref{eq:DR:matchLO}, \ref{eq:DR:massLO});
\item $V_{\rm DR}^{\rm NLO}$: the parameters and the masses of all three parts are matched at next-to-leading order, Eqs.~(\ref{eq:DR:matchNLO}, \ref{eq:DR:massNLO}).
\end{itemize}

\paragraph{Comparison.}

We compare the HPD tadpole of Eq.~\eqref{eq:HPDtadAH}, with the $\beta^2$ sunsets of Sec.~\ref{ss:AH:beta2}, to the DR tadpole $V_{\rm DR}'=dV_{\rm DR}/d\phi$ of both versions above. We solve the gap equations and expand the tadpoles to fourth order in the couplings, keeping every combination of $\lambda$ and $g_A$, i.e.\ all terms $\lambda^a g_A^{b}$ with $a+b/2\le4$ (with $\nu^2$, $\phi$ and $T$ not expanded), and in $1/\pi$, which is the expansion in $\beta$. The result is
\begin{itemize}
\item HPD agrees with $V_{\rm DR}^{\prime\,{\rm mix}}$ through fourth order in the couplings, for every term up to and including $1/\pi^2$, i.e.\ $\mathcal{O}(\beta^2)$. Since $V_{\rm DR}^{\rm mix}$ and $V_{\rm DR}^{\rm NLO}$ differ only at $1/\pi^3$ (see below), the same holds for $V_{\rm DR}^{\prime\,{\rm NLO}}$.
\item The NLO matching of the parameters of $V_3^{\rm LO}$ is required. With leading-order matching in all three parts, the difference from HPD is already of order $1/\pi^2$. The NLO corrections to the parameters and masses inside $V_3^{\rm NLO}$ and $V_3^{\rm NNLO}$ enter first at $1/\pi^3$. Therefore, $V_{\rm DR}^{\rm mix}$ and $V_{\rm DR}^{\rm NLO}$ are equivalent at this order.
\end{itemize}

We expand to fourth order in the couplings to capture every tadpole topology that contributes up to $\mathcal{O}(\beta^2)$ together with its first hard-loop insertion, although this is not a comparison to all orders. The tadpoles can be expanded in terms of $\alpha$ and $\beta$,
\begin{equation}
\alpha=\frac{c\,T^2}{m^2}\ ,\qquad \beta=\frac{c\,T}{\pi m}\ ,\qquad c=\lambda\ \text{or}\ g_A^2\ ,
\end{equation}
where $m$ is the mass of the line carrying the loop. Each additional loop in a diagram multiplies it by one of three factors: $\alpha$, for a hard one-loop tadpole inserted on a line; $\beta$, for a soft loop; or $c/\pi^2=\beta^2/\alpha$, for the second loop of the sunset. The diagrams up to $\mathcal{O}(\beta^2)$ are
\begin{itemize}
\item \emph{Daisy} ($\beta^1$): a chain of non-zero-mode loops inserted in a single zero-mode loop tadpole, to arbitrary power of $\alpha$. The single zero-mode loop tadpole is first order in the couplings and the chains start at second order.
\item \emph{Super-daisy} ($\beta^2$): a chain of non-zero-mode loops inserted in a double zero-mode loop tadpole. The double zero-mode loop tadpole is second order in the couplings and the chains start at third order.
\item \emph{Sunset} ($\beta^2$): at the tadpole level, the sunset splits into two contributions: the external leg attached to a cubic vertex (Eq.~\eqref{TADlollipop}) and the external leg attached to a propagator (Eq.~\eqref{TADsunsetPROGattach}). For $V_{\phi\phi\phi}$, $V_{\phi\chi\chi}$ and $V_{\phi AA}$, the former is second order in the couplings and the latter, which costs an extra $\partial m^2/\partial\phi$, is third order, so its first hard-loop insertion is at fourth order. For $V_{\phi\chi A}$, the cubic vertex does not depend on $\phi$, so only the latter case contributes. Its propagator-attached tadpole is second order, so its first hard-loop insertion is at third order.
\end{itemize}
Every other diagram topology is $\mathcal{O}(\beta^3)$ or higher. Fourth order in the couplings therefore contains each distinct topology up to $\mathcal{O}(\beta^2)$ together with its first dressing. Beyond fourth order, the diagrams at $\mathcal{O}(\beta^2)$ differ from these only by further repetitions of the same insertions, which the gap equations already generate.

To conclude, the fixed-order comparison shows that HPD and DR agree up to and including $1/\pi^2$. Therefore, the HPD tadpole with the $\beta^2$ sunsets reproduces the DR result up to and including $\mathcal{O}(\beta^2)$.

\section{Conclusions} \label{s:conclusion}

Hybrid Partial Dressing was introduced in ref.~\cite{Berthiaume:2026dkt} as a simple modification of gap-equation resummation which removes the overlapping-momentum problem and is accurate up to and including $\mathcal{O}(\beta^2)$, at any temperature, for scalar theories with a single background field.

In this paper, which is a first in the series of two, we make a first step towards generalizing HPD to be applicable to realistic BSM models.
We show how the HPD procedure generalizes when including fermions, general mixed scalar sectors, and (broken) abelian gauge bosons in the theory. We verify the correctness of the HPD effective potential by explicit diagrammatic comparison to the full effective potential and analytical comparison to the NLO Dimensional Reduction calculation, both in the high-T approximation. Outside the high-T approximation, the $\beta^2$ accuracy of HPD translates to two-loop exactness of the effective potential, making our results reliable for any temperature.

We show that the fermions, do not require a gap equation, as they do not have zero Matsubara modes, and as such do not suffer from infrared problems in contrast to bosonic fields, and chiral symmetry protects them from getting a thermal mass correction that does not vanish as $m_f$ goes to zero. Thus, we show that we only need to include the two-loop fermion sunset with its subtraction tadpole, and then the potential will be accurate to the required $\mathcal{O}(\beta^2)$.

For scalars with cubic couplings, no new modifications are needed. The method of~\cite{Berthiaume:2026dkt} generalizes trivially, as the explicit cubic couplings simply add to the field-dependent ones.

For the more complicated scalar sectors with several background fields and scalar mixing, the only difference is that the gap equations become matrix equations, whose solutions give  thermal masses and thermal mixing angles. Then one needs to do a line integral of the tadpole, that we show is path independent, which is an important consistency check (See also Ref.~\cite{Li:2026fuy}, and Ref.~\cite{Bahl:2024ykv} for the original multi-field procedure, which we extend to HPD and thereby make accurate to $\mathcal{O}(\beta^2)$).

In both cases we verified the $\mathcal{O}(\beta^2)$ accuracy by explicit comparison with Feynman diagrams.

Gauge bosons, on the other hand, required more care. The thermal bath causes the transverse and longitudinal modes to have seperate gap equations, and the bubble diagrams cannot be dismissed from the vector bosons gap equations, as they contribute to the thermal mass at the leading order. The resummed tadpole will then generate parts of the scalar-scalar-vector sunset that need to be subtracted to avoid double counting. Fortunately, this subtraction is straightforward with the ingredients already assembled for the HPD calculation.

We show this construction in the Abelian Higgs model in Landau gauge, and demonstrate the HPD effective potential is equivalent at $\beta^2$ order to NLO DR in the high-T expansion. We also showed that the polarization-dependent sunset can be replaced by a much simpler expression at this order, because the longitudinal vector zero mode only couples to scalar loops from which the scalar zero mode is absent.

Our analyses demonstrate how one can construct a finite temperature effective potential valid at all temperatures for many theories relevant for BSM studies.
The proofs presented here are carried out in the high-temperature limit, since this is when an analytic comparison to explicit diagrams and to
NLO DR is possible. The HPD procedure itself does not rely on this limit: at arbitrary temperature, the same gap equations, tadpoles, and sunsets are evaluated numerically
with the full thermal integrals, the potential is two-loop exaxt, and is renormalization-group
improved exactly as in~\cite{Berthiaume:2026dkt}.

 In the Part II companion paper~\cite{HPD:partII} we will generalize these Abelian results to non-Abelian gauge theories, where triple-gauge and ghost vertices generate additional bubbles and sunsets and the neutral vector bosons mix in a temperature- and polarization-dependent way.\footnote{This will  allow HPD to supersede various recent extensions of standard partial dressing for BSM extensions~\cite{Munzenberg:2026pla, Qiu:2026bje}, which are only accurate to order $\beta$ due to the way that sunset contributions are treated or omitted.}
We will then demonstrate how all these pieces fit together in realistic calculations by calculating the HPD effective potential for the electroweak phase transition in several BSM benchmark scenarios.

Two more fundamental questions remain open in the gauge sector. First, in non-Abelian gauge theories, the transverse vector polarization is not screened at leading order, so that their expansion parameter $g^2T/M_T$ is not small near the symmetric phase $\phi \rightarrow 0$. This is the well-known Linde problem~\cite{Linde:1980ts}, which is shared by all perturbative approaches. It does not obstruct the application of HPD to the electroweak sector in ~\cite{HPD:partII}, as the non-perturbative contribution to the transverse modes enters the potential at order $g_A^6 T^4$, which is beyond the accuracy of HPD and NLO DR. In the broken phase, the field dependent mass $m_T \sim g \phi $ keeps the perturbative expansion under control for $\phi \gtrsim gT$, which covers the region relevant for strong phase transitions. HPD, like DR, is therefore limited by the Linde problem only for weak transitions.\footnote{For strong phase transitions the problematic effects are known to be small, as shown for DR by direct comparison of perturbative and lattice results~\cite{Kajantie:1995kf, Gould:2022ran}.} How the Linde problem affects self-consistent resummation at higher orders, and for weak transitions, deserves a dedicated study.
Second, we work in Landau gauge when studying gauge theories. The problem of gauge dependence of the effective potential is not unique to HPD, but it is possible that HPD will ameliorate some issues connected to gauge dependence.
We must therefore study the gauge dependence of the HPD effective potential and its relation to gauge-invariant formulations of the perturbative expansion~\cite{Schicho:2022wty,
Lofgren:2021ogg, Hirvonen:2021zej}.

It is clear that HPD has made significant progress towards becoming a complete framework for studying first order phase transitions, considering its wide range of validity in temperature and particle masses, relative technical simplicity, and versatility for different BSM scenarios. This may soon enable comprehensive and robust studies of all kinds of perturbative phase transitions, including previously inaccessible ones with sizeabke couplings, massive spectators in the plasma, or supercooling.

\subsection*{Acknowledgments}
We thank Bryce Friesen for useful discussions. 
The work of RB, DC and AR was in part supported by Discovery Grants from the Natural Sciences
and Engineering Research Council of Canada, the
Canada Research Chair program, 
the Ontario Early Researcher Award, and the University of Toronto McLean Award.
The work of RB was additionally supported by the Canada Graduate Research Scholarship Doctoral award.
The work  of AR was additionally supported by the HQP Pooled Resources program of the Arthur B. McDonald Canadian Astroparticle Physics Research Institute.

\subsection*{AI Disclosure}
In our analysis and the preparation of this manuscript, Claude and ChatGPT were used in the following way: to assist with simple coding segments, in particular interfacing with DRAlgo, all of which was human-verified;
to facilitate a very limited number of analytical simplifications or approximations of loop integrals, for all of which a fully human derivation was ultimately constructed; 
to accelerate  the creation of latex figures and feynman diagrams, all of which was human-verified;
to assist with many literature searches; 
and to provide feedback on draft versions of the paper to help identify inconsistencies, editing mistakes, etc.

\appendix

\section{Thermal Integrals} \label{a.thermalint}

We now define the bosonic and fermionic thermal function (\ref{aa.thermalint.FUNChighT}) and various important scalar thermal loop integrals that are used throughout our analysis (\ref{aa.thermalint.ScalarSingleInt}- \ref{aa.thermalint.ScalarSuset}). 

\subsection{Thermal Function: High temperature limit}
\label{aa.thermalint.FUNChighT}

The bosonic and fermionic thermal functions define the thermal effective potential at one loop:
\begin{equation}
    J_{B/F}\left(\frac{m^2}{T^2}\right) = \int^\infty_0 dx \, x^2 \log{\left[ 1 \mp e^{-\sqrt{x^2 + m^2/T^2}}\right]} \ .
\end{equation}

These functions have useful and commonly used high temperature expansions:
\begin{alignat}{4}
    \label{e.JBhighT}
    J_B(y^2) &\simeq - &&\frac{\pi^4}{45} &&+ \frac{\pi^2}{12} y^2 - \frac{\pi}{6} (y^2)^{3/2} &&- \frac{1}{32}y^4 \log \frac{y^2}{a_b}  \quad \text{for }  y^2 \ll 1  \ , \\
    \label{e.JFhighT}
    J_F(y^2) &\simeq &&\frac{7\pi^4}{360} &&- \frac{\pi^2}{24} y^2  &&- \frac{1}{32} y^4 \log \frac{y^2}{a_f}  \quad \text{for }  y^2 \ll 1  \ .
\end{alignat}
where $a_b = 16 \pi^2 \exp(3/2 - 2 \gamma_E) \, [ \log{a_b} = 5.4076 ]$, $a_f = \pi^2 \exp(3/2 - 2 \gamma_E) \, [ \log{a_f} = 2.6351 ] $, and $\gamma_E$ is Euler-Mascharoni constant. Note that $J_F(y^2)$ as no $y^3$-contribution, since it arises from the zero Matsubara mode.

\subsection{Single momentum scalar thermal integrals with single mass} \label{aa.thermalint.ScalarSingleInt}
The following integrals include the zero-temperature contributions: 
\begin{alignat}{2}
\label{e.I0}
    I_0(m) &= - &&T \sum_{n=-\infty}^{\infty}\int\frac{d^3p}{(2\pi)^3} \log(p^2 + m^2 + (2\pi n T)^2) \ , \\
    \label{e.Ij}
    I_j(m) &= &&T \sum_{n=-\infty}^{\infty}\int\frac{d^3p}{(2\pi)^3} \frac{1}{(p^2 + m^2 + (2\pi n T)^2)^j} \ .
\end{alignat}
\paragraph{Transverse vector loops.}
In $d=4-2\epsilon$ dimensions the transverse projector has ${\rm tr}\,P_T=d-2=2-2\epsilon$, while ${\rm tr}\,P_L=1$. A loop of the transverse vector modes therefore carries a factor $d-2$ rather than $2$, and we define
\begin{equation}
    2\,I_1^{T}(m) \equiv (d-2)\, I_1(m) \ , \qquad 2\,I_{2}^T(m,m) \equiv (d-2)\, I_2(m,m) \ ,
    \label{e.IT_def}
\end{equation}
where the integrals on the right-hand side are the unrenormalized ones. Their ultraviolet poles are
\begin{equation}
    I_1^{\rm bare}(m) = I_1(m) - \frac{m^2}{16\pi^2\epsilon} + \mathcal{O}(\epsilon) \ , \qquad
    I_2^{\rm bare}(m,m) = -\frac{\partial I_1^{\rm bare}}{\partial m^2} = I_2(m,m) + \frac{1}{16\pi^2\epsilon} + \mathcal{O}(\epsilon) \ ,
\end{equation}
with $I_1$ and $I_2$ the $\overline{\rm MS}$ finite parts of Eq.~\eqref{e.Ij}. The $-\epsilon$ in $(d-2)/2=1-\epsilon$ multiplies the pole and leaves a finite constant, so that after $\overline{\rm MS}$ renormalization
\begin{equation}
    \boxed{\; I_1^{T}(m) = I_1(m) + \frac{m^2}{16\pi^2} \ , \qquad I_{2}^T(m,m) = I_2(m,m) - \frac{1}{16\pi^2} \;}
    \label{e.IT}
\end{equation}
The two are consistent, $I_{2}^T=-\partial I_1^T/\partial m^2$. The constants are independent of temperature and belong to the non-zero mode part of the integrals; the zero mode parts $I_j^\bullet$ are unchanged. The longitudinal mode has ${\rm tr}\,P_L=1$ exactly, so $I_1(M_L)$ and $I_2(M_L,M_L)$ receive no additional constant.

As a check, at zero temperature one scalar degree of freedom contributes $\frac{m^4}{64\pi^2}\big(\log\frac{m^2}{\bar\mu^2}-\frac32\big)$ to the potential, with pole $-\frac{m^4}{64\pi^2\epsilon}$. A massive vector in Landau gauge has $d-1=3-2\epsilon$ modes, and the $-2\epsilon$ times the pole adds $\frac{2m^4}{64\pi^2}$,
\begin{equation}
    V_A = \frac{m^4}{64\pi^2}\Big(3\log\frac{m^2}{\bar\mu^2}-\frac92+2\Big) = \frac{3m^4}{64\pi^2}\Big(\log\frac{m^2}{\bar\mu^2}-\frac56\Big) \ ,
\end{equation}
which is the standard result for gauge bosons. The same constant follows from Eq.~\eqref{e.IT}: $\partial V_A/\partial m^2\supset\frac12\cdot2\,\big(I_1^T-I_1\big)=\frac{m^2}{16\pi^2}$.

It is useful to separate zero ($\bullet$) and non-zero ($\times$) matsubara mode loops:
\begin{alignat}{2}
    I^\bullet_0(m) &= - &&T \int\frac{d^3p}{(2\pi)^3} \log(p^2 + m^2)   \ ,\\
    I^\bullet_j(m) &= &&T \int\frac{d^3p}{(2\pi)^3} \frac{1}{(p^2 + m^2)^j}  \ ,\\
    I^\times_0(m) &= - &&T \sum_{n\neq 0}\int\frac{d^3p}{(2\pi)^3} \log(p^2 + m^2 + (2\pi n T)^2) \ , \\
        I^\times_j(m) &= &&T \sum_{n\neq 0}\int\frac{d^3p}{(2\pi)^3} \frac{1}{(p^2 + m^2 + (2\pi n T)^2)^j} \ .
\end{alignat}
In Table.~\ref{t:thlo}, we show the first few thermal loop integrals $I_j$ that we will use when evaluating diagrams, explicitly calculated in high-temperature approximation including the zero-T contributions \cite{Boyd:1993tz}.
\begingroup
\setlength{\tabcolsep}{10pt} 
\renewcommand{\arraystretch}{1.3} 
\begin{table}
\begin{center}
\caption{Thermal scalar loop integrals where $L_R \equiv \log\left(\frac{\mu_0^2}{16 \pi^2 e^{-2\gamma_E}T^2}\right)$}
\label{t:thlo}
\begin{tabular}{|| c |c|c|c|c|c ||}
\hline
$j$ & 0 & 1 & 2 & 3 & 4 \\
\hline
$I^\bullet_j(m)$
    & $ \frac{T m^3}{6 \pi} $
    & $ -\frac{T m}{4 \pi} $
    & $ \frac{T}{8 \pi m} $
    & $ \frac{T}{32 \pi m^3} $
    & $\frac{T}{64 \pi m^5}$
     \\
\hline
$I^\times_j(m)$
    & $ \frac{\pi^2 T^4}{45}-\frac{T^2 m^2}{12} + \frac{m^4 L_R}{32 \pi^2}  $
    & $ \frac{T^2}{12} - \frac{m^2 L_R}{16 \pi^2}  $
    & $ \frac{L_R}{16 \pi^2}  $
    & 0
    & 0
    \\
\hline 
\end{tabular}
\end{center}
\end{table}
\endgroup

\subsection{Single momentum scalar thermal integrals with multiple masses} \label{aa.thermalint.ScalarMultipleInt}
We also introduce the two-propagator integral with two different masses \cite{Bahl:2024ykv}:
\begin{align}
    I_2(m_1,m_2) &= T \sum_{n=-\infty}^{\infty}\int\frac{d^3p}{(2\pi)^3} \frac{1}{(p^2 + m_1^2 + (2\pi n T)^2) (p^2 + m_2^2 + (2\pi n T)^2)} \\
   &= \frac{I_1(m_2) - I_1(m_1)}{m_1^2-m_2^2}  \label{e.I2diffmass} \\ 
   &\approx  \frac{T}{4\pi (m_1 +m _2)} + \frac{L_{R}}{16 \pi^2} \ . 
\end{align}
where the high-temperature limit was taken in the last line. The three-propagator integral with two different masses follows
\begin{align}
    I_3(m_1,m_2, m_2) &= T \sum_{n=-\infty}^{\infty}\int\frac{d^3p}{(2\pi)^3} \frac{1}{(p^2 + m_1^2 + (2\pi n T)^2) (p^2 + m_2^2 + (2\pi n T)^2)^2} \\
   &= - \frac{\partial}{\partial m_2^2} I_2(m_1,m_2)
   \label{e.I3diffmass} \\ 
   &\approx  \frac{T}{8\pi} \frac{1}{m_2 (m_1 +m _2)^2} \ ,
\end{align}
where the high-temperature limit was taken in the last line.

\subsection{Sunset thermal scalar integrals with multiple masses} \label{aa.thermalint.ScalarSuset}
\begin{figure}[!ht]
    \hfill
    \subfloat[$\mathcal{H}_3$\label{subfig-1:SunsetIntDiag}]{\includegraphics[valign=c,scale=1]{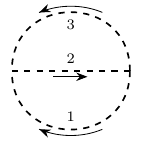}}
    \hfill
    \subfloat[$\mathcal{H}_4$\label{subfig-2:SunsetIntDiag}]{\includegraphics[valign=c,scale=1]{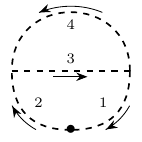}} 
    \hfill \
    \caption{Diagrammatic representation of the sunset integrals in Eqs.~\ref{eq:H3}–\ref{eq:H4}, with mass indices indicated on each propagator. See the corresponding equations for the explicit momentum dependence.}
    \label{fig:SunsetIntDiag}
  \end{figure}

Here we define define the sunset integrals described in a diagrammatic way in Fig.~\ref{fig:SunsetIntDiag}. The general forms of the three-, four-propagator sunset integrals needed for our calculations are given below
\begin{align}
    \mathcal{H}_3 (m_1,m_2,m_3) &= T^2 \SumInt_{K,P} \frac{1}{(K^2+m_1^2)((P+K)^2 + m_2^2)(P^2+ m_3^2)}  \label{eq:H3} \ , \\
    \mathcal{H}_4 (m_1,m_2,m_3, m_4) &= T^2 \SumInt_{K,P} \frac{1}{(K^2+m_1^2)(K^2+m_2^2)((P+K)^2 + m_3^2)(P^2+ m_4^2)} \label{eq:H4} \ ,
\end{align}
 where we define the four-momenta in Euclidean signature $P = (\omega_p, p)$ and  $K = (\omega_k, k)$ with the bosonic matsubarra modes $\omega_p, \omega_k$, and $\SumInt_{K} = \sum_{\omega_k} \int \frac{d^3 k}{(2\pi^3)}$. We can relate $\mathcal{H}_4$ to $\mathcal{H}_3$ \cite{Bahl:2024ykv}
 \begin{equation}
    \mathcal{H}_4 (m_1,m_2,m_3,m_4) = 
    \begin{cases} 
    \displaystyle - \frac{\partial}{\partial m_1^2} \mathcal{H}_3 (m_1,m_3,m_4),  & m_1 = m_2 \\
    \displaystyle \frac{\mathcal{H}_3 (m_2,m_3,m_4) - \mathcal{H}_3 (m_1,m_3,m_4)}{m_1^2 - m_2^2},  & m_1 \ne m_2
    \end{cases}
 \end{equation}

In the high-temperature approximation, we get the following leading results, which exclude the zero-temperature contributions \cite{Parwani:1991gq, Arnold:1992rz, PhysRevD.65.045015, Ekstedt:2020qyp, Bahl:2024ykv}
\begin{align}
    \mathcal{H}_3 (m_1,m_2,m_3) &= -\frac{T^2}{32 \pi^2} \left( \log \left[ \frac{(m_1 + m_2 + m_3)^2}{9 \mu T} \right] + 1.65 \right) \label{eq:H3highT} \ ,\\
    \mathcal{H}_4 (m_1,m_2,m_3,m_4) &= 
    \begin{cases} \displaystyle \frac{T^2}{32\pi^2}\frac{1}{m_1 (m_1+m_3+m_4)} ,  &m_1 = m_2 \\
    \displaystyle \frac{T^2}{16\pi^2}\frac{1}{m_1^2 - m_2^2} \log{\left(\frac{m_1+m_3+m_4}{m_2+m_3+m_4}\right)} ,  &m_1 \ne m_2 \ .
    \end{cases}
    \label{eq:H4highT} 
\end{align}

The sunset integral expression \eqref{eq:H4highT} includes the overlapping momenta. To determine the order in $\beta$ of a given diagram, we will neglect the overlapping momenta between the two loops by treating, as shown in Figure \ref{fig:SunsetIntDiag}, the lower propagator(s) as the first loop and the middle and upper propagators as the second loop. This allows us to systematically establish the order in $\beta$ of the sunset vacuum diagrams using the parameters defined in Equations \eqref{eq:2vevs:parameters} and \eqref{eq:2vevs:MIXparameters}. Neglecting the overlapping momenta, this expression to $\beta^2$ becomes
\begin{equation}
    \mathcal{H}_4 (m_1,m_2,m_3, m_4) \approx 
    I^\bullet_2(m_1,m_2) I^\bullet_2 (m_3, m_4) 
    = \frac{T^2}{16 \pi
    ^2} \frac{1}{(m_1+m_2) (m_3+m_4)}
    \label{eq:H4highT_NOoverlapping} \ ,
\end{equation}
where the relevant thermal integrals are defined above.


\providecommand{\FAPPpath}{Fermion_appendix_diagrams/}
\providecommand{\FAPPdiag}[2][valign=c,scale=1]{\includegraphics[#1]{\FAPPpath #2.pdf}}

\providecommand{\slashed}[1]{\mathord{\ooalign{\hfil/\hfil\crcr$#1$}}}
\section{Fermion integrals for the scalar and fermion theory} \label{App:Fermion}
This appendix collects the integrals that are new in the theory of Dirac fermion coupled to the scalar. The scalar loop integrals $I_j(m)$ and the sunset integrals $\mathcal{H}_3$, $\mathcal{H}_4$ are those of Appendix~\ref{a.thermalint}, and the logarithm $L_R=\log(\bar\mu^2/T^2)-3.9076$ of Table~\ref{t:thlo} is the one used in the section (with $\mu_0=\bar\mu$).

For fermions the Matsubara frequencies are $\omega_n=(2n+1)\pi T$, and we write $\SumInt_{\{P\}}$ for the sum-integral over a fermionic four-momentum $P=(\omega_n,p)$, with the same normalisation as the bosonic $\SumInt_P$ of Appendix~\ref{a.thermalint} (the factors of $T$ are explicit). The momentum $P+Q$ of two fermionic momenta is bosonic. We write $F(P)=P^2+m_f^2$ for a fermion propagator denominator and $S(K)=K^2+m^2$ for a scalar one, and we define the fermionic integrals
\begin{align}
    I_f(m_f) &= T\SumInt_{\{P\}}\frac{1}{P^2+m_f^2}, \\
    \mathcal{H}_{ff}(m_f,m) &= T^2\SumInt_{\{P\},\{Q\}}\frac{1}{(P^2+m_f^2)(Q^2+m_f^2)((P+Q)^2+m^2)} .
\end{align}
In the high temperature limit \cite{Arnold:1992rz}
\begin{equation}
    I_f(m_f) = -\frac{T^2}{24} - \frac{m_f^2}{16\pi^2}L_f, \qquad L_f=\log\frac{\bar\mu^2}{T^2}-1.1351 ,
    \label{eq:AppF:If}
\end{equation}
and  bare $\mathcal{H}_{ff}$ has no $\mathcal{O}(T^2)$ term \cite{Arnold:1992rz}. 

\subsection{Fermion loop integrals} \label{App:Fermion_loop_int}
We derive the entries of Table~\ref{tab:1vev+fermion:fermion_loop_int} below.

\subsubsection{\texorpdfstring{$F_0(m_f)$}{F0(mf)}}
The first integral is defined from the one-loop effective potential of the Dirac fermion,
\begin{equation}
    V_{F}(m_f) = -\tfrac12 F_0(m_f), \qquad
    F_0(m_f) = 4T\SumInt_{\{P\}}\log\left(P^2+m_f^2\right),
\end{equation}
where the factor 4 is the trace over the Dirac indices and the factor $-1$ is the fermion loop. The fermion loop only has non-zero modes because of the fermionic Matsubara frequencies. With $\omega^2=p^2+m_f^2$, the sum over the frequencies is
\begin{equation}
    T\sum_{n}\log\left(((2n+1)\pi T)^2+\omega^2\right) = \omega + 2T\log\left(1+e^{-\omega/T}\right) ,
\end{equation}
so that
\begin{equation}
    F_0(m_f) = 8\int\frac{d^3p}{(2\pi)^3}\frac{\omega}{2} + 8T\int\frac{d^3p}{(2\pi)^3}\log\left(1+e^{-\omega/T}\right).
\end{equation}
The first term is the zero temperature one-loop potential, which in $\overline{\rm MS}$ is
\begin{equation}
    \int\frac{d^3p}{(2\pi)^3}\frac{\omega}{2} = \frac{m_f^4}{64\pi^2}\left(\log\frac{m_f^2}{\bar\mu^2}-\frac32\right).
\end{equation}
The second term is the fermionic thermal function of Appendix~\ref{aa.thermalint.FUNChighT}, $T\int\frac{d^3p}{(2\pi)^3}\log\left(1+e^{-\omega/T}\right)=\frac{T^4}{2\pi^2}J_F(m_f^2/T^2)$, with the high temperature expansion Eq.~\eqref{e.JFhighT}. Adding the two terms, the $\log m_f^2$ cancels and
\begin{equation}
    F_0(m_f) = \frac{7\pi^2T^4}{90} - \frac{m_f^2T^2}{6} - \frac{m_f^4}{8\pi^2}L_f, \qquad L_f=\log\frac{\bar\mu^2}{T^2}+\frac32-\log a_f ,
    \label{eq:AppF:F0}
\end{equation}
with $\tfrac32-\log a_f=-1.1351$ for $\log a_f=2.6351$, the $L_f$ of Eq.~\eqref{eq:AppF:If}.

\subsubsection{\texorpdfstring{$F_j(m_f)$}{Fj(mf)} for \texorpdfstring{$j>0$}{j>0}}
The effective potential $V_F=-\tfrac12F_0(m_f)$ depends on $\phi$ through $m_f=y\phi$, so its $j$-th derivative is the sum of the fermion loops with $j$ external scalar legs at zero momentum. The $(j-1)!$ inequivalent orderings of the legs on the loop are equal, so a single fermion loop with $j$ scalar legs is $y^jF_j(m_f)$ with
\begin{equation}
    F_j(m_f) = \frac{-1}{2\,(j-1)!}\frac{d^jF_0(m_f)}{dm_f^{\,j}} .
\end{equation}
In diagrams,
\begin{align}
    \FAPPdiag[valign=c,height=1.2cm]{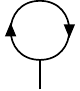} &= y\,F_1(m_f), &
    \FAPPdiag[valign=c,height=1.2cm]{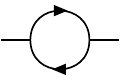} &= y^2F_2(m_f), \\
    \FAPPdiag[valign=c,height=1.4cm]{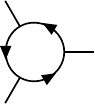} &= y^3F_3(m_f), &
    \FAPPdiag[valign=c,height=1.4cm]{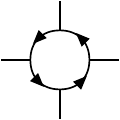} &= y^4F_4(m_f) .
\end{align}
For $j=1$ this is the fermion tadpole, $V_F'=yF_1(m_f)$. Taking the derivatives of the integrand of $F_0$ gives
\begin{align}
    F_1(m_f) &= -4m_fT\SumInt_{\{P\}}\frac{1}{F(P)}, &
    F_2(m_f) &= 4T\SumInt_{\{P\}}\frac{m_f^2-P^2}{F(P)^2}, \\
    F_3(m_f) &= 4T\SumInt_{\{P\}}\frac{3m_fP^2-m_f^3}{F(P)^3}, &
    F_4(m_f) &= 4T\SumInt_{\{P\}}\frac{m_f^4-6m_f^2P^2+P^4}{F(P)^4},
\end{align}
and, from Eq.~\eqref{eq:AppF:F0}, the high temperature expansions of Table~\ref{tab:1vev+fermion:fermion_loop_int}. For example $F_1=-4m_fI_f(m_f)=\frac{m_fT^2}{6}+\frac{L_fm_f^3}{4\pi^2}$ by Eq.~\eqref{eq:AppF:If}.

\subsection{Vacuum sunsets and the tadpoles derived from them} \label{App:Lollipop}
Several tadpoles of the section are obtained by computing a three-loop vacuum diagram and taking its derivative with respect to $\phi$. Attaching the external leg to a scalar propagator is the derivative with respect to $m$ ($dm^2/d\phi=\lambda\phi$), attaching it to a fermion propagator is the derivative with respect to $m_f$ ($dm_f^2/d\phi=2y^2\phi$), and attaching it to a cubic vertex is the derivative of the explicit $(\lambda\phi)^2$. The diagram factors in front of each diagram include its symmetry factor, as in the section.

\subsubsection{Scalar sunset tadpoles} \label{App:scalarSUNSETvac}
The scalar sunset potential is $V_{\rm sunset}=-\frac{1}{12}(\lambda\phi)^2\mathcal{H}_3(m,m,m)$, with $\mathcal{H}_3(m,m,m)=-\frac{T^2}{32\pi^2}\big(\log\frac{m^2}{\bar\mu T}+1.65\big)$ from Eq.~\eqref{eq:H3highT}. The vacuum diagram is
\begin{equation}
    -\frac{1}{12}\,\FAPPdiag[valign=c,width=1.5cm]{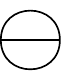} = -\frac{1}{12}(-\lambda\phi)^2\,\mathcal{H}_3(m,m,m) .
\end{equation}
Attaching the external leg to the cubic vertex gives the lollipop, and to a scalar propagator gives the sunset tadpole,
\begin{align}
    -\frac16\,\FAPPdiag[valign=c,height=1cm]{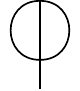}
    &= (\lambda\phi)\,\frac{\lambda T^2}{192\pi^2}\left[\log\frac{m^2}{\bar\mu T}+1.65\right], \label{TADlollipop}\\
    -\frac14\,\FAPPdiag[valign=c,height=1cm]{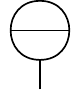}
    &= (\lambda\phi)\,\frac{\lambda^2\phi^2T^2}{384\pi^2m^2}. \label{TADsunsetPROGattach}
\end{align}
Their sum is $\frac{d}{d\phi}\Big[(\lambda\phi)^2\frac{T^2}{384\pi^2}\big\{\log\frac{m^2}{\bar\mu T}+1.65\big\}\Big]$, the sunset term of Eq.~\eqref{eq:1vev+fermion:HPDresult} once the propagators are resummed, $m\to M$ (the diagrams above are the unresummed ones).

\subsubsection{Fermion vacuum sunset and fermion sunset tadpole} \label{App:FermionSunsetTAD}
The fermion vacuum sunset is a fermion loop with a scalar line across it,
\begin{align}
    +\frac12\,\FAPPdiag[valign=c,width=1.5cm]{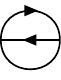} &= \frac12\,y^2 \mathcal{H}^{(2\text{f}S)}(m_f,m), \\
    \mathcal{H}^{(2\text{f}S)} &= T^2\SumInt_{\{P\},\{K\}} \frac{\mathrm{Tr}\left[(m_f-i\slashed{P})(m_f+i\slashed{K})\right]}{F(P)F(K)S(P+K)}
    = 4T^2\SumInt_{\{P\},\{K\}}\frac{m_f^2+P\cdot K}{F(P)F(K)S(P+K)} .
\end{align}
Writing $2P\cdot K=S(P+K)-F(P)-F(K)-m^2+2m_f^2$, the integral reduces to products of one-loop integrals and $\mathcal{H}_{ff}$,
\begin{equation}
    \mathcal{H}^{(2\text{f}S)} = -4I_f(m_f)I_1(m) + 2I_f(m_f)^2 + (8m_f^2-2m^2)\mathcal{H}_{ff}(m_f,m).
\end{equation}
The bare massless integral $\mathcal{H}_{ff}(0,0)$ vanishes in dimensional regularization, so the last term has no $\mathcal{O}(T^2m^2)$ or $\mathcal{O}(T^2m_f^2)$ contribution. The products of one-loop integrals, however, must be multiplied out in $d=3-2\epsilon$ dimensions before renormalization, since the $1/\epsilon$ poles multiply the $\mathcal{O}(\epsilon)$ parts of the $T^2$ terms. Writing $\SumInt_P P^{-2}=\frac{T^2}{12}(1+\epsilon\,a_b)$ and $\SumInt_{\{P\}}P^{-2}=-\frac{T^2}{24}(1+\epsilon\,a_f)$, the bare diagram and the two one-loop counterterm diagrams (the scalar self-energy counterterm in the scalar loop and the fermion self-energy counterterm in the fermion loop) give, for the $T^2$ terms in units of $T^2/16\pi^2$,
\begin{equation}
\begin{array}{lcc}
 & m^2 & m_f^2 \\[2pt]
\text{bare} & -\frac16\big(\frac1\epsilon+L_R+a_f\big) & \frac{1}{2\epsilon}+\frac{L_f}{2}+\frac{a_b}{3}+\frac{a_f}{6} \\[2pt]
\text{scalar counterterm} & +\frac16\big(\frac1\epsilon+a_b\big) & -\frac1\epsilon-a_b \\[2pt]
\text{fermion counterterm} & 0 & \frac{1}{2\epsilon}+\frac{a_f}{2} \\[2pt]
\hline
\text{sum} & -\frac{L_R}{6}+\frac{a_b-a_f}{6} & \frac{L_f}{2}-\frac23(a_b-a_f)
\end{array}
\end{equation}
The poles cancel and only the difference $a_b-a_f=2\log2=\tfrac12(L_f-L_R)$ survives; it is non-zero because the diagram mixes bosonic and fermionic lines. Hence
\begin{equation}
    \mathcal{H}^{(2\text{f}S)} = \frac{5T^4}{288}-\frac{mT^3}{24\pi}
    + T^2\left[\frac{m^2}{192\pi^2}\big(L_f-3L_R\big)
    +\frac{m_f^2}{96\pi^2}\big(L_f+2L_R\big)\right] .
    \label{eq:AppF:H2fS}
\end{equation}

\subsubsection{Scalar-line tadpole and the subtraction tadpole} \label{Subapp:FSsub}
Attaching the external scalar to the scalar propagator, i.e.\ differentiating $V_{\rm FS}=\frac12y^2\mathcal{H}^{(2{\rm f}S)}$ with respect to $m$ only, with $dm^2/d\phi=\lambda\phi$,
\begin{equation}
    \frac12y^2\frac{\partial \mathcal{H}^{(2\text{f}S)}}{\partial\phi}\Big|_{m_f}
    = (\lambda\phi)\left[-\frac{y^2T^3}{96\pi m}+\frac{y^2T^2}{384\pi^2}\big(L_f-3L_R\big)\right] = +\frac12\,\SFdiag[valign=c,scale=1]{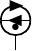} +\frac12\,\SFdiag[valign=c,scale=1]{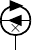} \ .
\end{equation}
The first term is the zero mode diagram and the second is the non-zero mode diagram of Secs.~\ref{sss:1vev+fermion:Comp:Zero} and \ref{sss:1vev+fermion:Comp:NonZero}. The gap equation contains the fermion loop at zero external momentum, $y^2F_2(m_f)$, and generates the daisy tadpole with one such insertion. This is the subtraction tadpole of Eq.~\eqref{eq:1vev+fermion:VFS}; with $\partial I_1/\partial m^2=-\frac{T}{8\pi m}-\frac{L_R}{16\pi^2}$ and the leading term $F_2\simeq T^2/6$,
\begin{equation}
    V'_{\rm sub}=\frac{\lambda\phi}{2}\,y^2F_2(m_f)\,\frac{\partial I_1}{\partial m^2}
    =(\lambda\phi)\left[-\frac{y^2T^3}{96\pi m}-\frac{y^2T^2L_R}{192\pi^2}\right]+\dots \ .
\end{equation}
The zero mode terms cancel in the difference: for a soft scalar line the hard fermion loop can be taken at zero momentum. For the hard scalar modes it cannot, and the remainder is
\begin{equation}
    \frac12y^2\frac{\partial \mathcal{H}^{(2\text{f}S)}}{\partial\phi}\Big|_{m_f}-V'_{\rm sub} = (\lambda\phi)\,\frac{y^2T^2}{384\pi^2}\big(L_f-L_R\big) = (\lambda\phi)\,\frac{y^2T^2\log2}{96\pi^2} \ .
    \label{eq:AppF:VFSremainder}
\end{equation}

\subsubsection{Reverse fermion sunset tadpole} \label{Subapp:RevFerSunTAD}
The reverse fermion sunset (RFS) tadpole is obtained from the same vacuum diagram by attaching the external scalar to a fermion propagator, i.e.\ by differentiating with respect to $m_f$ only. With $dm_f^2/d\phi=2y^2\phi$ and the $m_f^2$ term of Eq.~\eqref{eq:AppF:H2fS},
\begin{equation}
    +1\,\TADdiag[valign=c,height=1cm]{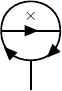}
    = \frac12y^2\frac{dm_f^2}{d\phi}\,\frac{\partial \mathcal{H}^{(2\text{f}S)}}{\partial m_f^2}
    = y^3\,\frac{T^2m_f}{96\pi^2}\big(L_f+2L_R\big)  = (\lambda\phi)\,\frac{y^4T^2}{96\pi^2\lambda}\big(L_f+2L_R\big) .
    \label{eq:RevFerSunTADres}
\end{equation}
For comparison, the \textit{naive} factorized result $y^3I_1(m)F_3(m_f)$ of the section is $y^3\frac{T^2m_f}{16\pi^2}L_f$ at leading order in $T$, which differs from the true result both in the coefficient and in the logarithm. The sum of Eqs.~\eqref{eq:AppF:VFSremainder} and~\eqref{eq:RevFerSunTADres} is $\big[\tfrac{d}{d\phi}V_{\rm FS}\big]-V'_{\rm sub}$, the second line of Eq.~\eqref{eq:1vev+fermion:HPDresult}.
\subsubsection{Double fermion vacuum sunset} \label{App:doubleFermionSUN}

To show that the naive result reproduces the true one, we compute the double fermion sunset: a scalar loop with two fermion bubble insertions (two fermion loops and two scalar propagators),
\begin{align}
    -\frac14\,\FAPPdiag[valign=c,width=1.8cm]{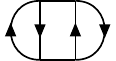} &= -\frac14\,y^4\,V^{(\text{F}^2)}_{\rm sunset}, \\
    V^{(\text{F}^2)}_{\rm sunset} &= 16T^3\SumInt_{\{P\},\{Q\},K}\frac{\big(m_f^2-P\cdot(P+K)\big)\big(m_f^2-Q\cdot(Q+K)\big)}{F(P)F(P+K)F(Q)F(Q+K)S(K)^2} .
\end{align}
Writing the numerators with $2P\cdot(P+K)=F(P)+F(P+K)-S(K)-2m_f^2+m^2$ and shifting the momenta, this is
\begin{equation}
\begin{aligned}
    V^{(\text{F}^2)}_{\rm sunset} = 16T^3\SumInt_{\{P\},\{Q\},K}\Bigg[ &\quad\frac{1}{F(P)F(Q)S(K)^2}-\frac{1}{F(P)F(P+K)F(Q)S(K)} \\
    &+\frac{m^2-4m_f^2}{F(P)F(P+K)F(Q)S(K)^2} \\
    &+\frac{1/4}{F(P)F(P+K)F(Q)F(Q+K)} \\
    &+\frac{2m_f^2-m^2/2}{F(P)F(P+K)F(Q)F(Q+K)S(K)} \\
    &+\frac{(2m_f^2-m^2/2)^2}{F(P)F(P+K)F(Q)F(Q+K)S(K)^2}\Bigg].
\end{aligned}
\end{equation}
In terms of known integrals and their mass derivatives,
\begin{multline}
    \frac{1}{16}V^{(\text{F}^2)}_{\rm sunset} = -I_f^2\frac{dI_1}{dm^2} - I_f\mathcal{H}_{ff} - (m^2-4m_f^2)I_f\frac{d\mathcal{H}_{ff}}{dm^2}
    + \frac14\mathcal{G}_{4f} \\ + (2m_f^2-m^2/2)\,\mathcal{G}_{4f+S} - (2m_f^2-m^2/2)^2\frac{d\mathcal{G}_{4f+S}}{dm^2},
\end{multline}
with the two new integrals $\mathcal{G}_{4f}=T^3\SumInt_{\{P\},\{Q\},K}\frac{1}{F(P)F(P+K)F(Q)F(Q+K)}$ and $\mathcal{G}_{4f+S}$ the same with an extra $1/S(K)$.
We order the terms by their contribution to the tadpole. The external leg is attached to a scalar propagator through $\partial_\phi=\lambda\phi\,\partial_{m^2}$, so a term $X$ of $y^4V^{(\text{F}^2)}_{\rm sunset}$ gives a tadpole $\sim(\lambda\phi)X/m^2$, i.e.\ of order $X/(m^2T^2)$ relative to the leading scalar tadpole $(\lambda\phi)T^2$. With $m/T=\beta/\alpha_\lambda$, $y^4=\alpha_y^2\,m^4/T^4$ and $m_f^2$ counted as $m^2$, the terms are:
\begin{itemize}
    \item The first term, with $I_f^2=T^4/576$ and $-dI_1/dm^2=T/(8\pi m)$, gives $X\sim y^4T^5/m$, which is $\alpha_y^2\,(m/T)=\mathcal{O}(\alpha_\lambda^{-1}\alpha_y^2\beta^1)$. It is the leading term and is kept.
    \item The second and third terms are $\mathcal{O}(mT^3)$, so $X\sim y^4mT^3$, which is $\alpha_y^2\,(m/T)^3=\mathcal{O}(\alpha_\lambda^{-3}\alpha_y^2\beta^3)$, two powers of $\beta$ higher.
    \item $\mathcal{G}_{4f}$ has no scalar propagator and does not depend on $m$, so it gives no tadpole through a scalar line. $\mathcal{G}_{4f+S}$ is $\mathcal{O}(T^2)$, so the fifth term has $X\sim y^4m^2T^2$, which is $\alpha_y^2\,(m/T)^4=\mathcal{O}(\alpha_\lambda^{-4}\alpha_y^2\beta^4)$. The last term is suppressed by at least one more power of $m/T$, because $d\mathcal{G}_{4f+S}/dm^2$ has no $T^2/m^2$ enhancement and starts at $T/m$.
\end{itemize}
Only the first term is therefore needed to $\mathcal{O}(\beta^2)$, and all the others are neglected. At leading order,
\begin{equation}
    -\frac14y^4V^{(\text{F}^2)}_{\rm sunset} = -\frac{y^4T^5}{1152\pi m} .
\end{equation}
The leading tadpole is obtained by differentiating with respect to $\phi$ through the scalar mass, $\partial_\phi=\lambda\phi\,\partial_{m^2}$ (the external leg can be attached to either scalar propagator, which the derivative includes, and the weight $-\frac12$ of the tadpole diagram is its own symmetry factor):
\begin{equation}
    -\frac12\,\SFdiag[valign=c,scale=1]{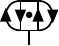}
    = -\frac{y^4T^5}{1152\pi}\frac{d\,m^{-1}}{dm^2}\frac{dm^2}{d\phi}
    = (\lambda\phi)\,\frac{y^4T^5}{2304\pi m^3} . 
    \label{eq:AppF:DFtad}
\end{equation}

\subsubsection{Mixed fermion and scalar vacuum sunset} \label{App:MixedSunset}

The Yukawa correction to the scalar propagator inside the scalar sunset gives the mixed vacuum sunset
\begin{align}
    +\frac14\,\FAPPdiag[valign=c,width=1.8cm]{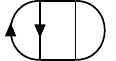} &= \frac14\,y^2(\lambda\phi)^2\mathcal{H}^{(\text{FS})}, \\
    \mathcal{H}^{(\text{FS})} &= T^3\SumInt_{\{P\},Q,K}\frac{4\big(m_f^2-P\cdot(P+K)\big)}{F(P)F(P+K)S(Q)S(Q+K)S(K)^2} ,
\end{align}
and, using the same reduction of the numerator as above,
\begin{equation}
\begin{aligned}
    \mathcal{H}^{(\text{FS})} = T^3\SumInt_{\{P\},Q,K}\Bigg[&-\frac{4}{F(P)S(Q)S(Q+K)S(K)^2}
    +\frac{2}{F(P)F(P+K)S(Q)S(Q+K)S(K)} \\
    &+\frac{8m_f^2-2m^2}{F(P)F(P+K)S(Q)S(Q+K)S(K)^2}\Bigg].
\end{aligned}
    \label{eq:AppF:HFS}
\end{equation}

The first term is the leading one. It factorises exactly into a fermionic one-loop integral and the four-propagator sunset $\mathcal{H}_4$ of Eq.~\eqref{eq:H4}, with $m_1=m_2=m_3=m_4=m$,
\begin{equation}
    \mathcal{H}^{(\text{FS})} \simeq -4\,I_f(m_f)\,\mathcal{H}_4(m,m,m,m) .
\end{equation}
From Eq.~\eqref{eq:H4highT}, $\mathcal{H}_4(m,m,m,m)=\frac{T^2}{96\pi^2m^2}$, and with $I_f=-T^2/24$,
\begin{equation}
    \mathcal{H}^{(\text{FS})} = \frac{T^4}{576\pi^2m^2} .
\end{equation}
The other two terms of Eq.~\eqref{eq:AppF:HFS} contain the fermion bubble $B_f(K)=T\SumInt_{\{P\}}\frac{1}{F(P)F(P+K)}$ inside the scalar sunset. The fermion loop has only non-zero modes, so $B_f(K)$ is $\mathcal{O}(1)$ (a logarithm) with no $T/m$ enhancement. The second term is then $\sim T^2$, like an $\mathcal{H}_3$ integral, and the third is $\sim m^2\,\mathcal{H}_4\sim T^2$, to be compared with $T^4/m^2$ for the first term. They are suppressed by $m^2/T^2=\beta^2/\alpha_\lambda^2$, so their tadpoles are $\mathcal{O}(\beta^4)$, beyond the $\mathcal{O}(\beta^2)$ accuracy, and are neglected.
The tadpoles follow by differentiating the vacuum diagram $\frac14y^2(\lambda\phi)^2\mathcal{H}^{(\text{FS})}$. Attaching the external leg to a scalar propagator (the mass derivative, $dm^2/d\phi=\lambda\phi$) gives the sunset tadpole with a fermion loop, and attaching it to the cubic vertex ($d(\lambda\phi)^2/d\phi=2\lambda(\lambda\phi)$) gives the lollipop,
\begin{align}
    +\frac12\left(\SFdiag[valign=c,scale=1]{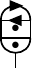}+\SFdiag[valign=c,scale=1]{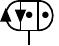}\right)
    &= \frac14y^2(\lambda\phi)^2\frac{\partial \mathcal{H}^{(\text{FS})}}{\partial\phi}\Big|_{\rm mass}
    = -(\lambda\phi)^3\,\frac{y^2T^4}{2304\pi^2m^4}, \\
    +\frac12\,\SFdiag[valign=c,scale=1]{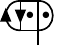}
    &= \frac14y^2\,\frac{d(\lambda\phi)^2}{d\phi}\,\mathcal{H}^{(\text{FS})}
    = (\lambda\phi)\,\lambda\,\frac{y^2T^4}{1152\pi^2m^2} .
\end{align}
These are the results quoted in Eqs.~\eqref{eq:1vev+fermion:SUN} and \eqref{eq:1vev+fermion:LOL}.

\section{Path independence of the two-field HPD potential} \label{ss:2vevs:PathIndep}

While this work was in preparation, the path independence of HPD with mixing scalars, and its relation to the two-loop CJT functional evaluated at the Hartree propagator, was recently shown in Ref.~\cite{Li:2026fuy}. 
Here we give our own independent and self-contained proof using only  the HPD gap equation and tadpoles of Sec.~\ref{s:2vev}.

In Section \ref{s:2vev}, we defined the HPD potential as the line integral over the resummed gradient of potential and adding the sunset potential. The line integral of a gradient is path independent. We show here that this remains true for the resummed HPD tadpoles.

Before resummation the tadpoles are the derivatives of the one-loop potential $V_1$, so they are trivially curl-free. In HPD, we take the derivative first at fixed masses and angle, and the tree-level quantities are then replaced by the thermal ones, $(m_a,\theta)\to(\overline M_a,\Theta_T)$. $(\overline M_a,\Theta_T)$ are themselves field dependent through the gap equations. The derivatives $\partial_j(dV_1/d\phi_i)$ then contain terms from $\partial_j\overline M_a$ and $\partial_j\Theta_T$ that are not manifestly symmetric in $(i,j)$, and it is not obvious that the resummed tadpole is still a gradient.

In this appendix, we shows that the HPD tadpole is the gradient of a function $\Psi$ in the condition that the same thermal angle $\Theta_T$ is used in the gap equation and in the tadpoles. The line integral is therefore path independent, and it can even be replaced by $\Psi$ itself.

\paragraph{Matrix form of the gap equation and of the tadpoles.}
The thermal mass matrix $\mathcal M_T^2$, with entries $M^2_{ij}$ from Eq.~\eqref{eq:2vev:thermal_Mij}, has eigenvalues $\overline M_a^2$ and eigenvectors $v_a=v_a(\Theta_T)$ (i.e.\ $\mathcal M_T^2=\sum_a\overline M_a^2\,v_av_a^T$). We define the matrix
\begin{equation}
    G\equiv I_1(\mathcal M_T^2)=\sum_{a=\pm}I_1(\overline M_a)\,v_av_a^T ,
\end{equation}
where $I_1$ of a symmetric matrix acts on its eigenvalues. The second term of the gap equation $M^2_{ij}$ of Eq.~\eqref{eq:2vev:GAP} can be written as
\begin{equation}
    \sum_{a=\pm}\lambda_{ij,aa}\,I_1(\overline M_a)=\lambda_{ijkl}\sum_{a=\pm} I_1(\overline M_a)\,v_a^kv_a^l=\lambda_{ijkl}G_{kl} ,
\end{equation}
with $\lambda_{ijkl}=\partial_i\partial_j\partial_k\partial_l V_{\rm tree}$ and $i,j,k,l\in\{1,2\}$. The three gap equations of Eq.~\eqref{eq:2vev:GAP} with $(m_a,\theta)\to(\overline M_a,\Theta_T)$ are then the single matrix equation
\begin{equation}
    \mathcal M_T^2=\mathcal M^2+\tfrac12\,\lambda\cdot G ,\qquad (\lambda\cdot G)_{ij}\equiv\lambda_{ijkl}G_{kl} .
    \label{eq:2vev:GAPmatrix}
\end{equation}
With $\partial_i m_a^2=v_a^T(\partial_i\mathcal M^2)v_a$, the tadpoles are
\begin{align}
    \frac{dV^{\text{HPD}}_1}{d\phi_i}&=\frac12\sum_{a=\pm}I_1(\overline M_a)\,\partial_i m_a^2 \nonumber\\
    &=\frac12\sum_{a=\pm}I_1(\overline M_a)\,v_a^T(\partial_i\mathcal M^2)\,v_a \nonumber\\
    &=\frac12\sum_{a=\pm}I_1(\overline M_a)\,\mathrm{Tr}\Big[(\partial_i\mathcal M^2)\,v_a v_a^T \Big] \nonumber\\
    &=\frac12\,\mathrm{Tr}\big[(\partial_i\mathcal M^2)\,G\big] ,
    \label{eq:2vev:TADtrace}
\end{align}
where the third line uses $v_a^TAv_a=\mathrm{Tr}[A\,v_av_a^T]$ for any matrix $A$, and the last line uses the definition of $G$. Here $\partial_i\mathcal M^2$ is the matrix of tree-level cubic couplings, $(\partial_i\mathcal M^2)_{kl}=\partial_i\partial_k\partial_lV_{\rm tree}$.

Now that the HPD tadpoles are defined in Eq.~\eqref{eq:2vev:TADtrace}, we show that they are the gradient of the function:
\begin{equation}
    \Psi(\phi_1,\phi_2)=-\frac12\,\mathrm{Tr}\,I_0(\mathcal M_T^2)-\frac18\,\lambda_{ijkl}\,G_{ij}\,G_{kl} ,
    \label{eq:2vev:Psi}
\end{equation}

 As for $G$, $I_0$ acts on the eigenvalues of $\mathcal M_T^2$, $I_0(\mathcal M_T^2)=\sum_aI_0(\overline M_a)\,v_av_a^T$, so that $\mathrm{Tr}\,I_0(\mathcal M_T^2)=\sum_aI_0(\overline M_a)$ is the one-loop potential with the thermal masses.

Using that for a symmetric matrix $A$ and any function $f$ acting on its eigenvalues, $\partial\,\mathrm{Tr}f(A)=\mathrm{Tr}[f'(A)\,\partial A]$. The first term can be written as: 
\begin{equation}
    \partial_i\Big[-\frac12\,\mathrm{Tr}\,I_0(\mathcal M_T^2)\Big]
    =-\frac12\,\mathrm{Tr}\big[I'_0(\mathcal M_T^2) (\partial_i M_T^2)\big] =\frac12\,\mathrm{Tr}\big[(\partial_i\mathcal M_T^2)\,G\big] \ ,
\end{equation}
where the last equality uses $I_1(\mathcal M_T^2)=- I'_0(\mathcal M_T^2)$ (Appendix~\ref{aa.thermalint.ScalarSingleInt}) and $I_1(\mathcal M_T^2)=G$,

The gap equation~\eqref{eq:2vev:GAPmatrix} gives $\partial_i\mathcal M_T^2=\partial_i\mathcal M^2+\frac12\,\lambda\cdot\partial_iG$, because $\lambda_{ijkl}$ does not depend on the fields. Therefore
\begin{equation}
    \partial_i\Big[-\frac12\,\mathrm{Tr}\,I_0(\mathcal M_T^2)\Big]
    =\frac12\,\mathrm{Tr}\big[(\partial_i\mathcal M^2)\,G\big]+\frac14\,G_{mn}\,\lambda_{mnkl}\,\partial_iG_{kl} .
\end{equation}
For the second term of $\Psi$,
\begin{equation}
    \partial_i\Big[-\frac18\,\lambda_{mnkl}\,G_{mn}\,G_{kl}\Big]
    =-\frac18\,\lambda_{mnkl}\big(\partial_iG_{mn}\,G_{kl}+G_{mn}\,\partial_iG_{kl}\big)
    =-\frac14\,\lambda_{mnkl}\,G_{mn}\,\partial_iG_{kl} ,
\end{equation}
where the last step uses $\lambda_{mnkl}=\lambda_{klmn}$. The two $\partial_iG$ terms cancel, which leaves:
\begin{equation}
\partial_i\Psi=\frac12\mathrm{Tr}[(\partial_i\mathcal M^2)\,G]=\frac{dV^{\rm HPD}_1}{d\phi_i}
\end{equation}
proving that the HPD tadpole is the gradient of a function $\Psi$. $\Psi$ is the daisy part of the effective potential: its gradient is the gap-equation-resummed one-loop tadpole, and the sunset tadpoles are added separately. The first term, $-\frac12\,\mathrm{Tr}\,I_0(\mathcal M_T^2)$, is the resummed one-loop potential. The second term, $-\frac18\,\lambda_{ijkl}\,G_{ij}\,G_{kl}$, cancels the double counting that appears when the thermal masses are inserted directly into the one-loop potential, as in full dressing. Equivalently, $\Psi$ is the Hartree potential as defined in \cite{Li:2026fuy}.

The proof does not use the high-temperature expansion, so it holds at any temperature. It requires that the quartic couplings $\lambda_{ijkl}$ be field independent, which is the case for the renormalizable potential of Sec.~\ref{s:2vev}. It also requires the same thermal angle $\Theta_T$ in the couplings $\lambda_{ij,aa}$ of the gap equation and in the tadpoles. This shows that the HPD potential of Eq.~\eqref{eq:2vevs:HPD_tadINT_2fields} is path independent.

\section{Abelian Higgs: gauge-boson sunsets} \label{App:AH}

This appendix collects the technical material of Sec.~\ref{s:AH} for the gauge-boson sunsets: the sunset integrals (Sec.~\ref{ss:AH:PCAsun_integrals}), the contractions of the gauge-boson projectors (Sec.~\ref{ss:App:AH:proj}) and the proofs that the $\beta^2$ approximations of Sec.~\ref{ss:AH:beta2} are accurate (Secs.~\ref{ss:App:AH:proofPCA} and \ref{ss:App:AH:proofPAA}).

\subsection{Integrals for $\phi\chi A$-sunset} \label{ss:AH:PCAsun_integrals}

The other integrals are defined as (Ref.~\cite{Martin:2018emo}),
\begin{align}
\mathcal{H}^{(3)}_{\phi\chi A}(m_\phi,m_\chi,m_A)
&= \int_{K,P}\Delta_\phi(P)\,\Delta_\chi(P+K)\,\Delta_A(K)\left(P^2-\frac{(P\cdot K)^2}{K^2}\right)\nonumber\\
&= R_{P^2}(m_\phi,m_\chi,m_A) + \frac{1}{m_A^2}\Big[R_{(P\cdot Q)^2}(m_\phi,m_A,m_\chi) - R_{(P\cdot Q)^2}(m_\phi,0,m_\chi)\Big] \nonumber\\
&\quad - \frac{1}{32 \pi^2}\left(m_\phi^2 + m_\chi^2 - \frac13 m_A^2 \right) I_1(m_A) \ ,
\end{align}
where $\Delta_i(P)=(P^2+m_i^2)^{-1}$. For $m_T\neq m_L$ the integrals $N_{00}$, $W$ and $F$ are understood as their $\overline{\rm MS}$ finite parts, defined by minimal subtraction. After the one-loop subdivergences are removed, a pole proportional to $m_L^2-m_T^2$ remains in each of them, so they are not defined without this prescription. The pole is absent at tree level, where $m_T=m_L$, and arises only because different resummed masses are used for the two polarizations; its effect on the tadpole is beyond $\mathcal{O}(\beta^2)$. The first two terms follow exactly from the integrand and the last term is the $\overline{\rm MS}$ remnant of the counterterm in
Ref.~\cite{Martin:2018emo}.

Using Ref.~\cite{Martin:2018emo},
\begin{equation}
\begin{aligned}
R_{P^2}(x,y,z) &= \int_{P,Q}\Delta_x(P)\,\Delta_y(Q)\,\Delta_z(P+Q)\,P^2 \\
&= I_1(y)\,I_1(z) - x^2\, \mathcal{H}_3(x,y,z)\,.
\end{aligned}
\end{equation}
Note: $R_{P^2}$ is symmetric between $y$ and $z$, and $x,y,z$ are masses (not $m^2$) (Ref.~\cite{Martin:2018emo}).
\begin{equation}
\begin{aligned}
R_{(P\cdot Q)^2}(x,y,z) &= \int_{P,Q}\Delta_x(P)\,\Delta_y(Q)\,\Delta_z(P+Q)\,(P\cdot Q)^2 \\
&= \frac{(x^2+y^2-z^2)^2}{4}\,\mathcal{H}_3(x,y,z) + \frac{x^2+y^2-z^2}{4}\,I_1(x)\,I_1(y) \\
&\quad+ \frac{z^2-3x^2-y^2}{4}\,I_1(x)\,I_1(z) + \frac{z^2-x^2-3y^2}{4}\,I_1(y)\,I_1(z)\,.
\end{aligned}
\end{equation}
This is symmetric between $x$ and $y$. Finally,
\begin{align}
N_{00}(x,y,z) &= \int_{K,P}\Delta_x(P)\,\Delta_y(K)\,\Delta_z(P+K)\;p_0^2\,,\\
W(x,y,z) &= \int_{K,P}\Delta_x(P)\,\Delta_y(K)\,\Delta_z(P+K)\;\frac{(\mathbf{p}\cdot\mathbf{k})^2}{\mathbf{k}^2}\,.
\end{align}

\subsection{Integrals for $\phi A A$-sunset}
\label{s.phiAAsunsetintegrals}
The $\phi A A$-sunset potential is
\begin{equation}
V_{\phi AA} = -\frac14 (2g_A^2\phi)^2\, \bar{\mathcal{H}}^{(3)}_{\phi AA}\,,
\end{equation}
with (Ref.~\cite{Martin:2018emo})
\begin{equation}
\begin{aligned}
\bar{\mathcal{H}}^{(3)}_{\phi AA}(m_\phi,m_T,m_L)
&= \mathcal{H}^{(3)}_{\phi AA}(m_\phi,m_T,m_T)
+\Big\{\mathcal{H}_3(m_\phi,m_L,m_L)-\mathcal{H}_3(m_\phi,m_T,m_T)\Big\} \\
&\quad+F(m_\phi,m_T,m_L)\,, \label{eq:barH(3)PAA}
\end{aligned}
\end{equation}
\begin{equation}
\begin{aligned}
\mathcal{H}^{(3)}_{\phi AA}(m_\phi,m_{A1},m_{A2})
&= 2\,\mathcal{H}_3(m_\phi,m_{A1},m_{A2}) \\
&\quad+\frac{1}{m_{A1}^2m_{A2}^2}\Big\{R_{(p\cdot q)^2}(m_{A1},m_{A2},m_\phi)+R_{(p\cdot q)^2}(0,0,m_\phi) \\
&\quad\qquad - \,R_{(p\cdot q)^2}(m_{A1},0,m_\phi) - \,R_{(p\cdot q)^2}(0,m_{A2},m_\phi)\Big\} \\ 
&\quad-\frac{1}{32 \pi ^2} (I_1(m_{A1})+I_1(m_{A2})+4 I_1(m_\phi)) \\
&\quad+ \frac{1}{\left(16 \pi ^2\right)^2}\left(m_{A1}^2+m_{A2}^2+m_\phi^2\right) \, ,
\end{aligned}
\end{equation}
\begin{equation}
F(m_\phi,m_T,m_L) = \int_{K,P}\Delta_\phi(P+K)\sum_{i=T,L}\sum_{j=T,L}\Delta_i(K)\,\Delta_j(P)\,C_{ij}(K,P)\,, \label{eq:F(PTL)}
\end{equation}
with
\begin{align}
C_{TT} &= c_s^2 - \frac{(P\cdot K)^2}{P^2K^2}\,,\\
C_{TL} &= \frac{p_0^2}{P^2}\,\big(1-c_s^2\big)\,,\\
C_{LT} &= \frac{k_0^2}{K^2}\,\big(1-c_s^2\big)\,,\\
C_{LL} &= \frac{\big[\mathbf{k}^2\mathbf{p}^2 + k_0p_0\,(\mathbf{k}\cdot\mathbf{p})\big]^2}{K^2P^2\,\mathbf{k}^2\mathbf{p}^2} - 1\,,
\end{align}
where $c_s^2 = \dfrac{(\mathbf{k}\cdot\mathbf{p})^2}{\mathbf{k}^2\mathbf{p}^2}$, and
\begin{equation}
\sum_{i,j}C_{ij} = 0\,.
\end{equation}
This means $\bar{\mathcal{H}}^{(3)}_{\phi AA}=\mathcal{H}^{(3)}_{\phi AA}$ at $T=0$ (where $m_T=m_L=m_A$ and $F=0$). For $m_T\neq m_L$, $F$ denotes the $\overline{\rm MS}$ finite part, defined by minimal subtraction (Appendix~\ref{ss:AH:PCAsun_integrals}).

\subsection{Projectors and contractions for the $\phi\chi A$ sunset} \label{ss:App:AH:proj}

Section~\ref{s:AH} gives the three-dimensional projectors $P_T$ and $P_L$ of the gauge boson in the heat bath frame. This appendix collects the identities that turn the $\phi\chi A$ sunset into the integrands $B_T(K)$ and $B_L(K)$ and into the numerator $N_L(P,K)$ of Eq.~\eqref{eq:b3_NL}.

Let $K=(k_0,\mathbf k)$ be the momentum of the gauge boson, $P=(p_0,\mathbf p)$ the momentum of the scalar line, and $d$ the spacetime dimension. The four-dimensional projectors of the general-$\xi$ propagator (Eq.~\ref{eq:DA_genXI}) are
\begin{equation}
P_\perp^{\mu\nu}=\delta^{\mu\nu}-\frac{K^\mu K^\nu}{K^2}, \qquad P_\parallel^{\mu\nu}=\frac{K^\mu K^\nu}{K^2},
\qquad
D_A^{\mu\nu}=\frac{P_\perp^{\mu\nu}}{K^2+m_A^2}+\frac{\xi\,P_\parallel^{\mu\nu}}{K^2+\xi m_A^2},
\end{equation}
where the second term vanishes in Landau gauge. We call them $P_\perp$ and $P_\parallel$ so that $P_T$ and $P_L$ always refer to the three-dimensional projectors of Sec.~\ref{ss:AH:Def}. In the heat bath frame the four-dimensional transverse projector splits as $P_\perp=P_T+P_L$, which is what separates $m_T$ from $m_L$. The projectors satisfy
\begin{gather}
P_TP_L=0,\qquad K_\mu P_T^{\mu\nu}=K_\mu P_L^{\mu\nu}=0,\\
\mathrm{tr}\,P_T=d-2,\quad \mathrm{tr}\,P_L=1,\quad \mathrm{tr}\,P_\perp=d-1,\quad \mathrm{tr}\,P_\parallel=1 .
\end{gather}
The contractions with the scalar momentum in the $\phi\chi A$ sunset are
\begin{align}
P_\mu P_\nu\,P_T^{\mu\nu}(K) &= \mathbf p^2-\frac{(\mathbf p\cdot\mathbf k)^2}{\mathbf k^2}, \\
P_\mu P_\nu\,P_L^{\mu\nu}(K) &= P_\mu P_\nu P_\perp^{\mu\nu}-P_\mu P_\nu P_T^{\mu\nu} \nonumber\\
&= P^2-\frac{(P\cdot K)^2}{K^2}-\mathbf p^2+\frac{(\mathbf p\cdot\mathbf k)^2}{\mathbf k^2}
=\frac{\big(\mathbf k^2p_0-k_0\,\mathbf k\cdot\mathbf p\big)^2}{\mathbf k^2K^2},
\end{align}
where the last equality follows by putting everything over the common denominator $\mathbf k^2K^2$. They are the numerators of $B_T(K)$ and $B_L(K)$ in Sec.~\ref{s:AH}, and the second one is also $N_L(P,K)$.

\subsection{Proof of accuracy: $\phi\chi A$-sunset and its subtraction tadpole} \label{ss:App:AH:proofPCA}

The $\beta^2$ approximation of the 
$\phi\chi A$-sunset is
\begin{equation}
V^{\beta^2}_{\phi\chi A}(m_\phi,m_\chi,m_T,m_L) = -\frac{1}{2}\,(2g_A)^2\; \bar{\mathcal{H}}^{(3),\beta^2}_{\phi\chi A}(m_\phi,m_\chi,m_T) \ , \label{eq:Vsun_PCA_beta2}
\end{equation}
where the approximation of Eq.~\eqref{eq:barH3PCA_full} is
\begin{equation}
    \bar{\mathcal{H}}^{(3),\beta^2}_{\phi\chi A} = \mathcal{H}^{(3)}_{\phi\chi A}(m_\phi,m_\chi,m_T)\,, \label{eq:barH3PCA_beta2}
\end{equation}

To cancel the no-momentum-exchanged part of $\mathcal{H}^{(3),\beta^2}_{\phi\chi A}$, we also need to modify $V'_\text{sub}$:

\begin{equation}
V'^{\beta^2}_{\rm sub} = -\frac12 (2g_A^2\phi)\Big[\,2\,I_{2,T}(M_T,M_T)\big(-4g_A^2 R_{ii}(M_\phi,M_\chi)\big)
+ I_2(M_T,M_T)\big(-4g_A^2 R_{00}(M_\phi,M_\chi)\big)\Big]\,. \label{eq:V'sub_beta2}
\end{equation}

The $\phi \chi A$-tadpole has three contributions (attaching external $\phi$ to each propagators):
\begin{align}
\begin{array}{ccccccc}
    V'_{\phi\chi A}
    & = &
    \AHdiag[valign=c,scale=1]{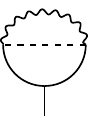}
    & + &
    \AHdiag[valign=c,scale=1]{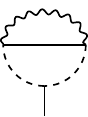}
    & + &
    \AHdiag[valign=c,scale=1]{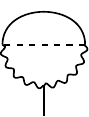}
    \\[2pt]
    & = &
    \mathcal{D}_\phi V_{\phi\chi A} &+& \mathcal{D}_\chi V_{\phi\chi A} &+& \mathcal{D}_A V_{\phi\chi A} 
\end{array}
\label{eq:AH:TADPCA_diagrams}
\end{align}
where $\mathcal{D}_{i}$ is $\phi$-derivative attached to $i$ field.

The proof that this $\beta^2$ approximation is correct proceed as follow. The relevant quantity for our HPD procedure is $(V'_{\phi\chi A}- V'_{sub})$. Because the subtraction tadpole only affect $\mathcal{D}_A V_{\phi\chi A}$, we can split in three proofs:
\begin{align}
    (\mathcal{D}_A  V_{\phi\chi A}- V'_{sub}) - (\mathcal{D}_A V_{\phi\chi A}^{\beta^2} - V'^{\beta^2}_{sub}) &\overset{?}{\sim} \mathcal{O}(\beta^3) \label{eq:Proof1} \tag{P1}\\
    (\mathcal{D}_\phi V_{\phi\chi A}) - (\mathcal{D}_\phi V_{\phi\chi A}^{\beta^2}) &\overset{?}{\sim} \mathcal{O}(\beta^3) \label{eq:Proof2} \tag{P2}\\
    (\mathcal{D}_\chi V_{\phi\chi A}) - (\mathcal{D}_\chi V_{\phi\chi A}^{\beta^2}) &\overset{?}{\sim} \mathcal{O}(\beta^3) \ . \label{eq:Proof3} \tag{P3}
\end{align}
where the full expression is defined from Eqs.~(\ref{eq:Vsun_PCA_full}, \ref{eq:barH3PCA_full}, \ref{eq:V'sub}) and the approximation is defined from Eqs.~(\ref{eq:Vsun_PCA_beta2}, \ref{eq:barH3PCA_beta2}, \ref{eq:V'sub_beta2}). 

\paragraph{Proof of \eqref{eq:Proof1}:}
We start with the proof~\eqref{eq:Proof1}. Throughout, we will us $\int_K$ to indicate sum-integral $T\sum_n \int d^3k/(2\pi)^3$, with $K=(k_0,\mathbf{k})$, with $k_0= 2\pi nT$ and $k = |\mathbf{k}|$.
We begin by subtracting two sunset expressions:
\begin{equation}
\begin{aligned}
\bar{\mathcal{H}}^{(3)}_{\phi\chi A}-\bar{\mathcal{H}}^{(3),\beta^2}_{\phi\chi A}
&=\frac{1}{m_L^2}\Big[R_{(P\cdot Q)^2}(m_\phi,m_L,m_\chi)-R_{(P\cdot Q)^2}(m_\phi,0,m_\chi)\Big]\\
&-\frac{1}{m_T^2}\Big[R_{(P\cdot Q)^2}(m_\phi,m_T,m_\chi)-R_{(P\cdot Q)^2}(m_\phi,0,m_\chi)\Big]\\
&+N_{00}(m_\phi,m_L,m_\chi)-N_{00}(m_\phi,m_T,m_\chi)\\
&+W(m_\phi,m_L,m_\chi)-W(m_\phi,m_T,m_\chi).
\end{aligned}
\label{eq:sundiff}
\end{equation}

We will now proceed to write each line as an integral over gauge momentum $K$ and scalar momentum $P$, using the definitions of $R_{(P\cdot Q)}$, $N_{00}$ and $W$. First two lines become:
\begin{gather}
    \frac{1}{m^2}\Big[R_{(P\cdot Q)^2}(m_\phi,m,m_\chi)-R_{(P\cdot Q)^2}(m_\phi,0,m_\chi)\Big]
=\int_{K,P}\Delta_\phi(P)\Delta_\chi(P+K)\,(P\cdot K)^2\;\frac{1}{m^2}\Big[\Delta_m(K)-\frac{1}{K^2}\Big]\\
\implies
\text{lines 1 and 2}=-\int_{K,P}\Delta_\phi(P)\Delta_\chi(P+K)\,\big[\Delta_L(K)-\Delta_T(K)\big]\,\frac{(P\cdot K)^2}{K^2}.
\end{gather}
For line 3 and 4, directly from the definitions,
\begin{equation}
\text{lines 3 and 4}=\int_{K,P}\Delta_\phi(P)\Delta_\chi(P+K)\,\big[\Delta_L(K)-\Delta_T(K)\big]\,
\Big[p_0^2+\frac{(\mathbf p\cdot\mathbf k)^2}{k^2}\Big].
\end{equation}

Now, every line contains the same factor $\Delta_L(K)-\Delta_T(K)$. Collecting the numerators,
\begin{equation}
N_L(P,K)\equiv p_0^2+\frac{(\mathbf p\cdot\mathbf k)^2}{k^2}-\frac{(P\cdot K)^2}{K^2}
=\frac{\big(p_0\,k^2-k_0\,\mathbf p\cdot\mathbf k\big)^2}{K^2\,k^2},
\label{eq:b3_NL}
\end{equation}
where the second form follows by putting the three terms over the common denominator $K^2k^2$ with
$K^2=k_0^2+k^2$ and $P\cdot K=p_0k_0+\mathbf p\cdot\mathbf k$. Therefore, exactly,
\begin{equation}
\bar{\mathcal{H}}^{(3)}_{\phi\chi A}-\bar{\mathcal{H}}^{(3),\beta^2}_{\phi\chi A}
=\int_K\big[\Delta_L(K)-\Delta_T(K)\big]\;\Pi_L(K),
\label{eq:b3_dHbar}
\end{equation}
\begin{equation}
\Pi_L(K)\equiv\int_P N_L(P,K)\,\Delta_\phi(P)\,\Delta_\chi(P+K).
\label{eq:b3-PiL}
\end{equation}
The difference of the two sunsets is the scalar loop $\Pi_L(K)$ integrated against
$\Delta_L-\Delta_T$. Since
\begin{equation}
\Delta_L(K)-\Delta_T(K)=-\frac{\delta}{(K^2+m_L^2)(K^2+m_T^2)},\qquad\delta\equiv m_L^2-m_T^2,
\end{equation}
falls like $1/K^4$, only the behaviour of $\Pi_L(K)$ at soft momentum, $K\sim m\ll T$, will matter.

Now, we care about tadpoles, so we need to go from the difference in sunsets to difference in tadpoles. We consider the derivative acting on the gauge line ($\text{at fixed } m_\phi,\,m_\chi$). At tree level
$\partial m_T^2/\partial\phi=\partial m_L^2/\partial\phi=2g_A^2\phi$, so the derivative shifts
$m_T^2$ and $m_L^2$ by the same amount and leaves $\delta$ fixed:
\begin{equation}
\mathcal D_A V_{\phi\chi A} = -\frac12 (2g_A)^2 (2g_A^2\phi)\;\left(\frac{\partial}{\partial m_T^2}+\frac{\partial}{\partial m_L^2}\right) \, \left[\bar{\mathcal{H}}^{(3)}_{\phi\chi A} \right],
\label{eq:b3-D}
\end{equation}

Acting on \eqref{eq:b3_dHbar}, $(\partial_{m_T^2} + \partial_{m_L^2})$ only hits the gauge propagators, and
$(\partial_{m_T^2} + \partial_{m_L^2})\,[\Delta_L-\Delta_T]=\Delta_T^2-\Delta_L^2$. Hence
\begin{equation}
V'_{\phi\chi A}-V'^{\beta^2}_{\phi\chi A}
=-4g_A^4\phi\,\int_K\big[\Delta_T(K)^2-\Delta_L(K)^2\big]\;\Pi_L(K).
\label{eq:b3_dV'PCA}
\end{equation}

\eqref{eq:V'sub} and \eqref{eq:V'sub_beta2} differ only in the last term, $I_2(M_L,M_L)\to I_2(M_T,M_T)$. With
$I_2(m,m)=\int_K\Delta_m(K)^2$:
\begin{equation}
V'_{sub}-V'^{\beta^2}_{sub}
=4g_A^4\phi\;R_{00}\,\big[I_2(m_L,m_L)-I_2(m_T,m_T)\big]
=-4g_A^4\phi\,\int_K\big[\Delta_T(K)^2-\Delta_L(K)^2\big]\;R_{00}.
\label{eq:b3_dV'sub}
\end{equation}
This has the same form as \eqref{eq:b3_dV'PCA} with the momentum-dependent loop $\Pi_L(K)$ replaced by
the constant $R_{00}=R_{00}(m_\phi,m_\chi)$.

Subtracting \eqref{eq:b3_dV'sub} from \eqref{eq:b3_dV'PCA} and dividing by the size of the leading tadpole, $c_3T^2$ (the one-loop gauge tadpole $V'_A$ of the daisy section, $V'_A\sim\frac12 c_3\,[\,2I_1^T+I_1\,]\sim c_3T^2$), where
\begin{equation}
c_3\equiv 2g_A^2\phi
\end{equation}
is the $\phi AA$ cubic coupling, we obtain
\begin{equation}
\frac{(\mathcal{D}_A  V_{\phi\chi A}- V'_{sub}) - (\mathcal{D}_A V_{\phi\chi A}^{\beta^2} - V'^{\beta^2}_{sub})}{c_3\,T^2}
=-\frac{2 g_A^2}{T^2}\;\mathcal M,
\label{eq:b3_diffM}
\end{equation}
\begin{align}
\mathcal M &\equiv\int_K\;w(K)\;\big[\Pi_L(K)-R_{00}\big] \ , \nonumber\\
w(K)&\equiv\Delta_T(K)^2-\Delta_L(K)^2
=\frac{\delta\,\big(2K^2+m_T^2+m_L^2\big)}{(K^2+m_T^2)^2\,(K^2+m_L^2)^2}.
\label{eq:b3-weight}
\end{align}

The order of Eq.~\eqref{eq:b3_diffM} follows from a region analysis of $\int_K$. For non-static
gauge modes ($k_0\neq0$), one has $K^2\ge(2\pi T)^2$ for any $\mathbf k$. All propagators are hard and
the integrand is analytic in $\mathbf k$. The independent regions are: (i) static and soft ($k_0=0$ and $|\mathbf{k}|\sim m$) and (ii) hard,
$K\sim T$ ($k_0=0$ and $|\mathbf{k}|\sim T$ or $k_0\ne 0$).

The difference of the two gauge masses is fixed by the leading Debye shift of the gap equations, \begin{equation}
\delta\equiv m_L^2-m_T^2\simeq\frac13 g_A^2T^2,\qquad
m_L-m_T=\frac{\delta}{m_L+m_T}\lesssim\frac{g_A^2T^2}{6m}.
\end{equation}
We count with $\beta=g_A^2T/(\pi m)$ and $\alpha=g_A^2T^2/m^2$, so that $m/T=\pi\beta/\alpha$ and $g_A^4=\pi^4\beta^4/\alpha^2$.

\begin{enumerate}[label=(\roman*)]
    \item Soft: For a static gauge line ($k_0=0$), $N_L=p_0^2 = \omega_p^2$ from Eq.~\eqref{eq:b3_NL}. The zero Matsubara mode of the scalar loop drops out for every $\mathbf k$, so $\Pi_L(0,\mathbf k)$ is a hard-scalar loop, because only $p_0=\omega_p\neq0$ contribute:
    \begin{equation}
    \Pi_L(0,\mathbf k) =\sum_{\omega_p \ne 0}T\Big[\frac{|\omega_p|}{8\pi}-\frac{k^2}{96\pi|\omega_p|}+\dots\Big] = R_{00} + c\,k^2 + \mathcal O\Big(\frac{k^4}{T^2}\Big),
    \end{equation}
    where $c\sim L_R/\pi^2$ ($\overline{\rm MS}$ finite part). The first term cancels in $\Pi_L-R_{00}$, and the leading contribution is
    \begin{equation}
    \mathcal M_{\rm soft} = cT\!\int\!\frac{d^3k}{(2\pi)^3}\,k^2\big[\Delta_T^2-\Delta_L^2\big] = \frac{3cT}{8\pi}\,(m_L-m_T) \ ,
    \end{equation}
    using dimensional regularization for the second equality, $\int\!\frac{d^3k}{(2\pi)^3}\frac{k^2}{(k^2+m^2)^2}=-\frac{3m}{8\pi}$. With the Debye mass, $m_L-m_T=\delta/(m_L+m_T)$, the soft limit of Eq.~\eqref{eq:b3_diffM} is
    \begin{equation}
    -\frac{2g_A^2}{T^2}\,\mathcal M_{\rm soft}
    = -\frac{3g_A^2c}{4\pi}\,\frac{m_L-m_T}{T}
    \simeq -\frac{g_A^4\,c}{4\pi}\,\frac{T}{m_L+m_T}
    \sim \frac{g_A^4 L_R}{\pi^3}\,\frac{T}{m}\sim\frac{\beta^3}{\alpha}.
    \end{equation}

    \item Hard: For $K\sim T\gg m_L$, $w\simeq 2\delta/K^6$ with $\delta\simeq\frac13 g_A^2T^2$. The subtracted loop $\Pi_L-R_{00}$ is a hard scalar loop that vanishes at $K=0$, so $\Pi_L-R_{00}\sim c\,K^2$ with $c\sim L_R/\pi^2$ ($\overline{\rm MS}$ finite part), and
    \begin{equation}
    \mathcal M_{\rm hard}\simeq 2c\,\delta\int_K\frac{1}{K^4}\sim\frac{\delta\,L_R^2}{\pi^4}.
    \end{equation}
    Therefore the hard limit of Eq.~\eqref{eq:b3_diffM} is
    \begin{equation}
    \frac{2g_A^2}{T^2}\,\mathcal M_{\rm hard}\sim\frac{g_A^2\,\delta\,L_R^2}{\pi^4T^2}\sim\frac{g_A^4}{\pi^4}\sim\frac{\beta^4}{\alpha^2}.
    \end{equation}
\end{enumerate}

The leading error is therefore the soft term, of order $\beta^3/\alpha$, and the hard region is smaller by $\beta/\alpha=m/(\pi T)$. Hence
\begin{equation}
(\mathcal{D}_A  V_{\phi\chi A}- V'_{sub}) - (\mathcal{D}_A V_{\phi\chi A}^{\beta^2} - V'^{\beta^2}_{sub})=-4g_A^4\phi\big[\mathcal M_{\rm soft}+\mathcal M_{\rm hard}\big] \sim \mathcal O(\beta^3),
\end{equation}
which proves \eqref{eq:Proof1}.

\paragraph{Proofs of  \eqref{eq:Proof2} and \eqref{eq:Proof3}:}

The subtraction tadpole only removes the double counting with the gauge-boson tadpole. Therefore, the following proofs only require that  $\bar{\mathcal H}^{(3)}_{\phi\chi A}\to\bar{\mathcal H}^{(3),\beta^2}_{\phi\chi A} \sim \mathcal O(\beta^3)$ when the external $\phi$ is attached to the $\phi$ or $\chi$ line. Taking the respective derivatives defined in Eq.~\eqref{eq:AH:TADPCA_diagrams}, we get:
\begin{equation}
\mathcal D_\phi V_{\phi\chi A}=-\tfrac12(2g_A)^2\,(\lambda\phi)\,\partial_{m_\phi^2}\bar{\mathcal H}^{(3)}_{\phi\chi A},\qquad
\mathcal D_\chi V_{\phi\chi A}=-\tfrac12(2g_A)^2\,\big(\tfrac{\lambda}{3}\phi\big)\,\partial_{m_\chi^2}\bar{\mathcal H}^{(3)}_{\phi\chi A}.
\end{equation}
In Eq.~\eqref{eq:b3_dHbar} the gauge propagators do not depend on $m_\phi,m_\chi$, so the derivatives only act on the scalar loop $\Pi_L(K)$ of Eq.~\eqref{eq:b3-PiL}:
\begin{equation}
\mathcal D_\phi V_{\phi\chi A}-\mathcal D_\phi V^{\beta^2}_{\phi\chi A}=-2g_A^2\lambda\phi\;\mathcal J_\phi,\qquad
\mathcal J_\phi\equiv\int_K\big[\Delta_L(K)-\Delta_T(K)\big]\,\partial_{m_\phi^2}\Pi_L(K).
\label{eq:P23_J}
\end{equation}

The shift $P\to-P-K$ maps $\Delta_\phi(P)\Delta_\chi(P+K)\to\Delta_\phi(P+K)\Delta_\chi(P)$ and leaves $N_L$ invariant, so $\Pi_L(K;m_\phi,m_\chi)=\Pi_L(K;m_\chi,m_\phi)$. $\mathcal D_\chi V_{\phi\chi A}$ is therefore obtained from Eq.~\eqref{eq:P23_J} by $\lambda\phi\to\lambda\phi/3$ and $m_\phi\leftrightarrow m_\chi$, i.e. $\mathcal J_\chi=\mathcal J_\phi\big|_{m_\phi\leftrightarrow m_\chi}$. The estimates below do not depend on which of the two scalar masses is differentiated, so it suffices to bound $\mathcal J_\phi$, and \eqref{eq:Proof2} and \eqref{eq:Proof3} follow together.

Dividing by $c_3T^2$, the relative error of the tadpole is $-\frac{\lambda}{T^2}\mathcal J_\phi$ for \eqref{eq:Proof2}, and $-\frac{\lambda}{3T^2}\mathcal J_\chi$ for \eqref{eq:Proof3}.

We write $\Pi_L=R_{00}+(\Pi_L-R_{00})$, with $R_{00}(m_\phi,m_\chi)$ the constant of Eq.~\eqref{eq:R00_integral}, which holds for every $K$:
\begin{equation}
\mathcal J_\phi=\underbrace{\partial_{m_\phi^2}R_{00}\,\big[I_1(m_L)-I_1(m_T)\big]}_{\mathcal J_A}
+\underbrace{\int_K\big[\Delta_L-\Delta_T\big]\,\partial_{m_\phi^2}\big[\Pi_L(K)-R_{00}\big]}_{\mathcal J_{\rm rem}} .
\end{equation}
We estimate $\mathcal J_A$ and $\mathcal J_{\rm rem}$ separately for a soft gauge line (static, $|\mathbf k|\sim m$) and for a hard one ($K\sim T$: all $k_0\neq0$ modes and the static modes with $|\mathbf k|\sim T$).

The difference of the two gauge masses is fixed by the leading Debye shift of the gap equations, $\delta\equiv m_L^2-m_T^2\simeq\frac13g_A^2T^2$. Hence $m_L-m_T=\delta/(m_L+m_T)\le g_A^2T^2/(6m)$. We count $\lambda\sim g_A^2$ with $\beta=\lambda T/(\pi m)$ and $\alpha=\lambda T^2/m^2$, so that $m/T=\pi\beta/\alpha$ and $\lambda g_A^2\sim\lambda^2=\pi^4\beta^4/\alpha^2$.

\begin{enumerate}[label=\textbf{\Alph*.}]
\item \emph{Soft gauge line.} For a static gauge line ($k_0=0$, $|\mathbf k|\sim m$) we have $K^2=\mathbf k^2$, so $N_L=p_0^2$ for every $\mathbf k$. The factor $p_0^2$ removes the scalar zero mode, so $\Pi_L(0,\mathbf k)$ is a hard loop of the non-zero modes, $p_0=\omega_n\sim T\gg|\mathbf k|,m$. It can be expanded around $\mathbf k=0$, where it equals $R_{00}(m_\phi,m_\chi)$ for all masses, hence also for its mass derivatives. In particular $\partial_{m_\phi^2}(\Pi_L-R_{00})=\mathcal O(\mathbf k^2/T^2)$ for a soft static line.
\begin{enumerate}[label=(\roman*)]
\item \emph{The term $\mathcal J_A$.} $R_{00}$ is a scalar loop, $R_{00}(m_\phi,m_\chi)=\int_P p_0^2\,\Delta_\phi(P)\Delta_\chi(P)$, and only non-zero modes of the scalar contribute, because of the factor $p_0^2$. Therefore
\begin{equation}
\partial_{m_\phi^2}R_{00}=-\int_P\frac{p_0^2}{(P^2+m_\phi^2)^2(P^2+m_\chi^2)}\;\simeq\;-\int_P\frac{p_0^2}{P^6}=-h,
\end{equation}
up to $\mathcal O(m^2/T^2)$, where $h$ is a hard, dimensionless loop, $h=(L_R+2)/(64\pi^2)\sim1/\pi^2$ ($\overline{\rm MS}$ finite part). The gauge-line factor is dominated by the zero mode (Table~\ref{t:thlo}), $I_1(m_L)-I_1(m_T)\simeq-\frac{T(m_L-m_T)}{4\pi}-\frac{(m_L^2-m_T^2)L_R}{16\pi^2}$. Then
\begin{equation}
\mathcal J_A\simeq h\,\frac{T\,(m_L-m_T)}{4\pi},\qquad
-\frac{\lambda}{T^2}\mathcal J_A\simeq-\frac{\lambda\,(L_R+2)}{256\pi^3}\,\frac{m_L-m_T}{T}.
\end{equation}
With the Debye mass, $m_L-m_T=\frac{g_A^2T^2}{3(m_L+m_T)}\lesssim\frac{g_A^2T^2}{6m}$, and
\begin{equation}
-\frac{\lambda}{T^2}\mathcal J_A\simeq-\frac{\lambda\,g_A^2\,(L_R+2)}{768\pi^3}\,\frac{T}{m_L+m_T}\;\sim\;\frac{\lambda g_A^2\,T}{\pi^3 m}\;\sim\;\frac{\beta^3}{\alpha},
\end{equation}
as in the soft region of \eqref{eq:Proof1}.

\item \emph{The remainder $\mathcal J_{\rm rem}$.} Soft: for a static gauge line ($k_0=0$), $N_L=p_0^2$ and the zero Matsubara mode of the scalar loop drops out. $\Pi_L(0,\mathbf k)$ is therefore a hard-scalar loop, because only $p_0=\omega_n\neq0$ contributes, and it can be expanded in $\mathbf k$ and in the masses. With the three-dimensional bubble $\frac{1}{4\pi k}\arctan\frac{k}{M_\phi+M_\chi}$, $M_i=\sqrt{\omega_n^2+m_i^2}$,
\begin{equation}
\Pi_L(0,\mathbf k)=\sum_{\omega_n\neq0}T\Big[\frac{\omega_n^2}{4\pi(M_\phi+M_\chi)}-\frac{\omega_n^2\,k^2}{12\pi(M_\phi+M_\chi)^3}+\dots\Big]=R_{00}+c\,k^2+\mathcal O\Big(\frac{k^4}{T^2}\Big),
\end{equation}
where $c\sim L_R/\pi^2$ ($\overline{\rm MS}$ finite part). The first term is $R_{00}$ and cancels in $\Pi_L-R_{00}$. Only the mass derivative of $c$ enters, and it is finite,
\begin{equation}
\partial_{m_\phi^2}c\simeq\frac{T}{128\pi}\sum_{n\neq0}\frac{1}{|\omega_n|^3}=\frac{\zeta(3)}{512\pi^4T^2}.
\end{equation}
The leading contribution of $\mathcal J_{\rm rem}$ is
\begin{equation}
\mathcal J_{\rm rem}^{\rm soft}=T\,\partial_{m_\phi^2}c\int\!\frac{d^3k}{(2\pi)^3}\,k^2\big[\Delta_L-\Delta_T\big]=\frac{\zeta(3)\,(m_L^3-m_T^3)}{2048\,\pi^5\,T},
\end{equation}
using dimensional regularization for the second equality, $\int\!\frac{d^3k}{(2\pi)^3}k^2[\Delta_L-\Delta_T]=\frac{m_L^3-m_T^3}{4\pi}$. With the Debye mass, $m_L^3-m_T^3\le\delta\,(m_L+m_T)\simeq\frac13g_A^2T^2(m_L+m_T)$. Therefore the soft limit of the relative error is
$$
-\frac{\lambda}{T^2}\mathcal J_{\rm rem}^{\rm soft}\sim\frac{\lambda\,g_A^2\,(m_L+m_T)}{\pi^5T}\sim\frac{\beta^5}{\alpha^3}.
$$
\end{enumerate}

\item \emph{Hard gauge line.} For $K\sim T\gg m_L$, $\Delta_L-\Delta_T\simeq-\delta/K^4$ with $\delta\simeq\frac13g_A^2T^2$.
\begin{enumerate}[label=(\roman*)]
\item \emph{The term $\mathcal J_A$.} The hard part of the gauge-line factor is the non-zero-mode part of $I_1(m_L)-I_1(m_T)\simeq-\frac{(m_L^2-m_T^2)L_R}{16\pi^2}$, multiplied by the hard loop $\partial_{m_\phi^2}R_{00}=-h$ of A(i). It gives
\begin{equation}
-\frac{\lambda}{T^2}\mathcal J_A^{\rm hard}\simeq-\frac{\lambda\,\delta\,L_R(L_R+2)}{1024\pi^4T^2}\sim\frac{\lambda\,g_A^2}{\pi^4}\sim\frac{\beta^4}{\alpha^2}.
\end{equation}

\item \emph{The remainder $\mathcal J_{\rm rem}$.} $\partial_{m_\phi^2}[\Pi_L-R_{00}]$ is a dimensionless hard loop, $\sim1/\pi^2$ up to logarithms of $\mu/T$ (its mass dependence is the vacuum-like logarithm). Therefore
\begin{equation}
\mathcal J_{\rm rem}^{\rm hard}\sim\frac{\delta}{\pi^4},\qquad
-\frac{\lambda}{T^2}\mathcal J_{\rm rem}^{\rm hard}\sim\frac{\lambda\,g_A^2}{\pi^4}\sim\frac{\beta^4}{\alpha^2}.
\end{equation}
\end{enumerate}
\end{enumerate}
The leading error is therefore $\mathcal J_A$, of order $\beta^3/\alpha$, and the hard region is smaller by $\beta/\alpha=m/(\pi T)$. Hence
\begin{equation}
\mathcal D_\phi V_{\phi\chi A}-\mathcal D_\phi V^{\beta^2}_{\phi\chi A}\sim\mathcal O(\beta^3),\qquad
\mathcal D_\chi V_{\phi\chi A}-\mathcal D_\chi V^{\beta^2}_{\phi\chi A}\sim\mathcal O(\beta^3),
\end{equation}
which proves \eqref{eq:Proof2} and \eqref{eq:Proof3}. As in the soft term of \eqref{eq:Proof1}, the leading error $\mathcal J_A$ is a hard scalar loop (here $\partial_{m_\phi^2}R_{00}$) multiplied by the difference of the static gauge tadpoles, $I_1(m_L)-I_1(m_T)$.

\subsection{Proof of accuracy: $\phi A A$-sunset} \label{ss:App:AH:proofPAA}

The full sunset potential is $V_{\phi AA}=-\frac14c_3^2\,\bar{\mathcal H}^{(3)}_{\phi AA}$ with $c_3=2g_A^2\phi$, and the $\beta^2$ approximation drops $F$ in Eq.~\eqref{eq:barH(3)PAA}. No subtraction tadpole is needed, because the gap equations do not generate a $\phi AA$ bubble. We show that dropping $F$ is correct for the tadpole,
\begin{equation}
V'_{\phi AA}-V'^{\beta^2}_{\phi AA}\;\overset{?}{\sim}\;\mathcal O(\beta^3)\ . \tag{P4} \label{eq:Proof4}
\end{equation}

Since $V_{\phi AA}-V^{\beta^2}_{\phi AA}=-\frac14c_3^2F$, the external $\phi$ can be attached to the explicit couplings $c_3^2$, to the $\phi$ line, and to the two gauge lines. The resulting tadpole difference divided by the leading tadpole is $c_3T^2$:
\begin{equation}
\frac{V'_{\phi AA}-V'^{\beta^2}_{\phi AA}}{c_3T^2}=-\frac{1}{T^2}\Big[\,g_A^2\,F+\tfrac12\lambda m_A^2\,\partial_{m_\phi^2}F+g_A^2m_A^2\,\big(\partial_{m_T^2}+\partial_{m_L^2}\big)F\Big].
\label{eq:P4_tad}
\end{equation}

The coefficients $C_{ij}(K,P)$ of Eq.~\eqref{eq:F(PTL)} satisfy $\sum_{ij}C_{ij}=0$ for all momenta, $C_{LT}(K,P)=C_{TL}(P,K)$ and $C_{LL}(K,P)=C_{LL}(P,K)$. Defining $D(K)\equiv\Delta_L(K)-\Delta_T(K)=-\delta/[(K^2+m_T^2)(K^2+m_L^2)]$ with $\delta=m_L^2-m_T^2$ and expanding the expression using $\Delta_L = \Delta_T + D$, we get
\begin{equation}
F=\int_K D(K)\,\big[\,2\,G_1(K)+G_2(K)\,\big],\qquad
\begin{aligned}
G_1(K)&=\int_P\Delta_\phi(P+K)\,\Delta_T(P)\,\big[C_{LT}+C_{LL}\big],\\
G_2(K)&=\int_P\Delta_\phi(P+K)\,D(P)\,C_{LL}.
\end{aligned}
\label{eq:P4_F}
\end{equation}

We define the hard loop
\begin{equation}
h\equiv\int_P\frac{p_0^2}{P^2\,(P^2+m_\phi^2)\,(P^2+m_T^2)}\simeq\frac{L_R+2}{64\pi^2}\sim\frac{1}{\pi^2},
\end{equation}
($\overline{\rm MS}$ finite part), which is the same as $-\partial_{m_\phi^2}R_{00}$ in \eqref{eq:Proof2}: only the non-zero modes contribute, because of the factor $p_0^2$. As for $\Pi_L$ in \eqref{eq:Proof2}, we split $G_1=-h+(G_1+h)$, which holds for every $K$:
\begin{equation}
F=\underbrace{-2h\,\big[I_1(m_L)-I_1(m_T)\big]}_{F_A}
+\underbrace{\int_K D(K)\,\big[\,2\,(G_1(K)+h)+G_2(K)\,\big]}_{F_{\rm rem}} .
\end{equation}

As for \eqref{eq:Proof2} and \eqref{eq:Proof3}, we use $\delta\simeq\frac13g_A^2T^2$, so $m_L-m_T=\delta/(m_L+m_T)\le g_A^2T^2/(6m)$, with $\beta=g_A^2T/(\pi m)$, $\alpha=g_A^2T^2/m^2$, $m/T=\pi\beta/\alpha$ and $g_A^4\sim\lambda g_A^2\sim\pi^4\beta^4/\alpha^2$. We estimate $F_A$ and $F_{\rm rem}$, and their three attachments in Eq.~\eqref{eq:P4_tad}, for a soft gauge line (static, $k_0=0$) and for a hard one ($K\sim T$).

\begin{enumerate}[label=\textbf{\Alph*.}]
\item \emph{Soft gauge line.} For a static gauge line ($k_0=0$) the explicit forms of $C_{ij}$ give $C_{LT}=0$ and $C_{LL}=\mathbf p^2/P^2-1=-p_0^2/P^2$, so $C_{LT}+C_{LL}=-p_0^2/P^2$. When both lines are static ($k_0=p_0=0$), all $C_{ij}$ vanishes. Therefore, only the non-zero modes of the scalar loop contribute to $G_1(0,\mathbf k)$, which is a hard loop that can be expanded around $\mathbf k=0$ for $|\mathbf k|\ll T$, where $G_1(0,\mathbf k\to0)=-h$. Specially, $G_1+h=\mathcal O(\mathbf k^2/T^2)$ for a static line.
\begin{enumerate}[label=(\roman*)]
\item \emph{The term $F_A$.} The gauge-line factor is dominated by the zero mode, $I_1(m_L)-I_1(m_T)\simeq-\frac{T(m_L-m_T)}{4\pi}$, so
\begin{equation}
F_A\simeq h\,\frac{T\,(m_L-m_T)}{2\pi},
\end{equation}
The first and last terms of Eq.~\eqref{eq:P4_tad}, with $\kappa\equiv m_A^2/(m_Tm_L)=\mathcal O(1)$ and $(\partial_{m_T^2}+\partial_{m_L^2})(m_L-m_T)=-\frac{m_L-m_T}{2m_Lm_T}$, are
\begin{align}
-\frac{g_A^2}{T^2}F_A&=-\frac{g_A^2(L_R+2)}{128\pi^3}\frac{m_L-m_T}{T} \ , \\
-\frac{g_A^2m_A^2}{T^2}\big(\partial_{m_T^2}+\partial_{m_L^2}\big)F_A&=+\kappa\,\frac{g_A^2(L_R+2)}{256\pi^3}\frac{m_L-m_T}{T}.
\end{align}
With the Debye mass, $m_L-m_T\lesssim g_A^2T^2/(6m)$, their sum is
\begin{equation}
(\kappa-2)\,\frac{g_A^2(L_R+2)}{256\pi^3}\,\frac{m_L-m_T}{T}\;\lesssim\;(\kappa-2)\,\frac{g_A^4\,(L_R+2)}{1536\pi^3}\,\frac{T}{m}\;\sim\;\frac{\beta^3}{\alpha}.
\end{equation}
Using $\partial_{m_\phi^2}h=-\int_P p_0^2/P^8=-\zeta(3)/(256\pi^4T^2)$, the second term of Eq.~\eqref{eq:P4_tad} gives
\begin{equation}
-\frac{\lambda m_A^2}{2T^2}\,\partial_{m_\phi^2}F_A\simeq\frac{\zeta(3)\,\lambda\,m_A^2}{1024\pi^5T^3}(m_L-m_T)\sim\frac{\beta^5}{\alpha^3}.
\end{equation}

\item \emph{The remainder $F_{\rm rem}$.}
With $\frac{1}{(P+K)^2}=\frac{1}{P^2}\big[1-\frac{K^2}{P^2}+\frac{4(P\cdot K)^2}{P^4}+\dots\big]$ (the $-2P\cdot K/P^4$ term of the expansion is dropped because, for a static gauge line, $P\cdot K=\mathbf p\cdot\mathbf k$ is odd in $\mathbf p$ and vanishes under $\int_P$) and the massless limit (because $P$ runs over a hard loop),
\begin{equation}
G_1(0,\mathbf k)+h=c_G\,k^2+\mathcal O\Big(\frac{k^4}{T^2}\Big),\qquad
c_G=\int_P\frac{p_0^2}{P^8}-\frac43\int_P\frac{p_0^2\,\mathbf p^2}{P^{10}}=\frac{\zeta(3)}{512\pi^4T^2},
\end{equation}
which is finite, unlike the coefficient $c$ of \eqref{eq:Proof2}, which is $\sim L_R/\pi^2$. The $G_2$ term is suppressed by $\delta/T^2\sim g_A^2$ with respect to $G_1$. Using $\int\!\frac{d^3k}{(2\pi)^3}k^2D=\frac{m_L^3-m_T^3}{4\pi}$ in dimensional regularization,
\begin{equation}
F_{\rm rem}^{\rm soft}=2\,T\,c_G\,\frac{m_L^3-m_T^3}{4\pi}=\frac{\zeta(3)\,(m_L^3-m_T^3)}{1024\,\pi^5\,T}.
\end{equation}
With the Debye mass, $m_L^3-m_T^3\le\delta\,(m_L+m_T)\simeq\frac13g_A^2T^2(m_L+m_T)$. The second and third terms in Eq.~\eqref{eq:P4_tad} are all $\lesssim g_A^2F_{\rm rem}^{\rm soft}/T^2$, since $(\partial_{m_T^2}+\partial_{m_L^2})(m_L^3-m_T^3)=\frac32(m_L-m_T)$ and $m_A^2\ll T^2$. Therefore the soft limit of the relative error is
$$
\frac{g_A^2}{T^2}F_{\rm rem}^{\rm soft}\sim\frac{g_A^4\,(m_L+m_T)}{\pi^5T}\sim\frac{\beta^5}{\alpha^3}.
$$
\end{enumerate}

\item \emph{Hard gauge line.} For $K\sim T\gg m_L$, $D\simeq-\delta/K^4$ with $\delta\simeq\frac13g_A^2T^2$.
\begin{enumerate}[label=(\roman*)]
\item \emph{The term $F_A$.} The hard part of the gauge-line factor is the non-zero-mode part $I_1(m_L)-I_1(m_T)\simeq-\frac{\delta L_R}{16\pi^2}$, which gives $F_A^{\rm hard}\simeq\frac{h\,\delta\,L_R}{8\pi^2}$. Since $(\partial_{m_T^2}+\partial_{m_L^2})\delta=0$, only the explicit-coupling attachment survives at leading order,
\begin{equation}
-\frac{g_A^2}{T^2}F_A^{\rm hard}\simeq-\frac{g_A^2\,\delta\,L_R(L_R+2)}{512\pi^4T^2}\sim\frac{g_A^4}{\pi^4}\sim\frac{\beta^4}{\alpha^2}.
\end{equation}

\item \emph{The remainder $F_{\rm rem}$.} $G_1+h$ and $G_2$ are dimensionless hard loops, $\sim1/\pi^2$ up to logarithms of $\mu/T$. Therefore
\begin{equation}
F_{\rm rem}^{\rm hard}\sim\frac{\delta}{\pi^4},\qquad
\frac{g_A^2}{T^2}F_{\rm rem}^{\rm hard}\sim\frac{g_A^4}{\pi^4}\sim\frac{\beta^4}{\alpha^2}.
\end{equation}
The second and third in Eq.~\eqref{eq:P4_tad} are farther suppressed by $m_A^2/T^2\sim(\pi\beta/\alpha)^2$ with respect to this.
\end{enumerate}
\end{enumerate}

The leading error is therefore the $F_A$ term of A, of order $\beta^3/\alpha$, and the hard region is smaller by $\beta/\alpha=m/(\pi T)$. Hence
\begin{equation}
V'_{\phi AA}-V'^{\beta^2}_{\phi AA}\sim\mathcal O(\beta^3),
\end{equation}
which proves \eqref{eq:Proof4}. As in \eqref{eq:Proof2}, the leading error is a hard scalar loop ($h$) multiplied by the difference of the static gauge tadpoles, $I_1(m_L)-I_1(m_T)$.

\bibliography{biblio}
\end{document}